\documentclass[11pt]{article}
\usepackage[T1]{fontenc}
\usepackage{lmodern}
\usepackage[margin=1in]{geometry}
\usepackage{amsthm,amsmath,amsfonts,amssymb,mathtools}
\usepackage{booktabs,array,graphicx}
\usepackage[round,authoryear]{natbib}
\usepackage[colorlinks,citecolor=blue,urlcolor=blue,linkcolor=blue]{hyperref}
\theoremstyle{plain}
\newtheorem{theorem}{Theorem}
\newtheorem{proposition}{Proposition}
\newtheorem{corollary}{Corollary}
\newtheorem{lemma}{Lemma}
\theoremstyle{definition}
\newtheorem{definition}{Definition}
\newtheorem{assumption}{Assumption}

\newtheorem{remark}{Remark}

\newcommand{\R}{\mathbb{R}}
\newcommand{\Z}{\mathbb{Z}}
\newcommand{\E}{\mathbb{E}}
\newcommand{\Var}{\operatorname{Var}}
\newcommand{\Cov}{\operatorname{Cov}}
\newcommand{\diag}{\operatorname{diag}}
\newcommand{\HS}{\mathrm{HS}}
\newcommand{\Kp}{\mathcal{K}_+}
\newcommand{\KN}{\mathcal{K}_N}
\newcommand{\status}[1]{}
\title{A general framework for identifiability and estimation of microergodic parameters: the Mat\'ern model and beyond}
\author{Stefano Castruccio\\[2pt]
\small Department of Applied and Computational Mathematics and Statistics, University of Notre Dame\\
\small \href{mailto:scastruc@nd.edu}{scastruc@nd.edu}}
\date{}

\begin{document}
\maketitle

\begin{abstract}
Which covariance parameters of a Gaussian random field can be learned from dense observations on a fixed domain, and how precisely, is a
central and long-standing problem of spatial statistics. Only microergodic parameters can be estimated consistently, and both their
identification and their estimation have been settled family by family; for the Mat\'ern model alone, separate arguments cover $d\le3$,
$d=4$ and $d>4$, and until very recently limit theorems existed essentially only for the leading parameter. We provide a solution to this long-standing problem for a broad class of models, by developing a general framework in which they are all
solved together. For any stationary model whose spectral density
has a power-law expansion at high frequencies, the microergodic parameters are exactly the functions of its $d$-jet, the expansion coefficients up to relative order $d/2$; this recovers the Mat\'ern results in every dimension at once
and extends them to generalized Cauchy models, Mat\'ern mixtures and anisotropic models. Within the same framework we propose a closed-form estimator of the whole $d$-jet and prove a central limit theorem for every coefficient, at the
rate set by its relative order and with an explicit limiting covariance, also with unknown smoothness and for data on a regular grid. Beyond the Mat\'ern model, these are to our knowledge the first limit theorems for
microergodic parameters other than the leading one.
\end{abstract}


\section{Introduction}\label{sec:intro}

Estimating the parameters of a stationary Gaussian random field is one of the most common problems in spatial statistics. Under
fixed-domain, or infill, asymptotics \citep{Stein1999}, a field $Y$ on $\R^d$ with spectral density $f_\theta$ is observed ever more densely on a
bounded domain $D$, and a function of $\theta$ can be estimated consistently only if its different values give mutually singular probability measures on $D$;
such functions are called \emph{microergodic}. Every model
therefore raises two questions: which functions of $\theta$ are microergodic, and how can they be estimated, with what
rates and limiting distributions?

The identification and estimation of microergodic parameters has remained one of the most challenging open problems in spatial
statistics. Since the early 1990s both questions have been answered one model, and often one dimension, at a time, each case by an
argument tailored to it. For the Mat\'ern family, with variance $\sigma^2$, inverse range $\alpha$ and known smoothness $\nu$, only
$\sigma^2\alpha^{2\nu}$ is microergodic in $d\le3$
\citep{Zhang2004}; the range is microergodic for $d>4$ \citep{Anderes2010}, and the boundary case $d=4$ was settled only recently
\citep{Pillai2026}. Estimation lags further behind. For a long time, limit theorems existed essentially only for the leading parameter $\sigma^2\alpha^{2\nu}$
\citep{Ying1991,DuZhangMandrekar2009,WangLoh2011,KaufmanShaby2013}; for the range in $d\ge4$, consistency
\citep{Anderes2010,LohSunWen2021,LohSun2023} and singularity \citep{Pillai2026} were known, and a central limit theorem for the maximum
likelihood estimator, with observations subject to measurement error, appeared only very recently \citep{QaqishBanerjeeLi2026b}. Beyond the
Mat\'ern family, limit theorems for parameters other than the leading one are not available. The Fisher information of dense observations, which is key to understanding
in which directions of the parameter space the estimates can be precise, has likewise been studied only in special cases \citep{Stein1999}.
What has been missing is a general theory that allows all these results to follow.

This paper provides a solution to this long-standing problem for a broad class of models, by developing a general framework in which both
questions, which parameters are microergodic and how to estimate them, are answered at once, and results obtained case by case over the past
three decades become one comprehensive theory. Additionally, these problems have been studied almost exclusively for isotropic models (geometric anisotropy in $d>4$
\citep{Anderes2010} is an exception); our proposed framework covers anisotropic stationary models as well, for identification in general and for
estimation when the shape of the anisotropy is known. Specifically, our framework applies to every model whose spectral density has a power-law expansion at high frequencies,
\[
f_\theta(\omega)=\sum_{j=0}^{J}c_j(\theta,\omega/|\omega|)\,|\omega|^{-2\beta-\gamma_j}+R_\theta(\omega),\qquad
0=\gamma_0<\gamma_1<\dots<\gamma_J\le d/2<\gamma_{J+1},
\]
where $\omega\in\R^d$ and the coefficients may depend on the direction $\omega/|\omega|$ (they are constants for isotropic models). Besides the Mat\'ern
family, this class includes generalized Cauchy models, mixtures of Mat\'ern models with different smoothness parameters, and
geometrically anisotropic models. We call $(c_0,\dots,c_J)$ the \emph{$d$-jet},
by analogy with the jet of a function, its Taylor expansion truncated at a given order; the $d$ is the dimension of the field, which sets
the truncation order $d/2$. Our framework has two parts: the $d$-jet determines
which parameters are identifiable, and its expansion also provides the regressors of an estimator of all of them.

\emph{Identification.} In our framework the microergodic parameters are exactly the functions of the $d$-jet: equal jets give equivalent probability measures on $D$,
different jets mutually singular ones (Theorem~\ref{thm:dichotomy}). Results previously proved case by case thus become instances of one statement, obtained by computing an expansion. For
Mat\'ern the relative orders are $\gamma_j=2j$, so the range enters the jet exactly when $d\ge4$, which recovers the results of
\citet{Zhang2004}, \citet{Anderes2010} and \citet{Pillai2026} at once (Remark~\ref{rem:whyd4} explains the threshold). Corollary~\ref{cor:families} shows that our proposed framework also settles generalized Cauchy models,
Mat\'ern mixtures, including the boundary case $d=4$ of \citet{MixtureIdent2023}, and geometric anisotropy, where it identifies the normalized
anisotropy matrix in every dimension and the range from $d=4$ on. Theorem~\ref{thm:fisher} confirms and
complements the dichotomy through the Fisher information of the field observed on $D$: the Fisher information for a change of the parameter is
infinite if the change moves the $d$-jet, and finite otherwise. For Mat\'ern in $d\le3$, for instance, it is infinite for $\sigma^2\alpha^{2\nu}$
and finite for the range when $\sigma^2\alpha^{2\nu}$ is held fixed.

\emph{Estimation.} Within the same framework we propose a closed-form estimator of the whole $d$-jet, based on ordinary least squares on the squared moduli of localized Fourier
coefficients, whose expectations are linear in the jet. Theorem~\ref{thm:clt} treats the field observed at every point of
$D$. It gives a central limit theorem for every jet coefficient as the frequency cutoff $N$ tends to infinity, with rate
$N^{-(d/2-\gamma_j)}$ for $\gamma_j<d/2$ and $(\log N)^{-1/2}$ for $\gamma_j=d/2$. Theorem~\ref{thm:unknownbeta} extends this result to
unknown smoothness, estimated jointly with the jet; the rates are unchanged except for a logarithmic factor in the leading coefficient.
Theorem~\ref{thm:grid} gives the counterparts of Theorems~\ref{thm:clt} and~\ref{thm:unknownbeta} for data on a regular grid, where $N$
is of the order of the inverse grid spacing. The limiting covariance is given in closed form and depends only on microergodic quantities. Consequences include an asymptotically normal estimator of the
Mat\'ern range at rate $(\log N)^{-1/2}$ in $d=4$ and $N^{-(d/2-2)}$ in $d\ge5$. Beyond the Mat\'ern model, these are to our knowledge the first limit theorems for a
non-leading microergodic coefficient of a stationary field whose spectral density is comparable to a power of $|\omega|$.

\paragraph{Relation to earlier work} For isotropic models our dichotomy builds on classical results: the spectral condition
$\int[(f_2-f_1)/f_1]^2<\infty$ is sufficient for equivalence \citep[Theorem~4]{SkorokhodYadrenko1973} and is necessary when $f_2-f_1$ has a
constant sign at high frequencies \citep{Krasnitskii1989,Krasnitskii1994}; see also \citet{Stein1999}, \citet{BolinKirchner2023} for
operator-based non-stationary fields, and \citet{vanZanten2007} and \citet{SafikhaniXiao2019} for fields with stationary increments. Our
proof of singularity needs no sign condition, so it also covers anisotropic models, whose jet differences may change sign across directions.
Remark~\ref{rem:jetneeded} explains why the jet structure cannot be replaced by a size condition on $f_2-f_1$. Outside the power-law
class, all parameters can be microergodic: for separable models \citep{Ying1993,LohLam2000,Loh2005,LiuFengXiao2026}, for the Gaussian
kernel \citep{QaqishLi2025,QaqishBanerjeeLi2026}, and for one-dimensional processes with stationary increments
\citep{ChongDelerueMies2025}. Our estimator builds on fixed-domain periodogram methods \citep{Stein1995,LimStein2008,WuLimXiao2013,WuLim2016,
Shin2023}, which target the leading coefficient and the smoothness, jointly in \citet{SimasWallin2026}; \citet{Pillai2026} uses localized
Fourier coefficients of the same kind to prove singularity in $d=4$ and leaves estimation open. Concurrently, \citet{QaqishBanerjeeLi2026b}
proved asymptotic normality of the joint maximum likelihood estimator of the isotropic Mat\'ern model, range included, for scattered
observations with measurement error; with measurement error the rates for $d>4$ differ from ours, while in $d=4$ the rate of the range is
$(\log N)^{-1/2}$ in both settings.

Section~\ref{sec:setting} states the model and the identification results, including the Fisher information; Section~\ref{sec:results} constructs the estimator
and gives its central limit theorems, for continuous and gridded observations, with their corollaries; Section~\ref{sec:numerics} reports
simulations; Section~\ref{sec:discussion} discusses open problems. Each theorem is followed by a sketch of its proof; the full proofs are in the Supplementary
Material.
\section{Spectral jets and identification}\label{sec:setting}

\subsection{Model and assumptions}
Throughout, $\{f_\theta:\theta\in\Theta\}$ is a family of spectral densities on $\R^d$, and $P_\theta$ is the law (probability measure) of a real, mean-zero,
stationary Gaussian random field $Y$ on $\R^d$ with covariance $K_\theta(x)=\int e^{i\omega\cdot x}f_\theta(\omega)\,d\omega$. For $D\subset\R^d$, $P_\theta|_D$ denotes the restriction of $P_\theta$ to the $\sigma$-field generated by
$\{Y(t):t\in D\}$. Except in Theorem~\ref{thm:grid}, the data are the path of $Y$ on a fixed bounded domain $D$. From the path, the
estimator uses the Fourier coefficients at frequencies up to $N$, and the asymptotics are as $N\to\infty$; on a grid, $N$ is of the order
of the inverse grid spacing. The spectral densities decay like $|\omega|^{-2\beta}$ for some $\beta>d/2$ (Assumption~\ref{ass:A} below), with the same $\beta$ for every $\theta$.
We call $\beta$ the smoothness, since a larger $\beta$ gives a more regular field; for Mat\'ern, $\beta=\nu+d/2$. We take $\beta$ known, except in Section~\ref{sec:unknownbeta} and Theorem~\ref{thm:grid}(b), where it is estimated.
Throughout, $c$ and $C$ denote positive constants, which may change from one occurrence to the next.

\begin{assumption}[Ellipticity]\label{ass:A}
$c(1+|\omega|)^{-2\beta}\le f_\theta(\omega)\le C(1+|\omega|)^{-2\beta}$ for all $\omega\in\R^d$.
\end{assumption}

\begin{assumption}[Symbol expansion]\label{ass:B}
There are exponents $0=\gamma_0<\gamma_1<\dots<\gamma_J\le d/2<\gamma_{J+1}$, not depending on $\theta$, such that for
$|\omega|\ge1$
\[
f_\theta(\omega)=\sum_{j=0}^{J}c_j(\theta,\omega/|\omega|)\,|\omega|^{-2\beta-\gamma_j}+R_\theta(\omega),
\]
where the coefficients $c_j(\theta,\cdot)$ are twice continuously differentiable functions on the unit sphere
$S^{d-1}=\{y\in\R^d:|y|=1\}$, evaluated at the direction $y=\omega/|\omega|$, $c_0>0$, and
\begin{itemize}
\item[(B1)] $|R_\theta(\omega)|\le C|\omega|^{-2\beta-\gamma_{J+1}}$;
\item[(B2)] $|\partial^a_\omega R_\theta(\omega)|\le C|\omega|^{-2\beta-\gamma_{J+1}-|a|}$ for every multi-index $a\in\mathbb N^d$ with $1\le|a|\le2$,
where $\partial^a_\omega=\partial^{a_1}_{\omega_1}\cdots\partial^{a_d}_{\omega_d}$ and $|a|=a_1+\dots+a_d$.
\end{itemize}
\end{assumption}
Part (B2) is used only for the estimation results of Section~\ref{sec:results}; the dichotomy below needs (B1) alone.

\begin{definition}
The \emph{$d$-jet} of $\theta$ is $M_d(\theta)=(c_0(\theta,\cdot),\dots,c_J(\theta,\cdot))$. In the isotropic case the $c_j$ are
constants (the remainder $R_\theta$ need not be radial), and the $d$-jet is the vector $c(\theta)=(c_0(\theta),\dots,c_J(\theta))^\top\in\R^{J+1}$.
\end{definition}
We use the term by analogy with the jet of a function, its Taylor expansion truncated at a given order: the $d$-jet is the
high-frequency expansion of $f_\theta$ truncated at relative order $d/2$, the part of the expansion that observations on a bounded domain
can detect (Theorem~\ref{thm:dichotomy}). Unlike a Taylor jet, it is an expansion at infinity, in powers that need not be integers, and
its coefficients may depend on the direction.
Given the exponents, the jet is unique: since $\gamma_{J+1}>\gamma_J$, the coefficients are recovered recursively as
$c_j(\theta,y)=\lim_{\rho\to\infty}\rho^{2\beta+\gamma_j}\{f_\theta(\rho y)-\sum_{i<j}c_i(\theta,y)\rho^{-2\beta-\gamma_i}\}$ for $y\in S^{d-1}$, so $M_d(\theta)$ is well defined.

\subsection{Identification: the jet dichotomy}\label{sec:dichotomy}
\begin{theorem}[Jet dichotomy]\label{thm:dichotomy}
Let the family $\{f_\theta\}$ satisfy Assumption~\ref{ass:A} and part (B1) of Assumption~\ref{ass:B}, let $\theta,\theta'\in\Theta$, and let
$D\subset\R^d$ be bounded. If
$M_d(\theta)=M_d(\theta')$, then $P_\theta|_D$ and $P_{\theta'}|_D$ are equivalent. If $M_d(\theta)\ne M_d(\theta')$ and $D$ has nonempty
interior, they are mutually singular.
\end{theorem}
\noindent\emph{Sketch of proof} (Section~\ref{sec:identifiability}). By the Feldman--H\'ajek theorem in the form of
\citet[Ch.~III]{IbragimovRozanov1978} and \citet[Theorem~6.4.6]{Bogachev1998}, the laws on an open set $U$ are equivalent or mutually singular, and
they are equivalent exactly when the covariance operators $\mathcal C,\mathcal C'$ of $Y$ on $L^2(U)$ define equivalent norms and
$\mathcal T-I$ is Hilbert--Schmidt, with $\mathcal T$ the closure of $\mathcal C^{-1/2}\mathcal C'\mathcal C^{-1/2}$. With $r=f_{\theta'}/f_\theta-1$,
$\mathcal T-I$ is unitarily equivalent to the compression of multiplication by $r$ to the closed span of the Fourier transforms of functions
supported in $U$. If the jets agree, $|r|\le C|\omega|^{-\gamma_{J+1}}$ by (B1), so $\int r^2<\infty$ since $2\gamma_{J+1}>d$, and a pointwise bound on that span gives
$\|\mathcal T-I\|_{\HS}^2\le C_U\int r^2$; this is the condition of \citet[Theorem~4]{SkorokhodYadrenko1973}. If the jets differ, let $\gamma^*$ be the order of the first differing jet coefficient; the diagonal
entries of $\mathcal T-I$ on normalized tapered cosines $\mathrm{Re}(\chi e^{ik\cdot t})$, $k\in\Kp$ (Section~\ref{sec:estimator}), are of order $|k|^{-\gamma^*}$ on a cone of frequencies with $2\gamma^*\le d$, and a Bessel
bound shows that $\|\mathcal T-I\|_{\HS}=\infty$, without any sign condition.

\begin{remark}[The jet structure is needed]\label{rem:jetneeded}
Theorem~\ref{thm:dichotomy} cannot be restated in terms of the size of $f_{\theta'}-f_\theta$ alone: outside Assumption~\ref{ass:B}, a large
spectral difference need not give singular laws, and the answer can even depend on the domain. In $d=1$, the covariances $e^{-|t|}$ and
$(1-|t|)_+$ have spectral densities $1/\{\pi(1+\omega^2)\}$ and $(1-\cos\omega)/(\pi\omega^2)$, with the same leading coefficient $1/\pi$; the
second also has an oscillating term of the same order, produced by its kink at lag $1$, so it violates Assumption~\ref{ass:B}. Their laws on
$[0,T]$ are equivalent for $T\le1$ and mutually singular for $T>1$ \citep{Stein1999}. More generally, changing a covariance only at lags
longer than the diameter of $D$ leaves the law on $D$ unchanged, yet can make $\int(f'/f-1)^2$ infinite, where $f$ and $f'$ are the two spectral densities (Proposition~\ref{prop:oscill} in
the Supplementary Material, a version of \citealp[Remark~6]{Krasnitskii1994}). Hence the condition $\int(f'/f-1)^2<\infty$ is sufficient but
in general not necessary for equivalence \citep[p.~120]{Stein1999}, contrary to \citet[Ch.~III, Thm.~17]{IbragimovRozanov1978}; under
Assumption~\ref{ass:B} for both parameters it is also necessary.
\end{remark}

\subsection{Fisher information along the jet}\label{sec:fisher}
Theorem~\ref{thm:dichotomy} compares two fixed parameter values. We now look instead at a single
value $\theta$ and ask how well the data distinguish it from nearby values $\theta+s\Delta$, as measured by the Fisher information in the
direction $\Delta$. Theorem~\ref{thm:fisher} below shows that this information is infinite when a change of $\theta$ in the
direction $\Delta$ changes the $d$-jet, and finite when it leaves the $d$-jet unchanged. This is the counterpart
of Theorem~\ref{thm:dichotomy} at a single parameter value.

For the path of $Y$ on a bounded open set $D$, let $\mathcal C_\theta$ be the covariance operator of $Y$ on $L^2(D)$ and
$\partial_\Delta\mathcal C_\theta$ its derivative in the direction $\Delta$. The Fisher information in the direction $\Delta$ is
\[
\mathcal I_\infty(\theta)[\Delta]=\tfrac12\big\|\mathcal C_\theta^{-1/2}(\partial_\Delta\mathcal C_\theta)\mathcal C_\theta^{-1/2}\big\|_{\HS}^2\in[0,\infty],
\]
the infinite-dimensional analogue of the Gaussian information $\frac12\operatorname{tr}(C^{-1}\dot CC^{-1}\dot C)$; the sketch of proof
below makes these objects precise.

\begin{theorem}[Fisher information along the jet]\label{thm:fisher}
Let the family $\{f_\theta\}$ satisfy Assumption~\ref{ass:A} and part (B1) of Assumption~\ref{ass:B}, and let $\theta\in\Theta$. Let $s_\Delta=\partial_\Delta f_\theta/f_\theta$, and
assume that $|s_\Delta|\le C$, and that for $|\omega|\ge1$
$\partial_\Delta f_\theta(\omega)=\sum_{j=0}^J\partial_\Delta c_j(\theta,\omega/|\omega|)|\omega|^{-2\beta-\gamma_j}+R_{\Delta}(\omega)$ with
$\partial_\Delta c_j(\theta,\cdot)\in C^2(S^{d-1})$ and $|R_\Delta(\omega)|\le C|\omega|^{-2\beta-\gamma_{J+1}}$; the $\partial_\Delta c_j$ are defined by this expansion. Here
$\partial_\Delta M_d(\theta)=(\partial_\Delta c_0,\dots,\partial_\Delta c_J)$; no positivity of $\partial_\Delta c_0$ is required.
\begin{enumerate}
\item[(a)] If $\partial_\Delta M_d(\theta)\neq0$ then $\mathcal I_\infty(\theta)[\Delta]=\infty$.
\item[(b)] If $\partial_\Delta M_d(\theta)=0$ then $\mathcal I_\infty(\theta)[\Delta]\le C_D\int(\partial_\Delta\log f_\theta)^2d\omega<\infty$.
\end{enumerate}
\end{theorem}
\noindent\emph{Sketch of proof} (Section~\ref{sec:identifiability}). We first make the definitions precise. Let
$\partial_\Delta\mathcal C_\theta$ be the operator on $L^2(D)$ with kernel $\int e^{i\omega\cdot(t-s)}\partial_\Delta f_\theta(\omega)\,d\omega$. If
$s\mapsto f_{\theta+s\Delta}(\omega)$ is differentiable for $|s|\le s_0$ with $\sup_{|s|\le s_0}|\partial_s f_{\theta+s\Delta}|\le Cf_\theta$, then
$\partial_\Delta f_\theta$ is the derivative of $f_{\theta+s\Delta}$ at $s=0$ and $\partial_\Delta\mathcal C_\theta$ is the derivative of
$\mathcal C_{\theta+s\Delta}$ in operator norm: since $|\hat\psi|^2\le|D|\,\|\psi\|^2$ for the Fourier transform
$\hat\psi(\omega)=\int\psi(t)e^{-i\omega\cdot t}\,dt$ of $\psi\in L^2(D)$,
$\|\mathcal C_{\theta+s\Delta}-\mathcal C_\theta-s\,\partial_\Delta\mathcal C_\theta\|\le|D|\int|f_{\theta+s\Delta}-f_\theta-s\,\partial_\Delta f_\theta|\,d\omega=o(s)$
by dominated convergence. The operator $\mathcal C_\theta^{-1/2}(\partial_\Delta\mathcal C_\theta)\mathcal C_\theta^{-1/2}$ is the operator $\mathcal A$
defined by the form $\langle \mathcal A\mathcal C_\theta^{1/2}\psi,\mathcal C_\theta^{1/2}\psi'\rangle=\langle(\partial_\Delta\mathcal C_\theta)\psi,\psi'\rangle$,
which is bounded when $|\partial_\Delta f_\theta|\le Cf_\theta$; we set $\mathcal I_\infty=\infty$ if the form is unbounded. Part (a) repeats the singularity half of Theorem~\ref{thm:dichotomy}
with $\partial_\Delta f_\theta$ in place of $f_{\theta'}-f_\theta$: on the normalized tapered cosines, which form a Bessel sequence, the
diagonal entries of $\mathcal A$ are of order $|k|^{-\gamma}$ on a cone of frequencies with $2\gamma\le d$, and since only their squares
enter, no sign condition is needed. Part (b) follows from a pointwise bound on the Fourier transforms of functions supported in $D$, as in
the equivalence half of Theorem~\ref{thm:dichotomy}.

Hence, in coordinates in which the expansion hypothesis holds with
$\partial_\Delta c_j$ the derivatives of the jet coefficients, the operator information is infinite exactly along the jet and finite along the
nuisance. We do not prove that $\mathcal I_\infty$ equals the limit of the Fisher
informations of finite designs, nor that the normalized jet block of the information has the limit of Theorem~\ref{thm:clt}.
\section{Estimation}\label{sec:results}
Section~\ref{sec:estimator} constructs the estimator. Sections~\ref{sec:clt} and~\ref{sec:unknownbeta} treat the field observed
continuously on $D$: Theorems~\ref{thm:clt} and~\ref{thm:unknownbeta}, with known and unknown smoothness, respectively, isolate how the
structure of the $d$-jet determines the rates and the limiting covariance, separately from the effects of sampling.
Section~\ref{sec:grid} treats observations on a regular grid, the standard setting for periodogram-based methods under fixed-domain
asymptotics \citep{Stein1995,LimStein2008,WuLimXiao2013,SimasWallin2026}, and Theorem~\ref{thm:grid} adds the effects of sampling on a grid.

\subsection{The estimator}\label{sec:estimator}
The estimator has three steps. First, the spectral density is written as a combination of known functions $b_0,\dots,b_J$,
a \emph{basis} whose high-frequency expansions reproduce the jet terms (for a Mat\'ern model, for example, spectral densities of the same form with
an arbitrary fixed range), plus a remainder without jet terms; the
coefficients of this combination are the $d$-jet in the coordinates of the basis. Second, the data are transformed into localized
Fourier coefficients $X_k$, obtained with a taper; the mean of $|X_k|^2$ is the spectral density averaged around the frequency $k$, and is
therefore linear in the coefficients, with known regressors given by the same average of the $b_j$. Third, the coefficients are
estimated by ordinary least squares of $|X_k|^2$, suitably normalized, on these regressors over the frequencies up to $N$.

\begin{assumption}[Basis]\label{ass:C}
$b_0,\dots,b_J$ are bounded, measurable and even, with $b_0\asymp(1+|\omega|)^{-2\beta}$. There are even functions
$e_0,\dots,e_J\in C^2(S^{d-1})$, none identically zero, with $e_0>0$, and a unit upper triangular matrix $T$ such that for $|\omega|\ge1$, $|a|\le2$,
\[
\Big|\partial^a_\omega\Big\{b_j(\omega)-\sum_{i=j}^{J}T_{ji}\,e_i(\omega/|\omega|)\,|\omega|^{-2\beta-\gamma_i}\Big\}\Big|\le
C|\omega|^{-2\beta-\gamma_{J+1}-|a|}.
\]
For an isotropic basis $e_i\equiv1$.
\end{assumption}
\paragraph{Choice of basis and the estimand} In practice one takes family members at a fixed, possibly wrong, nuisance value; for Mat\'ern in $d=4$,
$b_0=(\alpha_b^2+|\omega|^2)^{-\beta}$ and $b_1=(\alpha_b^2+|\omega|^2)^{-\beta-1}$ satisfy Assumption~\ref{ass:C} with
$T_{01}=-\beta\alpha_b^2$, for any fixed $\alpha_b>0$ chosen by the user, which need not equal the true inverse range $\alpha$ (the subscript $b$
stands for basis). We call the basis \emph{compatible} with $\theta$ if the jet coefficients are multiples of the basis direction
functions: $c_i(\theta,y)=c_i(\theta)\,e_i(y)$ for scalar amplitudes $c_i(\theta)$, $i=0,\dots,J$. In the isotropic case ($c_i$ constant and
$e_i\equiv1$) every basis satisfying Assumption~\ref{ass:C} is compatible, and the amplitudes are the jet itself. For a compatible basis, Assumptions~\ref{ass:B}--\ref{ass:C} give
\[
f_\theta=\sum_{j=0}^{J}\mu_j b_j+\tilde R_\theta,\qquad \mu=T^{-\top}c(\theta),
\]
where $c(\theta)=(c_0(\theta),\dots,c_J(\theta))^\top$ is the vector of amplitudes. Indeed, with this $\mu$ the coefficient of
$|\omega|^{-2\beta-\gamma_i}$ in the expansion of $\sum_j\mu_jb_j$ is $\sum_{j\le i}\mu_jT_{ji}e_i=(T^\top\mu)_ie_i=c_i(\theta,\cdot)$, the same as in
$f_\theta$, so the difference $\tilde R_\theta=f_\theta-\sum_j\mu_jb_j$ has no jet terms; moreover, by (B1)--(B2) and Assumption~\ref{ass:C}, it is
bounded, and it and its derivatives satisfy $|\partial^a\tilde R_\theta(\omega)|\le C|\omega|^{-2\beta-\gamma_{J+1}-|a|}$ for $|\omega|\ge1$
and $|a|\le2$. The estimand is the vector
$\mu$ of basis coordinates. It depends on the basis through the known matrix $T$, except for $\mu_0=c_0(\theta)>0$, and the amplitudes are recovered as
$c(\theta)=T^\top\mu$.

\paragraph{Localized coefficients} Let $\chi$ be a fixed, real, infinitely differentiable function, not identically zero, whose support is a
closed subset of the interior of $D$ contained in a cube of side $L$, let
$\Lambda=(2\pi/L)\Z^d$, let $\Kp$ be the lexicographically positive half of $\Lambda\setminus\{0\}$, and set
\[
X_k=\int\chi(t)e^{-ik\cdot t}Y(t)\,dt,\qquad \KN=\{k\in\Kp: K_0\le|k|\le N\},
\]
with $K_0>0$ fixed, the integral being a mean-square integral. The function $\chi$ is a taper: it restricts the field to the observed
domain and goes smoothly to zero at its boundary, so that its Fourier transform decays faster than any power of the frequency and
$|X_k|^2$ reflects mainly the spectral density near the frequency $k$.
With $\hat\chi(\omega)=\int\chi(t)e^{-i\omega\cdot t}\,dt$ the Fourier transform of $\chi$, the mean of $|X_k|^2$ is the spectral density
averaged by the window $|\hat\chi(\omega-k)|^2$ around $k$, so by the decomposition above
\[
\E|X_k|^2=\int f_\theta(\omega)|\hat\chi(\omega-k)|^2\,d\omega=\sum_{j=0}^J\mu_jB_j(k)+\int\tilde R_\theta(\omega)|\hat\chi(\omega-k)|^2\,d\omega,
\]
with the computable functions $B_j(k)=\int b_j(\omega)|\hat\chi(\omega-k)|^2\,d\omega$; the last term is negligible.

\paragraph{Least-squares estimator} The mean of $|X_k|^2$ is thus linear in $\mu$, with known regressors $B_j(k)$, and the standard
deviation of $|X_k|^2$ is of the order of its mean, hence of $B_0(k)$. Dividing by $B_0(k)$ makes the errors comparable across frequencies:
with $Z_k=|X_k|^2/B_0(k)$ and $a_j(k)=B_j(k)/B_0(k)$, the mean of $Z_k$ is $\sum_j\mu_ja_j(k)$ up to a negligible term. The estimator
is the ordinary least-squares fit of $Z_k$ on $a(k)=(a_0(k),\dots,a_J(k))^\top$ over the frequencies in $\KN$:
\[
\hat\mu_N=H_N^{-1}\sum_{k\in\KN}a(k)Z_k,\qquad H_N=\sum_{k\in\KN}a(k)a(k)^\top.
\]

\subsection{Central limit theorem}\label{sec:clt}
Here the path of $Y$ is observed on $D$, and $N\to\infty$ is the frequency cutoff of Section~\ref{sec:estimator}: the
estimator uses the localized Fourier coefficients up to frequency $N$. The cutoff plays the role of the sampling resolution; for data on a
grid of spacing $h$ it becomes $N=c\pi/h$, with $n\asymp h^{-d}$ observations (Section~\ref{sec:grid}).

The coordinates of $\hat\mu_N$ converge at different rates, and we normalize each by the corresponding diagonal entry of the Gram
matrix $H_N$: let $D_N=\diag(H_N)$, whose growth in $N$ is given in Theorem~\ref{thm:clt}. Let
$\rho_\chi(m)=\int\chi^2(t)e^{-im\cdot t}\,dt\big/\int\chi^2$ for $m\in\Lambda$, and
\[
\kappa_\chi=\sum_{m\in\Lambda}|\rho_\chi(m)|^2=\frac{L^d\int\chi^4}{(\int\chi^2)^2}\ \ge 1 .
\]

\begin{theorem}[Asymptotic normality]\label{thm:clt}
For the path of $Y$ observed on $D$, under Assumptions~\ref{ass:A}--\ref{ass:C}, with a basis compatible with $\theta$, $K_0>0$ and $\chi$ fixed,
as $N\to\infty$,
\[
D_N^{1/2}(\hat\mu_N-\mu)\ \Rightarrow\ \mathcal N\big(0,\ \mu_0^2\,\kappa_\chi\,G^{-1}\big).
\]
Let $\tilde e_i=e_i/e_0$ and $\Upsilon_{ij}=\langle\tilde e_i,\tilde e_j\rangle/(\|\tilde e_i\|\,\|\tilde e_j\|)$, where
$\langle u,w\rangle=\int_{S^{d-1}}u(y)w(y)\,d\sigma(y)$ integrates over all directions with the surface measure $\sigma$ of the unit sphere
(arc length for $d=2$, area for $d=3$), and $\|u\|^2=\langle u,u\rangle$. Then for $\gamma_i,\gamma_j<d/2$
\[
G_{ij}=\Upsilon_{ij}\,\frac{\sqrt{(d-2\gamma_i)(d-2\gamma_j)}}{d-\gamma_i-\gamma_j},
\]
and, if $\gamma_J=d/2$, $G_{iJ}=G_{Ji}=\mathbf 1\{i=J\}$. Moreover
\[
D_{N,jj}\sim \tfrac12\|\tilde e_j\|^2\,(L/2\pi)^d\times
\begin{cases} N^{d-2\gamma_j}/(d-2\gamma_j), & \gamma_j<d/2,\\ \log N, & \gamma_j=d/2.\end{cases}
\]
In the isotropic case $\Upsilon_{ij}=1$ and $\|\tilde e_j\|^2=|S^{d-1}|$.
Given the direction functions $e_i$, the limiting covariance does not depend on the nuisance values used in the basis (and $e_i$ is determined by $\theta$, up to a scalar factor that does not affect $G$, whenever $c_i(\theta)\ne0$); these enter only through the
centering $\mu=T^{-\top}c(\theta)$. The estimator $\hat c=T^\top\hat\mu_N$ of the amplitudes (in the isotropic case, of the jet) has the same limit: $D_N^{1/2}(\hat c-c)\Rightarrow\mathcal N(0,\mu_0^2\kappa_\chi G^{-1})$.
\end{theorem}
Indeed, $D_N^{1/2}T^\top D_N^{-1/2}\to I$, because its off-diagonal entries are $T_{ij}(D_{N,jj}/D_{N,ii})^{1/2}$ with $i<j$, and these tend to $0$.

\noindent\emph{Sketch of proof} (Section~\ref{sec:proofs}). The coefficients $X_k$ are nearly independent at distinct frequencies: under
Assumption~\ref{ass:A} their covariances and pseudo-covariances decay faster than any power of $|k\mp\ell|$, relative to $\sqrt{v_kv_\ell}$, where $v_k=\E|X_k|^2$.
Under Assumption~\ref{ass:B}, smoothing a symbol by $|\hat\chi|^2$ changes it only at relative order $|k|^{-2}$, so $\E Z_k=\sum_j\mu_ja_j(k)$ up
to the remainder, with $a_j(k)\approx\tilde e_j(k/|k|)|k|^{-\gamma_j}$; the correlations between neighboring coefficients converge to those of
the taper, which produces the factor $\kappa_\chi$; and lattice sums of homogeneous functions converge to integrals, which gives $D_N$ and
$G$. The remainder then contributes a bias that vanishes after normalization because $\gamma_{J+1}>d/2$; the variance of every linear
combination of the normalized estimator converges; and, since the estimator is a quadratic form in a Gaussian vector whose largest
normalized eigenvalue tends to zero, its cumulants of order three and higher vanish. The boundary case $\gamma_J=d/2$ differs only in the
logarithmic growth of $D_{N,JJ}$.

\begin{remark}[Finite-$N$ variance]\label{rem:finiteN}
The limit is approached slowly, for several reasons detailed in Section~\ref{app:details}; notably, the boundary block of the normalized
Gram matrix converges to that of $G$ only at rate $(\log N)^{-1/2}$. For inference at a given $N$ we recommend the sandwich approximation
\[
\Var(\hat\mu_N)\approx\kappa_\chi\,H_N^{-1}\Big(\sum_{k\in\KN}\hat w_k^2\,a(k)a(k)^\top\Big)H_N^{-1},\qquad\hat w_k=\sum_j\hat\mu_jB_j(k)/B_0(k),
\]
which matches the simulated variances far better than $\mu_0^2\kappa_\chi H_N^{-1}$ (Section~\ref{sec:numerics}; details in Section~\ref{app:details}).
\end{remark}

The matrix $G$ is the entrywise product of $\Upsilon$, the correlation matrix of the functions $\tilde e_i$, and a positive diagonal
rescaling of the Cauchy matrix $[1/(x_i+x_j)]$ with $x_i=d/2-\gamma_i>0$. The latter is positive definite and $\Upsilon$ is positive
semidefinite with unit diagonal, so $G$ is positive definite by the Schur product theorem.

We now apply Theorems~\ref{thm:dichotomy} and~\ref{thm:clt} to specific families. Each of the following corollaries states both what is
identifiable and how it is estimated, since both follow from the same expansion.

\begin{corollary}[Mat\'ern in every dimension]\label{cor:materall}
Let $f_\theta(\omega)=C_\nu\phi(\alpha^2+|\omega|^2)^{-\beta}$, where $C_\nu=\Gamma(\nu+d/2)/\{\pi^{d/2}\Gamma(\nu)\}$, $\phi=\sigma^2\alpha^{2\nu}$, $\beta=\nu+d/2$ and $\nu>0$ known. For $|\omega|>\alpha$,
\[
f_\theta(\omega)=C_\nu\phi\sum_{j\ge0}\binom{-\beta}{j}\alpha^{2j}|\omega|^{-2\beta-2j},
\]
a convergent expansion whose remainders satisfy the symbol bounds of Assumption~\ref{ass:B}. Thus $\gamma_j=2j$, and the $d$-jet is
$c_j=C_\nu\phi\binom{-\beta}{j}\alpha^{2j}$ for $j\le d/4$. Consequently:
\begin{enumerate}
\item \emph{Identifiability} (Theorem~\ref{thm:dichotomy}, on a domain with nonempty interior, $\alpha,\sigma^2>0$). For $d\le3$ the jet is $c_0=C_\nu\phi$, so only $\phi=\sigma^2\alpha^{2\nu}$ is microergodic
\citep{Zhang2004}. For $d\ge4$ it contains $c_1=-C_\nu\beta\phi\alpha^2$, so $\alpha$, and hence $\sigma^2$, is microergodic: $d=4$
\citep{Pillai2026}, $d\ge5$ \citep{Anderes2010}. For $d\ge8$ the jet also contains $c_2$, but
$c_2$ is again a function of $(\phi,\alpha^2)$: all parameters are already microergodic from $d=4$ on, and larger jets identify nothing new.
\item \emph{Estimation} (Theorem~\ref{thm:clt}, with basis $b_j=(\alpha_b^2+|\omega|^2)^{-\beta-j}$). $\hat\phi$ converges at rate $N^{-d/2}$
in every dimension. $\hat\alpha^2=\alpha_b^2-\hat\mu_1/(\beta\hat\mu_0)$ converges at rate $(\log N)^{-1/2}$ for $d=4$
(Corollary~\ref{cor:matern}), and at rate $N^{-(d/2-2)}$ for $5\le d\le7$, with asymptotic variance
$\kappa_\chi[G^{-1}]_{11}/(\beta^2D_{N,11})$, by Theorem~\ref{thm:clt} and the delta method (the error of $\hat\mu_0$ is of smaller order). For $d\ge8$ the jet is
over-identified: $\hat\alpha^2$ can be taken from $\hat\mu_1/\hat\mu_0$, which converges at rate $N^{-(d/2-2)}$, and could be combined with
$\hat\mu_2/\hat\mu_0$; we do not pursue the optimal combination.
\end{enumerate}
\end{corollary}
\begin{proof}
The binomial series of $(1+\alpha^2|\omega|^{-2})^{-\beta}$ converges for $|\omega|>\alpha$. For $|\omega|\ge2\alpha$ the truncation error after
$J$ terms and its derivatives of order $|a|\le2$ are bounded by $C|\omega|^{-2\beta-2(J+1)-|a|}$, by the tail bound of the convergent series
and its termwise derivatives. On the compact shell $1\le|\omega|\le2\alpha$ both $f_\theta$ and the truncated sum are smooth and bounded, so
the same bound holds there with a larger constant. Assumption~\ref{ass:A} is immediate. The map
$(\phi,\alpha^2)\mapsto(c_0,c_1)$ is injective on $\{\phi>0,\alpha>0\}$. Apply Theorem~\ref{thm:dichotomy} and Theorem~\ref{thm:clt}, the
latter with the basis $b_j=(\alpha_b^2+|\omega|^2)^{-\beta-j}$, $j\le J=\lfloor d/4\rfloor$, which satisfies Assumption~\ref{ass:C} with the unit upper
triangular $T_{ji}=\binom{-\beta-j}{i-j}\alpha_b^{2(i-j)}$ and remainder of relative order $2(J+1)>d/2$, and the delta method.
\end{proof}

\begin{remark}[Why $d=4$ is the threshold for Mat\'ern]\label{rem:whyd4}
At high frequencies, the range affects the Mat\'ern spectral density only through a correction smaller than the leading term by a
factor $|\omega|^{-2}$: $f_\theta(\omega)=C_\nu\phi|\omega|^{-2\beta}\{1-\beta\alpha^2|\omega|^{-2}+O(|\omega|^{-4})\}$, where the leading term depends on
$\sigma^2$ and $\alpha$ only through $\phi=\sigma^2\alpha^{2\nu}$. For a frequency magnitude $\rho$, about $\rho^{d-1}$ nearly uncorrelated
coefficients have $|k|\approx\rho$, each carrying information of order $\rho^{-4}$ about $\alpha^2$, so the information up to frequency $N$ is of order
$\int_1^N\rho^{d-5}d\rho$: bounded for $d\le3$, $\log N$ for $d=4$, and $N^{d-4}$ for $d\ge5$. The same count with $|\omega|^{-\gamma_j}$ gives the
rule $2\gamma_j\le d$ of Theorem~\ref{thm:dichotomy} (Section~\ref{app:details}).
\end{remark}

\begin{corollary}[Mat\'ern range in $d=4$]\label{cor:matern}
In the setting of Theorem~\ref{thm:clt} (continuous data on $D$, fixed taper $\chi$, $K_0>0$, frequency cutoff $N$), let $d=4$, $\nu>0$, $\beta=\nu+2$, and use the basis $b_j=(\alpha_b^2+|\omega|^2)^{-\beta-j}$, $j=0,1$, with a fixed $\alpha_b>0$. Then
$\gamma_1=2=d/2$, $\mu_0=C_\nu\phi$ with $\phi=\sigma^2\alpha^{2\nu}$, and
$\mu_1=-\mu_0\beta(\alpha^2-\alpha_b^2)$. The estimator $\hat\alpha^2=\alpha_b^2-\hat\mu_1/(\beta\hat\mu_0)$ satisfies
\[
\sqrt{\log N}\,(\hat\alpha^2-\alpha^2)\ \Rightarrow\ \mathcal N\Big(0,\ \frac{16\pi^2\int\chi^4}{\beta^2(\int\chi^2)^2}\Big).
\]
\end{corollary}
\begin{proof}
By Theorem~\ref{thm:clt}, $\Var(\hat\mu_1)\approx\mu_0^2\kappa_\chi/H_{N,11}$ with
$H_{N,11}\sim\pi^2(L/2\pi)^4\log N$ (note $\tfrac12|S^3|=\pi^2$), while $\hat\mu_0$ converges at rate $N^{-2}$. The delta
method gives the variance $\kappa_\chi(2\pi/L)^4/(\beta^2\pi^2)$, and $L$ cancels.
\end{proof}

\begin{remark}[Efficiency relative to the Whittle information]\label{rem:efficiency}
Let $\mathrm{eff}(\chi)=(\int\chi^2)^2/(|D|\int\chi^4)\le1$, which can be made arbitrarily close to $1$. The limiting covariance in
Theorem~\ref{thm:clt} equals $\mathrm{eff}(\chi)^{-1}$ times the inverse Whittle information on the frequencies used
(Section~\ref{app:details}); for Mat\'ern in $d=4$ the variance of $\hat\alpha^2$ tends to $16\pi^2/(|D|\beta^2\log N)$ as $\mathrm{eff}(\chi)\to1$.
\end{remark}

\begin{corollary}[Other families]\label{cor:families}
Theorems~\ref{thm:dichotomy} and~\ref{thm:clt} apply to the following families (full statements and conditions in Section~\ref{app:details}):
\begin{enumerate}
\item \emph{Generalized Cauchy} $\sigma^2(1+(|x|/a)^\delta)^{-\beta_c/\delta}$, with variance $\sigma^2$, range $a$, and $\delta\in(0,2)$ and $\beta_c>d$
known, so that $\beta=(d+\delta)/2$: $\sigma^2$ and $a$ are separately microergodic, and
asymptotically normal estimators exist, if and only if some $j\ge2$ has $(j-1)\delta\le d/2$ and $j\delta\notin2\mathbb N$; otherwise only
$\sigma^2a^{-\delta}$ is microergodic, as found by \citet[Theorem~4]{BevilacquaFaouzi2019} for $\delta\in(d/2,2)$, $d\le3$.
\item \emph{Mat\'ern mixtures} $\sum_lw_l\sigma_l^2M(\nu_l,\alpha_l)$ with known $\nu_l$, where $M(\nu,\alpha)$ is the Mat\'ern correlation with
smoothness $\nu$ and inverse range $\alpha$: the microergodic parameters are the functions of the jet coefficients, each
coefficient estimable at the rate of its relative order, including the boundary case $d=4$ of the unit-gap setting of \citet{MixtureIdent2023}.
\item \emph{Geometric anisotropy} $C_\nu\phi(\alpha^2+|A\omega|^2)^{-\beta}$: the jet identifies $\phi^{-1/\beta}A^\top A$ in every dimension and
$\alpha^{-2}A^\top A$ when $d\ge4$. With the shape $\Omega=A^\top A/|\det A|^{2/d}$ known, the basis $b_j=(\alpha_b^2+\omega^\top\Omega\omega)^{-\beta-j}$ is
compatible, and in $d=4$ the estimator of $\alpha^2/|\det A|^{2/d}$ has the limit of Corollary~\ref{cor:matern}.
\end{enumerate}
\end{corollary}

\subsection{Unknown smoothness}\label{sec:unknownbeta}
Like the Mat\'ern identification results discussed in Section~\ref{sec:intro}, Theorems~\ref{thm:dichotomy}--\ref{thm:clt} assume that the smoothness is known. Theorem~\ref{thm:unknownbeta}
below removes this assumption. It is an extension, not a generalization of Theorem~\ref{thm:clt}: it needs Assumption~\ref{ass:D} and a pilot
estimator, and when the smoothness is known the estimator of Theorem~\ref{thm:clt} is more efficient.
Here the smoothness is the exponent $\beta$ of the leading term $|\omega|^{-2\beta}$, so far assumed known; for Mat\'ern, $\beta=\nu+d/2$,
and unknown smoothness means unknown $\nu$. The results below apply to any family satisfying Assumption~\ref{ass:D}, isotropic or anisotropic with a compatible
basis, with Mat\'ern as the main example (Corollary~\ref{cor:materbeta}).
Estimators of the smoothness under fixed-domain asymptotics include increment-based ones \citep{KentWood1997,ChanWood2000,Loh2015} and
periodogram-based ones \citep{WuLimXiao2013,WuLim2016}. For joint estimation of the leading coefficient and the smoothness,
\citet{Petit2025} treats a periodized Mat\'ern model, \citet{KotharkarStein2025} moment estimators in $d=2$, and \citet{SimasWallin2026}
maximum likelihood on regular grids. For the latter, with $n\asymp N^d$ observations, the errors are of order $N^{-d/2}\log N$ and $N^{-d/2}$, with perfectly
correlated limits after normalization, which matches the centering below; the near-perfect correlation of the two estimators was
already noted by \citet{Stein1993b,Stein1995}. Here
the smoothness is a nuisance parameter for the higher jet coefficients.
\begin{assumption}[Smoothness dependence]\label{ass:D}
$\beta$ ranges over an open interval $\mathcal B$ containing the true value. The true density satisfies Assumptions~\ref{ass:A}--\ref{ass:B}
at the true $\beta$. For each $\beta\in\mathcal B$ the basis $b_j(\cdot;\beta)$ satisfies Assumption~\ref{ass:C} with exponent $2\beta$, with
constants uniform on compact subsets of $\mathcal B$ (the direction functions $e_i$ may depend on $\beta$); all constants below, and
$\|\ell_j(\cdot;\beta)\|_{C^2}$ (the norm of $C^2(S^{d-1})$, the maximum of the function and its first two derivatives), are likewise locally uniform in $\beta$. Moreover
$\beta\mapsto b_j(\omega;\beta)$ is $C^3$; the derivatives $\partial^r_\beta b_j$, $r\le3$, are bounded on $\R^d$, locally uniformly in $\beta$, and
satisfy $|\partial^a_\omega\partial^r_\beta b_j(\omega)|\le C|\omega|^{-2\beta-\gamma_j-|a|}(1+\log|\omega|)^r$ for $|\omega|\ge1$, $|a|\le2$; and there are even
functions $\ell_j(\cdot;\beta)\in C^2(S^{d-1})$ such that
\[
\partial_\beta b_j=\big\{-2\log|\omega|+\ell_j(\omega/|\omega|)\big\}\,b_j+e_{j,1}\qquad(|\omega|\ge1),
\]
where $|\partial^a_\omega e_{j,1}(\omega)|\le C|\omega|^{-2\beta-\gamma_j-2-|a|}(1+\log|\omega|)$ for $|\omega|\ge1$ and $|a|\le2$. In the isotropic
case one can take $\ell_j=0$.
\end{assumption}

Let now $\beta$ be unknown, with basis functions $b_j(\cdot;\beta)$ satisfying Assumption~\ref{ass:D}:
Assumption~\ref{ass:C} locally uniformly in $\beta$, and $\partial_\beta b_j=\{-2\log|\omega|+\ell_j\}\,b_j$ up to symbols of lower order. Given a
pilot $\tilde\beta$, define $\hat\theta=(\hat\mu,\hat\beta)$ by one Gauss--Newton step from $(\tilde\mu,\tilde\beta)$, where
$\tilde\mu$ is the estimator of Section~\ref{sec:estimator} at $\tilde\beta$, for the weighted least-squares criterion
$\sum_{k\in\KN}\{|X_k|^2-\sum_j\mu_jB_j(k;\beta)\}^2/B_0(k;\tilde\beta)^2$. The linearized regressor for $\beta$ is
$\lambda(k)\approx-\mu_0\{2\log|k|-\ell_0(k/|k|)\}$; write $\lambda_N(k)=-\mu_0\{2\log(|k|/N)-\ell_0(k/|k|)\}$ for its centered version, the part
$-2\mu_0\log N$ being absorbed by $\mu_0$. Two pilots are available. The \emph{log-periodogram} estimator $\tilde\beta=-\frac12\hat s$, with $\hat s$ the
least-squares slope of $\log|X_k|^2$ on $\log|k|$ over $\{k\in\Kp:N/2<|k|\le N\}$ (Lemma~\ref{lem:pilot}), is for isotropic models. The
\emph{ratio} estimator $\tilde\beta=-\{2\log2\}^{-1}\,\overline{\log(|X_{2k}|^2/|X_k|^2)}$, the average being over $\{k\in\Kp:N/4<|k|\le N/2\}$, compares
each frequency with its double, along the same direction, so that direction-dependent factors cancel; it applies to anisotropic models as
well (Lemma~\ref{lem:ratiopilot}).

\begin{theorem}[Unknown smoothness]\label{thm:unknownbeta}
Assume the conditions of Theorem~\ref{thm:clt}, Assumption~\ref{ass:D}, and $\tilde\beta-\beta=o_P(N^{-d/4}(\log N)^{-3/2})$; by
Lemmas~\ref{lem:pilot} and~\ref{lem:ratiopilot}, the log-periodogram pilot (isotropic case) and the ratio pilot satisfy this whenever
$\min(\gamma_1,2)>d/4$, with $\gamma_1$ read as $\gamma_{J+1}$ when $J=0$ (for Mat\'ern, $d<8$). Let $H^{\mathrm e}_N$ be the Gram matrix
of the regressors $(a_0,\dots,a_J,\lambda_N)$ over $\KN$ and $D^{\mathrm e}_N$ its diagonal, so that
$D^{\mathrm e}_{N,\beta\beta}\sim\mu_0^2\cdot\frac12(L/2\pi)^dN^d\int_{S^{d-1}}\int_0^1\{2\log\rho-\ell_0(y)\}^2\rho^{d-1}d\rho\,d\sigma(y)$. Then
\[
D^{\mathrm e\,1/2}_N\big(\hat\mu_0^{\mathrm c}-\mu_0,\ \hat\mu_1-\mu_1,\dots,\hat\mu_J-\mu_J,\ \hat\beta-\beta\big)
\Rightarrow\mathcal N\big(0,\ \mu_0^2\kappa_\chi\,G_{\mathrm e}^{-1}\big),
\]
where $\hat\mu_0^{\mathrm c}=\hat\mu_0-2\hat\mu_0(\hat\beta-\beta)\log N$ is the leading coefficient re-centered at $|k|=N$ (a reparametrized
coordinate involving the unknown $\beta$; the version with $\mu_0$ in place of $\hat\mu_0$ in the correction differs from it by
$O_P(N^{-d}\log^2N)$). The matrix $G_{\mathrm e}$ extends
$G$ by a row and a column for $\beta$. It is the normalized Gram matrix, in $L^2(S^{d-1}\times(0,1),\,d\sigma(y)\,\rho^{d-1}d\rho)$, of the
functions $\tilde e_i(y)\rho^{-\gamma_i}$, $\gamma_i<d/2$, and $-\{2\log\rho-\ell_0(y)\}$ (the sign reflects that of $\lambda_N$, with $\mu_0>0$),
together with a unit diagonal block for a boundary coordinate, $(G_{\mathrm e})_{J\beta}=0$ if $\gamma_J=d/2$; it is positive definite. In the
isotropic case with $\ell_0=0$,
\[
(G_{\mathrm e})_{i\beta}=+\frac{\sqrt{(d-2\gamma_i)\,d^3/2}}{(d-\gamma_i)^2}\quad(\gamma_i<d/2),\qquad (G_{\mathrm e})_{\beta\beta}=1 .
\]
Consequently $\hat\beta-\beta=O_P(N^{-d/2})$, $\hat\mu_0-\mu_0=O_P(N^{-d/2}\log N)$, the rates of
$\hat\mu_j$, $j\ge1$, are those of Theorem~\ref{thm:clt}, and \emph{a boundary coordinate $\gamma_J=d/2$ has the same limit
as in Theorem~\ref{thm:clt}}.
\end{theorem}
\noindent\emph{Sketch of proof} (Section~\ref{app:unknownbeta}). The log-periodogram and ratio pilots have the stated rates by a Hermite-rank argument.
A one-step expansion around the pilot, in coordinates centered at $|k|=N$, reduces the problem to the linear case of Theorem~\ref{thm:clt} with
the extra regressor $\lambda_N$.

\begin{corollary}[Mat\'ern, $d=4$, unknown smoothness]\label{cor:materbeta}
Corollary~\ref{cor:matern} holds with $\nu$ unknown, the log-periodogram pilot of Lemma~\ref{lem:pilot} (valid since $d=4<8$), the basis
$(\alpha_b^2+|\omega|^2)^{-\beta-j}$ (which satisfies Assumption~\ref{ass:D}), and $\hat\alpha^2=\alpha_b^2-\hat\mu_1/(\hat\beta\hat\mu_0)$: the limit
$\mathcal N(0,16\pi^2\int\chi^4/\{\beta^2(\int\chi^2)^2\})$ is unchanged.
\end{corollary}
\begin{proof}
By Theorem~\ref{thm:unknownbeta} the boundary coordinate $\mu_1$ is asymptotically independent of $(\hat\mu_0^{\mathrm c},\hat\beta)$ and
has the limit of Theorem~\ref{thm:clt}; $\hat\beta$ and $\hat\mu_0$ converge at rates $N^{-2}$ and $N^{-2}\log N$, which are
negligible against $(\log N)^{-1/2}$ in the delta method.
\end{proof}

\begin{remark}[Slow decoupling]\label{rem:slowdecoupling}
The decoupling of the boundary coordinate in Corollary~\ref{cor:materbeta} is only logarithmic: at the resolutions of
Section~\ref{sec:numerics}, not knowing $\nu$ inflates the standard deviation of $\hat\alpha^2$ by a large factor that decreases slowly
(Section~\ref{app:details}). The first-order limit is unchanged, but for inference the sandwich of Remark~\ref{rem:finiteN}, with
$\lambda_N$ added as a regressor, should be used.
\end{remark}

Not knowing the smoothness affects mainly the non-boundary coordinates, whose variances inflate as $\gamma_1\to0$ because $1$,
$|k|^{-\gamma_1}$ and $\log|k|$ become nearly collinear (Section~\ref{app:details}).

\subsection{Observations on a grid}\label{sec:grid}
Theorems~\ref{thm:clt} and~\ref{thm:unknownbeta} assume that the field is observed at every point of $D$. Theorem~\ref{thm:grid}
treats observations on a regular grid, the setting of periodogram-based methods, and shows that the conclusions of both theorems hold for
gridded data, with aliasing changing only the limiting correlation matrices.
Suppose $Y$ is observed on $h\Z^d\cap D$, and let
\[
X_k^h=h^d\sum_{t\in h\Z^d}\chi(t)e^{-ik\cdot t}Y(t).
\]
Let $B_j^h(k)$ be the
quadratic form of $X_k^h$ under the (possibly signed) spectral density $b_j$, that is, its variance when $b_j\ge0$; it equals $\int b_{j,h}(\omega)|\hat\chi_h(\omega-k)|^2d\omega$ over a
period cell, with the aliased basis $b_{j,h}(\omega)=\sum_{p\in\Z^d}b_j(\omega+2\pi p/h)$ and
$\hat\chi_h(\xi)=\sum_{p}\hat\chi(\xi+2\pi p/h)$. Define $\hat\mu_N^h$ as in Section~\ref{sec:estimator} with $B_j^h$ in place of
$B_j$, over $\KN$ with $N=N_h=c\pi/h$ for a fixed $c\in(0,1)$. With the direction functions $e_i$ of Assumption~\ref{ass:C}, put
$\Psi_{i}(u)=\sum_{p\ne0}e_i\big((u+2\pi p)/|u+2\pi p|\big)\,|u+2\pi p|^{-2\beta-\gamma_i}$ (in the isotropic case these are the aliased power sums
that appear in the limits of \citealp{Stein1995} and \citealp{WuLimXiao2013}) and
\[
g_j(u)=\frac{e_j(u/|u|)+|u|^{2\beta+\gamma_j}\Psi_{j}(u)}{e_0(u/|u|)+|u|^{2\beta}\Psi_0(u)},\qquad 0<|u|\le c\pi .
\]
In the isotropic case $e_i\equiv1$. For unknown smoothness put, with $\ell_0$ as in Assumption~\ref{ass:D} and $y_p=(u+2\pi p)/|u+2\pi p|$,
\begin{gather*}
\Psi^{L}_0(u)=\sum_{p\ne0}\Big\{\ell_0(y_p)-2\log\frac{|u+2\pi p|}{|u|}\Big\}e_0(y_p)\,|u+2\pi p|^{-2\beta},\\
L_c(u)=\frac{\ell_0(u/|u|)\,e_0(u/|u|)+|u|^{2\beta}\Psi^{L}_0(u)}{e_0(u/|u|)+|u|^{2\beta}\Psi_0(u)},
\end{gather*}
for $0<|u|\le c\pi$;
$L_c$ is bounded and $L_c(u)-\ell_0(u/|u|)\to0$ as $u\to0$.

\begin{theorem}[Observations on a grid]\label{thm:grid}
Let $N=N_h=c\pi/h$ and $h\to0$.
\begin{enumerate}
\item[(a)] \emph{Known smoothness.} Under the assumptions of Theorem~\ref{thm:clt}, with $D_N$ the diagonal of the Gram matrix of the grid
regressors $a_j^h=B_j^h/B_0^h$ over $\KN$, $D_N^{1/2}(\hat\mu^h_N-\mu)\Rightarrow\mathcal N(0,\mu_0^2\kappa_\chi G_c^{-1})$, where for $\gamma_i,\gamma_j<d/2$
\[
(G_c)_{ij}=\frac{\int_{|u|\le c\pi}|u|^{-\gamma_i-\gamma_j}g_i(u)g_j(u)\,du}{\big(\int_{|u|\le c\pi}|u|^{-2\gamma_i}g_i^2\,du\int_{|u|\le c\pi}|u|^{-2\gamma_j}g_j^2\,du\big)^{1/2}},
\]
and $(G_c)_{iJ}=\mathbf 1\{i=J\}$ if $\gamma_J=d/2$. Moreover $D_{N,jj}\asymp h^{2\gamma_j-d}$ for $\gamma_j<d/2$ and
$D_{N,JJ}\sim\frac12\|\tilde e_J\|^2(L/2\pi)^d\log(1/h)$ if $\gamma_J=d/2$.
\item[(b)] \emph{Unknown smoothness.} Under the assumptions of Theorem~\ref{thm:unknownbeta}, with the estimator of
Section~\ref{sec:unknownbeta} computed from the gridded coefficients and the gridded bases $B_j^h(\cdot;\beta)$, and a pilot with
$\tilde\beta-\beta=o_P(h^{d/4}\{\log(1/h)\}^{-3/2})$, the conclusion of Theorem~\ref{thm:unknownbeta} holds with $G_{\mathrm e}$ replaced by
$G_{\mathrm e,c}$, the normalized Gram matrix in $L^2(\{|u|\le c\pi\})$ of the functions $|u|^{-\gamma_i}g_i(u)$, $\gamma_i<d/2$, and
$-\{2\log(|u|/c\pi)-L_c(u)\}$, together with a unit diagonal block for a boundary coordinate, and with
$D^{\mathrm e}_{N,\beta\beta}\sim\mu_0^2\,\frac12(L/2\pi h)^d\int_{|u|\le c\pi}\{2\log(|u|/c\pi)-L_c(u)\}^2du$. The ratio pilot computed from the gridded
coefficients over $\{k\in\Kp:M/4<|k|\le M/2\}$, $M=\lfloor h^{-(1-\eta)}\rfloor$, satisfies the pilot condition whenever
$d/(8\beta)<\eta<\min\{\frac12,1-d/(4\min(\gamma_1,2))\}$, with $\gamma_1$ read as $\gamma_{J+1}$ when $J=0$; for Mat\'ern this holds for every
$\nu$ when $d\le6$.
\end{enumerate}
In particular Corollary~\ref{cor:matern}, and its version for geometric anisotropy of known shape in Corollary~\ref{cor:families}(3), hold
for grid data with $\log N$ replaced by $\log(1/h)$, and so does Corollary~\ref{cor:materbeta} with the gridded ratio pilot of (b) in place of
the log-periodogram pilot.
\end{theorem}
\noindent\emph{Sketch of proof} (Section~\ref{app:grid}). The aliased spectral density obeys uniform symbol bounds in a window around each
frequency of the band, so the lemmas behind Theorems~\ref{thm:clt} and~\ref{thm:unknownbeta} hold uniformly in $h$, and the Riemann sums
converge to $G_c$ and $G_{\mathrm e,c}$. For (b), differentiating the aliased basis in $\beta$ produces the bounded correction $L_c$ in the
smoothness regressor, and the pilot is computed at frequencies of order $h^{-(1-\eta)}$, where aliasing is negligible.

The matrix $G_c$ is the correlation (normalized Gram) matrix of the linearly independent functions $|u|^{-\gamma_j}g_j(u)$ on $\{|u|\le c\pi\}$, so it is
positive definite; $g_j(u)-\tilde e_j(u/|u|)\to0$ as $u\to0$, and $G_c\to G$ as $c\to0$. Aliasing therefore changes the limiting correlation
matrix of the non-boundary coordinates, which depends on $c$, but not the boundary coordinate. The restriction $c<1$ keeps the band away
from the Nyquist frequency, where coefficients $X_k$ and $X_\ell$ with $k+\ell$ or $k-\ell$ close to $(2\pi/h)\Z^d$ would be strongly correlated.

\begin{remark}[Prewhitening]\label{rem:prewhitening}
The coefficients $X^h_k$ use the same smooth taper $\chi$ as in Section~\ref{sec:estimator}. On a grid one may, before tapering, apply a
difference operator with symbol $\varpi(h\omega)$, where $\varpi$ is a real trigonometric polynomial that vanishes only at $0$ modulo $2\pi$
and satisfies $|\varpi(u)|\asymp|u|^{m}$ and $|\partial^a\log|\varpi(u)||\le C|u|^{-|a|}$ for $0<|u|<\pi$ (for example the discrete Laplacian,
with $m=2$), and whose stencil lies in $D$. This multiplies all spectral densities by $|\varpi(h\omega)|^2$, so the regression model remains
linear and exact, and Theorem~\ref{thm:grid}(a) holds unchanged (Section~\ref{app:grid}). Prewhitening is not needed asymptotically, because
$\hat\chi$ decays faster than any power (Lemma~\ref{lem:loc}), but it removes the leakage of low-frequency power through the side lobes of
$\hat\chi$, which dominates in moderate samples (Section~\ref{sec:numerics}); with a taper of finite smoothness, whose $\hat\chi$ decays only
polynomially, it becomes necessary. The need to prefilter periodograms under fixed-domain asymptotics was shown by \citet{Stein1995}, who
uses the iterated discrete Laplacian, as do \citet{WuLimXiao2013}.
\end{remark}
\section{Numerical study}\label{sec:numerics}

Sections~\ref{sec:num:d4} and~\ref{sec:num:d4nu} treat the Mat\'ern range in
$d=4$, the boundary case with a logarithmic rate, with known smoothness (Corollary~\ref{cor:matern}) and unknown smoothness
(Corollary~\ref{cor:materbeta}). Section~\ref{sec:num:compare} compares the estimator with maximum likelihood in $d=2$; a comparison with a quadratic-variation estimator in
$d=5$ is in the Supplementary Material (Section~\ref{app:compare}).
Section~\ref{sec:num:d1} illustrates the central limit theorem for a non-leading coefficient in $d=1$, including the boundary order. All data
are simulated on regular grids, so the relevant result is Theorem~\ref{thm:grid}. The complete numerical results are in
Tables~\ref{tab:d4}--\ref{tab:d1} of the Supplementary Material, which also reports exact Kullback--Leibler divergences that
grow with the grid size as the jet predicts (Section~\ref{app:kl}).

\subsection{\texorpdfstring{Mat\'ern range in $d=4$}{Matern range in d=4}}\label{sec:num:d4}
We take $\nu=1/2$ and two values of the range, $\alpha^2=16$ and $64$, with the same $\phi=\sigma^2\alpha^{2\nu}$, so that the two models
differ only through the second jet coefficient. The basis uses $\alpha_b^2=36$, a wrong value for both. Fields are simulated on $m^4$
grids of $[0,1)^4$, $m=16,24,32,40$, by circulant embedding \citep{WoodChan1994,DietrichNewsam1997}; one step of Laplacian prewhitening is applied (Remark~\ref{rem:prewhitening}),
followed by a smooth taper, and the estimator uses the frequencies $|k|\le0.8\pi/h$.

\begin{figure}[ht]
\centering\includegraphics[width=\textwidth]{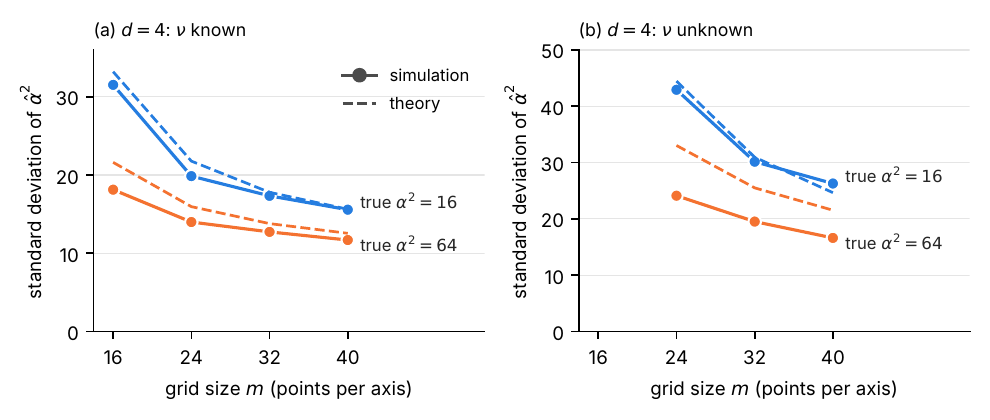}
\caption{Mat\'ern range in $d=4$, $\nu=1/2$, for two true values of $\alpha^2$: standard deviation of $\hat\alpha^2$ in the simulation
(solid, with circles) and from the theory (dashed). (a) $\nu$ known, with the finite-$N$ formula of Remark~\ref{rem:finiteN}. (b) $\nu$
unknown, estimated by the Whittle likelihood followed by one refinement step, with the corresponding formula of
Theorem~\ref{thm:grid}(b); from $m=24$. The vertical scales differ.}\label{fig:d4}
\end{figure}

Figure~\ref{fig:d4}(a) shows the results. The standard deviation of $\hat\alpha^2$ agrees with the finite-$N$ prediction of
Remark~\ref{rem:finiteN}, which is slightly conservative, while the first-order limit of Corollary~\ref{cor:matern} is too small at these
resolutions, because the boundary coordinate decouples from the leading one only slowly (Remark~\ref{rem:slowdecoupling}). The bias is small,
at most about a third of the standard deviation, and comes from the lowest frequencies (Table~\ref{tab:d4}). The normal approximation is adequate from $m=32$ on but not yet
at $m=16$ and $24$, and confidence intervals based on the finite-$N$ prediction have close to nominal coverage, conservatively (Figure~\ref{fig:coverage}).

\subsection{\texorpdfstring{Mat\'ern range in $d=4$ with unknown smoothness}{Matern range in d=4 with unknown smoothness}}\label{sec:num:d4nu}
With the same design, Figure~\ref{fig:d4}(b) shows the estimator with $\nu$ unknown, which follows the structure of
Theorem~\ref{thm:grid}(b), the grid version of Theorem~\ref{thm:unknownbeta}: a preliminary estimate of $\nu$, obtained by maximizing the Whittle likelihood jointly with the jet, followed
by a single refinement step of the least-squares estimator. Theorem~\ref{thm:grid}(b) covers this procedure when the preliminary
estimate converges fast enough, which we do not prove for the Whittle estimate. At $m=16$ joint estimation breaks down, so the panel starts
at $m=24$. From $m=24$ on, $\hat\nu$ is accurate (Table~\ref{tab:d4nu}), the simulated standard deviation of $\hat\alpha^2$ approaches the
theoretical one as $m$ grows, from below for $\alpha^2=64$, and, comparing the two panels, not knowing $\nu$ increases the standard deviation by up to a factor of about two. This loss of precision
shrinks only slowly as $m$ grows, as predicted by Corollary~\ref{cor:materbeta} and Remark~\ref{rem:slowdecoupling}: the error of the range
estimate becomes uncorrelated with that of $\hat\nu$, so the limit is the same as with $\nu$ known, but only at a logarithmic rate.

\subsection{\texorpdfstring{Maximum likelihood in $d=2$}{Maximum likelihood in d=2}}\label{sec:num:compare}
In $d=2$, where $\phi$ is microergodic but the range is not, we compare our estimator of $\phi$ with the consistent estimator of \citet{Zhang2004}, the maximum
likelihood estimator with the range fixed at the same wrong value. Both agree with their predicted standard deviations
(Figure~\ref{fig:compare}(a)). The likelihood estimator is more efficient by a factor of about $2.4$ in standard deviation, which is
explained by the taper and by our restriction to the ball of frequencies $|k|\le0.8\pi/h$; ours is much cheaper to compute.

\subsection{\texorpdfstring{Mat\'ern mixture in $d=1$}{Matern mixture in d=1}}\label{sec:num:d1}
\begin{figure}[ht]
\centering\includegraphics[width=\textwidth]{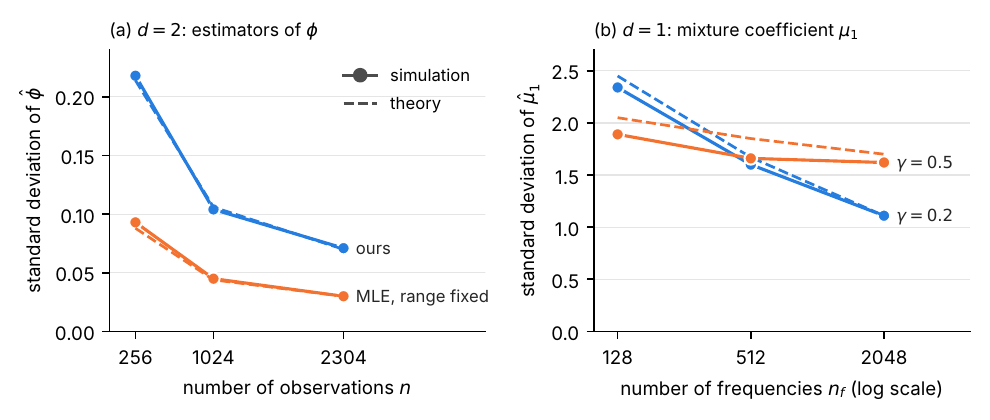}
\caption{Standard deviations in the simulation (solid, with circles) and from the theory (dashed). (a) Mat\'ern, $d=2$, $\nu=1/2$: our
estimator of $\phi=\sigma^2\alpha^{2\nu}$ and the maximum likelihood estimator with the range fixed at the same wrong value. (b) Mat\'ern
mixture, $d=1$: our estimator of $\mu_1$ for $\gamma=0.2$ and the boundary order $\gamma=1/2$, with the finite-$N$ formula of
Remark~\ref{rem:finiteN}.}\label{fig:compare}
\end{figure}

Figure~\ref{fig:compare}(b) shows a Mat\'ern mixture in $d=1$, $\sigma^2\{(1-w)M(\frac12,\alpha)+wM(\nu_2,\alpha)\}$, in which the mixture weight
enters the jet at relative order $\gamma=2(\nu_2-\frac12)$, with $\gamma=0.2$ and the boundary order $\gamma=1/2$, and a basis with a wrong range.
The standard deviation of $\hat\mu_1$ agrees with the finite-$N$ formula of Remark~\ref{rem:finiteN}, which is slightly conservative at the
boundary. For $\gamma=0.2$ it decreases at the predicted polynomial rate, and at the boundary only logarithmically. In both cases the normal
approximation is still rough at these sample sizes.

\section{Discussion and open problems}\label{sec:discussion}

This paper develops a general framework for the identification and estimation of microergodic parameters under infill asymptotics. Its
central object, the $d$-jet, answers both questions at once for every model whose spectral density has a high-frequency expansion of symbol
type. Results that were obtained separately, each by an argument specific to one family and often to one dimension, become instances of a
single statement: the microergodic parameters are exactly the functions of the $d$-jet (Theorem~\ref{thm:dichotomy}). The Fisher information
confirms this from a second direction: for the field observed on the domain, it is infinite exactly along the changes of the parameter that
move the $d$-jet (Theorem~\ref{thm:fisher}). This recovers the
Mat\'ern results in every dimension at once, explains why $d=4$ is the threshold for the range, and extends the theory to generalized Cauchy
models, Mat\'ern mixtures and anisotropic models.

Within the same framework, we also provide a unified approach to estimation: every microergodic coefficient, leading or not, is
estimated by one construction, in closed form and
at the rate set by its relative order, with an explicit Gaussian limit. For the field observed at every point of the domain this holds with known smoothness
(Theorem~\ref{thm:clt}) and with unknown smoothness (Theorem~\ref{thm:unknownbeta}), and Theorem~\ref{thm:grid} gives the same results for
data on a regular grid. Identification and estimation are thus two
faces of one structure: the expansion that decides what can be learned also provides the means of learning it. In particular, the Mat\'ern
range has an asymptotically normal estimator in every dimension $d\ge4$.

Several problems remain open.
\begin{enumerate}
\item \emph{Efficiency and likelihood-based inference.} Our estimator attains the Whittle information up to a taper factor that can be made
arbitrarily close to one (Remark~\ref{rem:efficiency}). Whether the Whittle information is the information in the data, and how maximum
likelihood and REML behave for coefficients beyond the leading one outside the Mat\'ern model, are open; for the Mat\'ern model with
measurement error the maximum likelihood estimator is asymptotically normal \citep{QaqishBanerjeeLi2026b}, and local asymptotic normality
is known for the leading coefficient and the smoothness \citep{SimasWallin2026}.
\item \emph{Beyond the present class.} Anisotropy of unknown shape, non-stationary fields, compactly supported covariances
\citep{BevilacquaFaouziFurrerPorcu2019} and observations with measurement error all call for extensions of the jet expansion; for the last, \citet{QaqishBanerjeeLi2026b} treat
the Mat\'ern model.
\item \emph{Irregular designs.} Theorems~\ref{thm:clt} and~\ref{thm:grid} cover the continuously observed field and regular grids. For
irregularly spaced observations, Theorem~\ref{thm:dichotomy} still determines what can be estimated, but a central limit theorem requires
controlling the quadrature error of the Fourier coefficients, which no longer has the periodic structure of aliasing.
\item \emph{Unknown smoothness.} Theorem~\ref{thm:unknownbeta} starts from a preliminary estimate of the smoothness, which must be
sufficiently accurate. For continuous observation, the two preliminary estimates we propose are accurate enough when $\min(\gamma_1,2)>d/4$ (for Mat\'ern,
when $d<8$); on a grid, the ratio pilot of Theorem~\ref{thm:grid}(b) is covered for Mat\'ern when $d\le6$. Whether a suitable
preliminary estimate exists in general is open.
\item \emph{Domain dependence.} A Sobolev formulation of the dichotomy \citep[Theorem~3]{SkorokhodYadrenko1973} would extend
Theorem~\ref{thm:dichotomy} to covariance differences with singularities away from the origin, and so to the domain-dependent cases of
Remark~\ref{rem:jetneeded}.
\end{enumerate}

\section*{Acknowledgments}
The author thanks Michael L. Stein for helpful comments on an earlier version of this paper.
The author used a generative AI system (Claude, Anthropic) as an assistant in developing and checking the proofs, in writing and
editing the manuscript, and in writing the simulation code, under the author's direction. The author reviewed and verified all results, proofs, text and code,
and takes full responsibility for the content of the paper.

This work was supported by the U.S. National Science Foundation under grants CDS\&E-MSS 2447624 and CISE OAC 2347239.

\section*{Code}
Code reproducing every table and numerical statement of Section~\ref{sec:numerics}: \url{https://github.com/stefanocastruccio/microergodic}.

\bibliographystyle{plainnat}
\bibliography{refs}

\begin{thebibliography}{48}
\providecommand{\natexlab}[1]{#1}
\providecommand{\url}[1]{\texttt{#1}}
\expandafter\ifx\csname urlstyle\endcsname\relax
  \providecommand{\doi}[1]{doi: #1}\else
  \providecommand{\doi}{doi: \begingroup \urlstyle{rm}\Url}\fi

\bibitem[Anderes(2010)]{Anderes2010}
Ethan Anderes.
\newblock On the consistent separation of scale and variance for {G}aussian
  random fields.
\newblock \emph{The Annals of Statistics}, 38\penalty0 (2):\penalty0 870--893,
  2010.
\newblock \doi{10.1214/09-AOS725}.

\bibitem[Arcones(1994)]{Arcones1994}
Miguel~A. Arcones.
\newblock Limit theorems for nonlinear functionals of a stationary {G}aussian
  sequence of vectors.
\newblock \emph{The Annals of Probability}, 22\penalty0 (4):\penalty0
  2242--2274, 1994.
\newblock \doi{10.1214/aop/1176988503}.

\bibitem[Bevilacqua and Faouzi(2019)]{BevilacquaFaouzi2019}
Moreno Bevilacqua and Tarik Faouzi.
\newblock Estimation and prediction of {G}aussian processes using generalized
  {C}auchy covariance model under fixed domain asymptotics.
\newblock \emph{Electronic Journal of Statistics}, 13\penalty0 (2):\penalty0
  3025--3048, 2019.
\newblock \doi{10.1214/19-EJS1597}.

\bibitem[Bevilacqua et~al.(2019)Bevilacqua, Faouzi, Furrer, and
  Porcu]{BevilacquaFaouziFurrerPorcu2019}
Moreno Bevilacqua, Tarik Faouzi, Reinhard Furrer, and Emilio Porcu.
\newblock Estimation and prediction using generalized {W}endland covariance
  functions under fixed domain asymptotics.
\newblock \emph{The Annals of Statistics}, 47\penalty0 (2):\penalty0 828--856,
  2019.
\newblock \doi{10.1214/17-AOS1652}.

\bibitem[Bogachev(1998)]{Bogachev1998}
Vladimir~I. Bogachev.
\newblock \emph{{G}aussian Measures}, volume~62 of \emph{Mathematical Surveys
  and Monographs}.
\newblock American Mathematical Society, Providence, RI, 1998.
\newblock \doi{10.1090/surv/062}.

\bibitem[Bolin and Kirchner(2023)]{BolinKirchner2023}
David Bolin and Kristin Kirchner.
\newblock Equivalence of measures and asymptotically optimal linear prediction
  for {G}aussian random fields with fractional-order covariance operators.
\newblock \emph{Bernoulli}, 29\penalty0 (2):\penalty0 1476--1504, 2023.
\newblock \doi{10.3150/22-BEJ1507}.

\bibitem[Chan and Wood(2000)]{ChanWood2000}
Grace Chan and Andrew T.~A. Wood.
\newblock Increment-based estimators of fractal dimension for two-dimensional
  surface data.
\newblock \emph{Statistica Sinica}, 10\penalty0 (2):\penalty0 343--376, 2000.

\bibitem[Chen et~al.(2023)Chen, Mu, Li, and Li]{MixtureIdent2023}
Jiawen Chen, Wancen Mu, Yun Li, and Didong Li.
\newblock On the identifiability and interpretability of {G}aussian process
  models.
\newblock In \emph{Advances in Neural Information Processing Systems 36
  (NeurIPS 2023)}, pages 70267--70278, 2023.
\newblock \doi{10.52202/075280-3079}.
\newblock arXiv:2310.17023.

\bibitem[Chong et~al.(2025)Chong, Delerue, and Mies]{ChongDelerueMies2025}
Carsten~H. Chong, Thomas Delerue, and Fabian Mies.
\newblock Rate-optimal estimation of mixed semimartingales.
\newblock \emph{The Annals of Statistics}, 53\penalty0 (1):\penalty0 219--244,
  2025.
\newblock \doi{10.1214/24-AOS2461}.

\bibitem[Dietrich and Newsam(1997)]{DietrichNewsam1997}
C.~R. Dietrich and G.~N. Newsam.
\newblock Fast and exact simulation of stationary {G}aussian processes through
  circulant embedding of the covariance matrix.
\newblock \emph{SIAM Journal on Scientific Computing}, 18\penalty0
  (4):\penalty0 1088--1107, 1997.
\newblock \doi{10.1137/S1064827592240555}.

\bibitem[Du et~al.(2009)Du, Zhang, and Mandrekar]{DuZhangMandrekar2009}
Juan Du, Hao Zhang, and V.~S. Mandrekar.
\newblock Fixed-domain asymptotic properties of tapered maximum likelihood
  estimators.
\newblock \emph{The Annals of Statistics}, 37\penalty0 (6A):\penalty0
  3330--3361, 2009.
\newblock \doi{10.1214/08-AOS676}.

\bibitem[Erd{\'e}lyi(1956)]{Erdelyi1956}
Arthur Erd{\'e}lyi.
\newblock \emph{Asymptotic Expansions}.
\newblock Dover, New York, 1956.

\bibitem[Gel'fand and Shilov(1964)]{GelfandShilov1964}
Israel~M. Gel'fand and Georgi~E. Shilov.
\newblock \emph{Generalized Functions, Vol. 1: Properties and Operations}.
\newblock Academic Press, New York, 1964.
\newblock \doi{10.1090/chel/377}.
\newblock Reprinted by AMS Chelsea Publishing, Providence, RI, 2016.

\bibitem[Ibragimov and Rozanov(1978)]{IbragimovRozanov1978}
Ildar~A. Ibragimov and Yurii~A. Rozanov.
\newblock \emph{{G}aussian Random Processes}.
\newblock Springer, New York, 1978.
\newblock \doi{10.1007/978-1-4612-6275-6}.

\bibitem[Kaufman and Shaby(2013)]{KaufmanShaby2013}
Cari~G. Kaufman and Benjamin~A. Shaby.
\newblock The role of the range parameter for estimation and prediction in
  geostatistics.
\newblock \emph{Biometrika}, 100\penalty0 (2):\penalty0 473--484, 2013.
\newblock \doi{10.1093/biomet/ass079}.

\bibitem[Kent and Wood(1997)]{KentWood1997}
John~T. Kent and Andrew T.~A. Wood.
\newblock Estimating the fractal dimension of a locally self-similar {G}aussian
  process by using increments.
\newblock \emph{Journal of the Royal Statistical Society, Series B
  (Methodological)}, 59\penalty0 (3):\penalty0 679--699, 1997.

\bibitem[Kotharkar and Stein(2025)]{KotharkarStein2025}
Varun Kotharkar and Michael~L. Stein.
\newblock Fixed and increasing domain asymptotics for the roughness and scale
  of isotropic {G}aussian random fields.
\newblock arXiv:2510.26045, 2025.

\bibitem[Krasnitskii(1989)]{Krasnitskii1989}
S.~M. Krasnitskii.
\newblock Conditions for the equivalence of distributions of homogeneous
  {G}aussian fields.
\newblock \emph{Theory of Probability and Its Applications}, 34\penalty0
  (4):\penalty0 720--725, 1989.
\newblock \doi{10.1137/1134092}.

\bibitem[Krasnitskii(1994)]{Krasnitskii1994}
S.~M. Krasnitskii.
\newblock On necessary conditions of equivalence of {G}aussian measures
  corresponding to homogeneous random fields.
\newblock \emph{Ukrains'kyi Matematychnyi Zhurnal}, 46\penalty0 (6):\penalty0
  708--719, 1994.
\newblock \doi{10.1007/BF02658178}.
\newblock In Russian; English translation in Ukrainian Mathematical Journal
  46(6), 765--778 (1994).

\bibitem[Lim and Stein(2008)]{LimStein2008}
Chae~Young Lim and Michael~L. Stein.
\newblock Properties of spatial cross-periodograms using fixed-domain
  asymptotics.
\newblock \emph{Journal of Multivariate Analysis}, 99\penalty0 (9):\penalty0
  1962--1984, 2008.
\newblock \doi{10.1016/j.jmva.2008.02.005}.

\bibitem[Liu et~al.(2026)Liu, Feng, and Xiao]{LiuFengXiao2026}
Nian Liu, Haoxiang Feng, and Yimin Xiao.
\newblock Infill asymptotics for closed-form alternatives to maximum likelihood
  estimators of covariance parameters in the {O}rnstein--{U}hlenbeck fields.
\newblock \emph{Annals of the Institute of Statistical Mathematics}, 2026.
\newblock \doi{10.1007/s10463-026-00993-w}.
\newblock Published online 18 June 2026.

\bibitem[Loh(2005)]{Loh2005}
Wei-Liem Loh.
\newblock Fixed-domain asymptotics for a subclass of {M}at{\'e}rn-type
  {G}aussian random fields.
\newblock \emph{The Annals of Statistics}, 33\penalty0 (5):\penalty0
  2344--2394, 2005.
\newblock \doi{10.1214/009053605000000516}.

\bibitem[Loh(2015)]{Loh2015}
Wei-Liem Loh.
\newblock Estimating the smoothness of a {G}aussian random field from
  irregularly spaced data via higher-order quadratic variations.
\newblock \emph{The Annals of Statistics}, 43\penalty0 (6):\penalty0
  2766--2794, 2015.
\newblock \doi{10.1214/15-AOS1365}.

\bibitem[Loh and Lam(2000)]{LohLam2000}
Wei-Liem Loh and Tao-Kai Lam.
\newblock Estimating structured correlation matrices in smooth {G}aussian
  random field models.
\newblock \emph{The Annals of Statistics}, 28\penalty0 (3):\penalty0 880--904,
  2000.
\newblock \doi{10.1214/aos/1015952003}.

\bibitem[Loh and Sun(2023)]{LohSun2023}
Wei-Liem Loh and Saifei Sun.
\newblock Estimating the parameters of some common {G}aussian random fields
  with nugget under fixed-domain asymptotics.
\newblock \emph{Bernoulli}, 29\penalty0 (3):\penalty0 2519--2543, 2023.
\newblock \doi{10.3150/22-BEJ1551}.

\bibitem[Loh et~al.(2021)Loh, Sun, and Wen]{LohSunWen2021}
Wei-Liem Loh, Saifei Sun, and Jun Wen.
\newblock On fixed-domain asymptotics, parameter estimation and isotropic
  {G}aussian random fields with {M}at{\'e}rn covariance functions.
\newblock \emph{The Annals of Statistics}, 49\penalty0 (6):\penalty0
  3127--3152, 2021.
\newblock \doi{10.1214/21-AOS2077}.

\bibitem[{NIST}(2026)]{DLMF}
{NIST}.
\newblock Digital library of mathematical functions.
\newblock \url{https://dlmf.nist.gov/}, 2026.
\newblock Release 1.2.8 of 2026-09-15.

\bibitem[Petit(2025)]{Petit2025}
S{\'e}bastien~J. Petit.
\newblock An asymptotic study of the joint maximum likelihood estimation of the
  regularity and the amplitude parameters of a periodized {M}at{\'e}rn model.
\newblock \emph{Electronic Journal of Statistics}, 19\penalty0 (1):\penalty0
  2052--2094, 2025.
\newblock \doi{10.1214/25-EJS2380}.

\bibitem[Pillai(2026)]{Pillai2026}
Natesh~S. Pillai.
\newblock Microergodicity implies orthogonality of {M}at{\'e}rn fields on
  bounded domains in $\mathbb{R}^4$.
\newblock arXiv:2603.23959, 2026.

\bibitem[Qaqish and Li(2025)]{QaqishLi2025}
Ameer Qaqish and Didong Li.
\newblock Identifiability for {G}aussian processes with holomorphic kernels.
\newblock In \emph{International Conference on Learning Representations (ICLR
  2025)}, 2025.

\bibitem[Qaqish et~al.(2026{\natexlab{a}})Qaqish, Banerjee, and
  Li]{QaqishBanerjeeLi2026}
Ameer Qaqish, Sudipto Banerjee, and Didong Li.
\newblock Sharp asymptotic theory of maximum likelihood estimation for
  {G}aussian processes with an {RBF} kernel.
\newblock arXiv:2610.10080, 2026{\natexlab{a}}.

\bibitem[Qaqish et~al.(2026{\natexlab{b}})Qaqish, Banerjee, and
  Li]{QaqishBanerjeeLi2026b}
Ameer Qaqish, Sudipto Banerjee, and Didong Li.
\newblock Sharp asymptotic theory of maximum likelihood estimation for
  {G}aussian processes with a {M}at{\'e}rn kernel.
\newblock arXiv:2611.29841, 2026{\natexlab{b}}.

\bibitem[Safikhani and Xiao(2019)]{SafikhaniXiao2019}
Abolfazl Safikhani and Yimin Xiao.
\newblock Spectral conditions for equivalence of {G}aussian random fields with
  stationary increments.
\newblock \emph{Electronic Journal of Probability}, 24:\penalty0 1--19, 2019.
\newblock \doi{10.1214/19-EJP270}.

\bibitem[Shin(2023)]{Shin2023}
Joonho Shin.
\newblock \emph{Spectral Tail Parameter Estimation under Fixed Domain
  Asymptotics}.
\newblock {PhD} thesis, Seoul National University, 2023.

\bibitem[Simas and Wallin(2026)]{SimasWallin2026}
Alexandre~B. Simas and Jonas Wallin.
\newblock Local asymptotic normality for spectral-tail likelihoods under
  fixed-domain sampling.
\newblock arXiv:2610.09105, 2026.

\bibitem[Skorokhod and Yadrenko(1973)]{SkorokhodYadrenko1973}
A.~V. Skorokhod and M.~I. Yadrenko.
\newblock On absolute continuity of measures corresponding to homogeneous
  {G}aussian fields.
\newblock \emph{Theory of Probability and Its Applications}, 18\penalty0
  (1):\penalty0 27--40, 1973.
\newblock \doi{10.1137/1118002}.

\bibitem[Stein and Weiss(1971)]{SteinWeiss1971}
Elias~M. Stein and Guido Weiss.
\newblock \emph{Introduction to {F}ourier Analysis on {E}uclidean Spaces},
  volume~32 of \emph{Princeton Mathematical Series}.
\newblock Princeton University Press, Princeton, NJ, 1971.
\newblock \doi{10.1515/9781400883899}.

\bibitem[Stein(1993)]{Stein1993b}
Michael~L. Stein.
\newblock Spline smoothing with an estimated order parameter.
\newblock \emph{The Annals of Statistics}, 21\penalty0 (3):\penalty0
  1522--1544, 1993.
\newblock \doi{10.1214/aos/1176349270}.

\bibitem[Stein(1995)]{Stein1995}
Michael~L. Stein.
\newblock Fixed-domain asymptotics for spatial periodograms.
\newblock \emph{Journal of the American Statistical Association}, 90\penalty0
  (432):\penalty0 1277--1288, 1995.
\newblock \doi{10.1080/01621459.1995.10476632}.

\bibitem[Stein(1999)]{Stein1999}
Michael~L. Stein.
\newblock \emph{Interpolation of Spatial Data: Some Theory for Kriging}.
\newblock Springer Series in Statistics. Springer, New York, 1999.
\newblock \doi{10.1007/978-1-4612-1494-6}.

\bibitem[van Zanten(2007)]{vanZanten2007}
Harry van Zanten.
\newblock When is a linear combination of independent f{B}m's equivalent to a
  single f{B}m?
\newblock \emph{Stochastic Processes and their Applications}, 117\penalty0
  (1):\penalty0 57--70, 2007.
\newblock \doi{10.1016/j.spa.2006.05.013}.

\bibitem[Wang and Loh(2011)]{WangLoh2011}
Daqing Wang and Wei-Liem Loh.
\newblock On fixed-domain asymptotics and covariance tapering in {G}aussian
  random field models.
\newblock \emph{Electronic Journal of Statistics}, 5:\penalty0 238--269, 2011.
\newblock \doi{10.1214/11-EJS607}.

\bibitem[Wood and Chan(1994)]{WoodChan1994}
Andrew T.~A. Wood and Grace Chan.
\newblock Simulation of stationary {G}aussian processes in $[0,1]^d$.
\newblock \emph{Journal of Computational and Graphical Statistics}, 3\penalty0
  (4):\penalty0 409--432, 1994.
\newblock \doi{10.1080/10618600.1994.10474655}.

\bibitem[Wu and Lim(2016)]{WuLim2016}
Wei-Ying Wu and Chae~Young Lim.
\newblock Estimation of smoothness of a stationary {G}aussian random field.
\newblock \emph{Statistica Sinica}, 26\penalty0 (4):\penalty0 1729--1745, 2016.
\newblock \doi{10.5705/ss.202014.0109}.

\bibitem[Wu et~al.(2013)Wu, Lim, and Xiao]{WuLimXiao2013}
Wei-Ying Wu, Chae~Young Lim, and Yimin Xiao.
\newblock Tail estimation of the spectral density for a stationary {G}aussian
  random field.
\newblock \emph{Journal of Multivariate Analysis}, 116:\penalty0 74--91, 2013.
\newblock \doi{10.1016/j.jmva.2012.11.014}.

\bibitem[Ying(1991)]{Ying1991}
Zhiliang Ying.
\newblock Asymptotic properties of a maximum likelihood estimator with data
  from a {G}aussian process.
\newblock \emph{Journal of Multivariate Analysis}, 36\penalty0 (2):\penalty0
  280--296, 1991.
\newblock \doi{10.1016/0047-259X(91)90062-7}.

\bibitem[Ying(1993)]{Ying1993}
Zhiliang Ying.
\newblock Maximum likelihood estimation of parameters under a spatial sampling
  scheme.
\newblock \emph{The Annals of Statistics}, 21\penalty0 (3):\penalty0
  1567--1590, 1993.
\newblock \doi{10.1214/aos/1176349272}.

\bibitem[Zhang(2004)]{Zhang2004}
Hao Zhang.
\newblock Inconsistent estimation and asymptotically equal interpolations in
  model-based geostatistics.
\newblock \emph{Journal of the American Statistical Association}, 99\penalty0
  (465):\penalty0 250--261, 2004.
\newblock \doi{10.1198/016214504000000241}.

\end{thebibliography}

\clearpage
\appendix
\begin{center}
{\large\bfseries Supplement to ``A general framework for identifiability and estimation of microergodic parameters: the Mat\'ern model and beyond''}
\end{center}
\noindent This supplement contains the proofs of the results of the main paper and the complete numerical results. Sections, results,
equations, tables and figures here are numbered with the prefix S. The references are listed at the end of the main paper.

\setcounter{section}{0}\setcounter{equation}{0}
\setcounter{theorem}{0}\setcounter{lemma}{0}\setcounter{proposition}{0}\setcounter{remark}{0}\setcounter{corollary}{0}\setcounter{table}{0}\setcounter{figure}{0}
\renewcommand{\thesection}{S\arabic{section}}
\renewcommand{\theequation}{S\arabic{equation}}
\renewcommand{\thelemma}{S\arabic{lemma}}
\renewcommand{\theproposition}{S\arabic{proposition}}
\renewcommand{\theremark}{S\arabic{remark}}
\renewcommand{\thetheorem}{S\arabic{theorem}}
\renewcommand{\thecorollary}{S\arabic{corollary}}
\renewcommand{\thetable}{S\arabic{table}}
\renewcommand{\thefigure}{S\arabic{figure}}
\section{Proof of Theorem~\ref{thm:clt}}\label{sec:proofs}

\paragraph{Notation} By the spectral representation $Y(t)=\int e^{i\omega\cdot t}\,W(d\omega)$ with
$\E|W(d\omega)|^2=f(\omega)\,d\omega$ and $\overline{W(d\omega)}=W(-d\omega)$ (since $Y$ is real), we have
$X_k=\int\hat\chi(k-\omega)\,W(d\omega)$. We work instead with $\tilde X_k=\int\hat\chi(\omega-k)\,W(d\omega)$. Its covariance and pseudo-covariance are the complex conjugates of those
of $X_k$, so $\{\tilde X_k\}$ has the same law as $\{\overline{X_k}\}$. All statements below depend only on
$|\Sigma_{k\ell}|$, $|\Pi_{k\ell}|$ and the joint law of the $|X_k|^2$, so they are unaffected by this change, and we write $X_k$ for $\tilde X_k$. Hence
\begin{gather*}
\Sigma_{k\ell}:=\E X_k\overline{X_\ell}=\int f(\omega)\hat\chi(\omega-k)\overline{\hat\chi(\omega-\ell)}\,d\omega,\\
\Pi_{k\ell}:=\E X_kX_\ell=\int f(\omega)\hat\chi(\omega-k)\hat\chi(-\omega-\ell)\,d\omega,
\end{gather*}
and $v_k=\Sigma_{kk}$. Here $f$ is the true spectral density. Constants $C,c$ (and $C_M$, for every $M>0$) do not depend on $k,\ell,N$.
Since $\chi\in C_c^\infty$, $\hat\chi$ is a Schwartz function, so $|\hat\chi(\eta)|\le C_M(1+|\eta|)^{-M}$.
Lattice points are $k\in\Lambda=(2\pi/L)\Z^d$; we write $|k|\ge K_0>0$ for $k\in\KN$.

\subsection{Lemmas}

\begin{lemma}[Peetre]\label{lem:peetre}
If $c(1+|\omega|)^{-s}\le g(\omega)\le C(1+|\omega|)^{-s}$ with $s\in\R$, then for all $\omega,\xi$,
$g(\omega)\le C'(1+|\omega-\xi|)^{|s|}g(\xi)$ and $g(\omega)\ge c'(1+|\omega-\xi|)^{-|s|}g(\xi)$.
\end{lemma}
\begin{proof}
$(1+|\xi|)\le(1+|\omega|)(1+|\omega-\xi|)$ and symmetrically. For $s\ge0$ this gives
$(1+|\omega|)^{-s}\le(1+|\omega-\xi|)^s(1+|\xi|)^{-s}$, hence the first bound with $C'=C/c$; for $s<0$ exchange the roles of $\omega$ and $\xi$.
\end{proof}

\begin{lemma}[Localization]\label{lem:loc}
Under Assumption~\ref{ass:A}: (a) $v_k\asymp f(k)\asymp(1+|k|)^{-2\beta}$ for all $k\in\R^d$; (b) for every $M$,
\[
|\Sigma_{k\ell}|\le C_M(1+|k-\ell|)^{-M}\sqrt{v_kv_\ell},\qquad |\Pi_{k\ell}|\le C_M(1+|k+\ell|)^{-M}\sqrt{v_kv_\ell}.
\]
\end{lemma}
\begin{proof}
(a) By Lemma~\ref{lem:peetre}, $f(k+\eta)\le C(1+|\eta|)^{2\beta}f(k)$ and $f(k+\eta)\ge c(1+|\eta|)^{-2\beta}f(k)$; integrate
against $|\hat\chi(\eta)|^2$, which has all moments. (b) Taking the geometric mean of the Peetre bounds at $k$ and at $\ell$,
$f(\omega)\le C(1+|\omega-k|)^{\beta}(1+|\omega-\ell|)^{\beta}\sqrt{f(k)f(\ell)}$. Hence
$|\Sigma_{k\ell}|\le C\sqrt{f(k)f(\ell)}\int\Phi(\omega-k)\Phi(\omega-\ell)\,d\omega$ with
$\Phi(\eta)=(1+|\eta|)^\beta|\hat\chi(\eta)|\le C_M(1+|\eta|)^{-M}$, and
$\int(1+|\eta|)^{-M}(1+|\eta-m|)^{-M}d\eta\le C_M(1+|m|)^{-M}$ for $M>d$ (split according to $|\eta|\gtrless|m|/2$). Rename $M$ and use (a).
The bound for $\Pi$ is identical with $\ell$ replaced by $-\ell$.
\end{proof}

\begin{lemma}[Smoothing preserves symbols]\label{lem:smooth}
Let $g$ be bounded, with $|\partial^ag(\omega)|\le C|\omega|^{-s-|a|}$ for $|\omega|\ge1$ and $|a|\le2$, where $s>0$. Then for
$|k|\ge4$,
\[
v_g(k):=\int g(\omega)|\hat\chi(\omega-k)|^2\,d\omega=\|\hat\chi\|_2^2\,g(k)+O(|k|^{-s-2}),\qquad
|\nabla_kv_g(k)|\le C|k|^{-s-1}.
\]
\end{lemma}
\begin{proof}
Write $v_g(k)=\int g(k+\eta)|\hat\chi(\eta)|^2d\eta$ and split at $|\eta|=|k|/2$. On $\{|\eta|>|k|/2\}$ both $\int g(k+\eta)|\hat\chi|^2$
and $g(k)\int|\hat\chi|^2$ are $O(|k|^{-M})$, since $g$ is bounded and $\int_{|\eta|>|k|/2}|\hat\chi|^2=O(|k|^{-M})$. On
$\{|\eta|\le|k|/2\}$ the segment $[k,k+\eta]$ stays in $\{|\omega|\ge|k|/2\ge2\}$, so Taylor's formula gives
$g(k+\eta)=g(k)+\nabla g(k)\cdot\eta+r$, $|r|\le C|k|^{-s-2}|\eta|^2$. The linear term integrates to zero because $|\hat\chi|^2$ is
even and the region is symmetric, and $\int|\eta|^2|\hat\chi|^2<\infty$. For the gradient, write $\nabla_kv_g(k)=-\int g(\omega)(\nabla|\hat\chi|^2)(\omega-k)\,d\omega$, which only requires $g$ bounded.
On $\{|\omega-k|\le|k|/2\}$, integrate by parts back to $\int\nabla g(\omega)|\hat\chi(\omega-k)|^2d\omega$ plus boundary terms
of size $O(|k|^{-M})$ and use the symbol bound on $\nabla g$ there. The complement is $O(|k|^{-M})$ since $\nabla|\hat\chi|^2$ is Schwartz.
\end{proof}
\noindent\emph{Logarithmic version.} If instead $g$ is bounded and $|\partial^ag(\omega)|\le C|\omega|^{-s-|a|}(1+\log|\omega|)^r$ for $|\omega|\ge1$ and $|a|\le2$, the same
proof gives $v_g(k)=\|\hat\chi\|_2^2\,g(k)+O(|k|^{-s-2}(1+\log|k|)^r)$ and $|\nabla_kv_g(k)|\le C|k|^{-s-1}(1+\log|k|)^r$, since
$1+\log|\omega|\asymp1+\log|k|$ on $\{|\omega-k|\le|k|/2\}$. Moreover, if $h$ satisfies the hypotheses of the lemma with order $s$ and
$g=\log|\omega|\,h$ for $|\omega|\ge1$, extended to $\{|\omega|<1\}$ in an arbitrary bounded way, then $v_g(k)-\log|k|\,v_h(k)=O(|k|^{-s-2})$ and its gradient is $O(|k|^{-s-1})$. Indeed,
$v_g(k)-\log|k|\,v_h(k)=\int(\log|k+\eta|-\log|k|)h(k+\eta)|\hat\chi(\eta)|^2d\eta$. On $\{|\eta|\le|k|/2\}$, $\log|k+\eta|-\log|k|=k\cdot\eta/|k|^2+O(|\eta|^2/|k|^2)$ and
$h(k+\eta)=h(k)+O(|\eta||k|^{-s-1})$; the term $h(k)\,k\cdot\eta/|k|^2$ integrates to zero because $|\hat\chi|^2$ is even, and the rest is $O(|k|^{-s-2})$. The
$k$-gradient of the near part is $O(|k|^{-s-1})$ (surface terms at $|\eta|=|k|/2$ are $O(|k|^{-M})$), and the far part is $O(|k|^{-M}\log|k|)$; the identity is used only where $|k+\eta|\ge1$, which holds on $\{|\eta|\le|k|/2\}$, and for the gradient of the
far part, written in the variable $\omega$, the derivative falls on $\hat\chi(\omega-k)$ (and, in the commutator, on $\log|k|$, which costs a further $O(|k|^{-1-M})$), so no derivative of $g$ near $0$ is needed.

\paragraph{Consequences} Let $\eta_0\in C_c^\infty$ equal $1$ on $\{|\omega|\le\frac12\}$ and $0$ on $\{|\omega|\ge1\}$, and let
$p_i(\omega)=(1-\eta_0(\omega))e_i(\omega/|\omega|)|\omega|^{-2\beta-\gamma_i}$ be the cut-off homogeneous terms, which are bounded and, since
$e_i\in C^2(S^{d-1})$, obey symbol bounds of order $2\beta+\gamma_i$. By Assumption~\ref{ass:C}, $b_j-\sum_{i\ge j}T_{ji}p_i$
is bounded and obeys symbol bounds of order $2\beta+\gamma_{J+1}$, and likewise $\tilde R_\theta$ (by compatibility). Apply Lemma~\ref{lem:smooth} to each $p_i$, to these
differences and to $\tilde R_\theta$, for $|k|\ge4$. For the finitely many $k$ with $K_0\le|k|<4$, use that $B_j$ is bounded and
$B_0\ge c>0$ on compact sets. This gives, for $|k|\ge K_0$:
\begin{enumerate}
\item[(C1)] the regressors satisfy $a_j(k)=|k|^{-\gamma_j}\tilde e_j(k/|k|)+O(|k|^{-\gamma_j-\delta_*})$, where $\tilde e_j=e_j/e_0$, with $\delta_*=\min\{2,\min_i(\gamma_{i+1}-\gamma_i)\}>0$, the inner minimum over $0\le i\le J$ (it includes
$\gamma_1-\gamma_0=\gamma_1$ and $\gamma_{J+1}-\gamma_J$), and
$|\nabla a_j(k)|\le C|k|^{-\gamma_j-1}$;
\item[(C2)] $v_k/B_0(k)=\mu_0\{1+\epsilon_k\}$ with $\epsilon_k=O(|k|^{-\min(\gamma_1,\gamma_{J+1})})=O(|k|^{-\delta_*})$, because
$v_k/B_0(k)=\E Z_k=\mu_0+\sum_{j\ge1}\mu_ja_j(k)+\varrho_k$ by (C3) and $a_0\equiv1$;
\item[(C3)] $\E Z_k=\sum_j\mu_ja_j(k)+\varrho_k$ with $\varrho_k=v_{\tilde R}(k)/B_0(k)=O(|k|^{-\gamma_{J+1}})$.
\end{enumerate}
For (C1), $B_j(k)=\|\hat\chi\|^2\sum_{i\ge j}T_{ji}e_i(k/|k|)|k|^{-2\beta-\gamma_i}+O(|k|^{-2\beta-\min(\gamma_{J+1},\gamma_j+2)})$, and the
ratio with $B_0(k)=\|\hat\chi\|^2e_0(k/|k|)|k|^{-2\beta}\{1+O(|k|^{-\delta_*})\}$ is expanded, using $e_0\ge c>0$; the terms with $i>j$ are of order $|k|^{-\gamma_{j+1}}$. Since
$\tilde e_j\in C^2(S^{d-1})$, the main term $|k|^{-\gamma_j}\tilde e_j(k/|k|)$ has gradient $O(|k|^{-\gamma_j-1})$. The gradient bound
follows from the gradient part of Lemma~\ref{lem:smooth} and the quotient rule. For any fixed $r_0>0$, the expansion and the gradient bound in (C1) hold for all $\omega$ with $|\omega|\ge r_0$, not only at lattice points, with
constants depending on $r_0$. Indeed, $B_j$ is smooth on $\R^d$ with bounded gradient, because $b_j$ is bounded and $\nabla|\hat\chi|^2$ is a Schwartz
function; and $B_0>0$ everywhere. So on the compact set $\{r_0\le|\omega|\le4\}$ both bounds are trivial. This is used in \eqref{eq:uw}, with
$r_0=K_0/2$, and in Lemma~\ref{lem:lattice}, with $r_0=\min(K_0-2\rho,\rho)$.

\begin{lemma}[Local stationarity]\label{lem:locstat}
Let $r_{k\ell}=\Sigma_{k\ell}/\sqrt{v_kv_\ell}$. For every $M$ there is $C_M$ such that for all $k\in\Lambda\setminus\{0\}$, $m\in\Lambda$,
\[
\big|\,|r_{k,k+m}|^2-|\rho_\chi(m)|^2\big|\le C_M(1+|m|)^{-M}\,|k|^{-1}.
\]
\end{lemma}
\begin{proof}
Assume first $|m|\le|k|/4$ and $|k|\ge4$. Substituting $\omega=k+\eta$,
$\Sigma_{k,k+m}=\int f(k+\eta)\hat\chi(\eta)\overline{\hat\chi(\eta-m)}\,d\eta$. For $|\eta|\le|k|/2$, the mean value theorem and
$|\nabla\log f(\omega)|\le C|\omega|^{-1}$ on $|\omega|\ge|k|/2$ (from Assumption~\ref{ass:B}, including (B2) with $|a|=1$, and $f\asymp|\omega|^{-2\beta}$) give
$f(k+\eta)=f(k)\{1+e(k,\eta)\}$ with $|e|\le C|\eta|\,|k|^{-1}$. The contribution of $|\eta|>|k|/2$ is bounded, via
Lemma~\ref{lem:peetre}, by $Cf(k)\int_{|\eta|>|k|/2}(1+|\eta|)^{2\beta}|\hat\chi(\eta)||\hat\chi(\eta-m)|d\eta\le C_Mf(k)|k|^{-M}$. Hence
\[
\Sigma_{k,k+m}=f(k)\Big\{\int\hat\chi(\eta)\overline{\hat\chi(\eta-m)}\,d\eta+O\Big(|k|^{-1}\!\int|\eta||\hat\chi(\eta)||\hat\chi(\eta-m)|d\eta\Big)+O(|k|^{-M})\Big\}.
\]
By Parseval, $\int\hat\chi(\eta)\overline{\hat\chi(\eta-m)}\,d\eta=(2\pi)^d\int\chi^2(t)e^{\pm im\cdot t}dt=\|\hat\chi\|^2\rho_\chi(\pm m)$,
and $|\rho_\chi(-m)|=|\rho_\chi(m)|$; the error integral is $\le C_M(1+|m|)^{-M}$. The case $m=0$ of the display gives
$v_k=\|\hat\chi\|^2f(k)\{1+O(|k|^{-1})\}$; its derivation only needs $|k|\ge2$, so that the segment $[k,k+\eta]$, $|\eta|\le|k|/2$, stays in
$\{|\omega|\ge1\}$. Applied at $k+m$, it gives $v_{k+m}=\|\hat\chi\|^2f(k+m)\{1+O(|k|^{-1})\}$, since $|k+m|\ge3|k|/4\ge3$. The segment $[k,k+m]$ also stays in $\{|\omega|\ge3|k|/4\}$, so the mean value theorem and $|\nabla\log f|\le C|\omega|^{-1}$
give $f(k+m)=f(k)\{1+O(|m||k|^{-1})\}$. Hence $\sqrt{v_kv_{k+m}}=\|\hat\chi\|^2f(k)\{1+O((1+|m|)|k|^{-1})\}$, and this is bounded below by $cf(k)$ by Assumption~\ref{ass:A}, since $1+|k+m|\asymp1+|k|$ for
$|m|\le|k|/4$. The $O(|k|^{-M})$ terms above carry no decay in $m$, but they are absorbed into $C_M(1+|m|)^{-M}|k|^{-1}$ because
$|k|\ge2(1+|m|)$ in this case. Dividing,
$r_{k,k+m}=\rho_\chi(\pm m)+O((1+|m|)^{-M}|k|^{-1})+O((1+|m|)|k|^{-1}|\rho_\chi(m)|)$, and $|\rho_\chi(m)|\le C_M(1+|m|)^{-M}$
because $\chi^2\in C_c^\infty$. If $|m|>|k|/4$ or $|k|<4$, Lemma~\ref{lem:loc} gives
$|r_{k,k+m}|^2+|\rho_\chi(m)|^2\le C_M(1+|m|)^{-M}\le C'_M(1+|m|)^{-M+1}|k|^{-1}$. Rename $M$.
\end{proof}

Note that $\kappa_\chi=\sum_{m\in\Lambda}|\rho_\chi(m)|^2=L^d\int\chi^4/(\int\chi^2)^2$ by Parseval on the torus
$\R^d/L\Z^d$, which contains the support of $\chi^2$, and $\kappa_\chi\ge1$ by Cauchy--Schwarz.

\begin{lemma}[Lattice sums]\label{lem:lattice}
Let $\rho=\sqrt d\,\pi/L$ be the half-diagonal of the cells $Q_k=k+(2\pi/L)[-\tfrac12,\tfrac12)^d$, $k\in\Lambda$. Let $\mathbb H=\{\omega_1>0\}$ and
$\Omega_N=\{\omega\in\mathbb H:K_0\le|\omega|\le N\}$, and assume $K_0>2\rho$. Let $F$ be $C^1$ on $\{|\omega|\ge K_0-2\rho\}$ (or on the part of it met by the cells used, as in Section~\ref{app:grid}). Then
\[
\Big|\sum_{k\in\KN}F(k)-\Big(\frac L{2\pi}\Big)^d\int_{\Omega_N}F\,d\omega\Big|\le\rho\sum_{k\in\KN}\ \sup_{Q_k}|\nabla F|
+\sum_{k\in\Lambda:\ \mathrm{dist}(k,\partial\Omega_N)\le\rho}\ \sup_{Q_k}|F|.
\]
In particular, if $F(\omega)=|\omega|^{-s}\varphi(\omega)$ with $s\le d$, $|\varphi|\le A$ and $|\nabla\varphi(\omega)|\le A|\omega|^{-1}$, then the
right-hand side is at most $CA\,e_{d-1-s}(N)$, where $e_a(N)=N^a$ for $a>0$, $e_0(N)=\log N$ and $e_a(N)=1$ for $a<0$. The same bound,
multiplied by $(\log N)^r$, holds for $r\ge0$ if $|\varphi(\omega)|+|\omega||\nabla\varphi(\omega)|\le A(1+|\log(|\omega|/N)|)^r$.
\end{lemma}
\begin{proof}
The cells tile $\R^d$, each has volume $(2\pi/L)^d$, and $Q_k$ lies in the closed ball of radius $\rho$ around $k$. Write
$\sum_{k\in\KN}F(k)=(L/2\pi)^d\sum_{k\in\KN}\int_{Q_k}F(k)\,d\omega$. Replacing $F(k)$ by $F(\omega)$ inside each cell costs at most
$\rho\sup_{Q_k}|\nabla F|$ per cell, which gives the first sum. It remains to compare $\bigcup_{k\in\KN}Q_k$ with $\Omega_N$. Let $\omega$ lie
in exactly one of the two sets, and let $Q_k\ni\omega$. Suppose $\mathrm{dist}(k,\partial\Omega_N)>\rho$. Then the ball of radius $\rho$ around
$k$ lies either inside $\Omega_N$ or outside its closure. In the first case $k\in\Omega_N$ has $k_1>0$, so $k$ is lexicographically
positive and $k\in\KN$, and both sets contain $Q_k$. In the second case $k\notin\KN$ and $Q_k\cap\Omega_N=\emptyset$. Both cases
contradict the choice of $\omega$. Hence the symmetric difference is covered by the cells with
$\mathrm{dist}(k,\partial\Omega_N)\le\rho$, on which $F$ is defined since $|\omega|\ge K_0-2\rho$. This gives the second sum.

For the special case, $\sup_{Q_k}|\nabla F|\le CA|k|^{-s-1}$ and $\sup_{Q_k}|F|\le CA|k|^{-s}$, because $|\omega|\asymp|k|$ on $Q_k$. The
first sum is therefore $O(A\sum_{|k|\le2N}|k|^{-s-1})=O(Ae_{d-1-s}(N))$. The boundary $\partial\Omega_N$ consists of a piece of the hyperplane
$\{\omega_1=0\}$ and of pieces of the spheres $|\omega|=K_0$ and $|\omega|=N$. The lattice points within $\rho$ of the hyperplane lie in at most
$2\lceil\rho L/2\pi\rceil+1$ translates of a $(d-1)$-dimensional lattice, and they contribute
$O(A\sum_{k'\in\Z^{d-1},|k'|\le2N}(1+|k'|)^{-s})=O(Ae_{d-1-s}(N))$. Those within $\rho$ of the outer sphere number $O(N^{d-1})$ and
contribute $O(AN^{d-1-s})$. Those near the inner sphere contribute $O(A)$. The logarithmic variant is identical, with an extra factor
$(1+\log(2N/|k|))^r\le C(\log N)^r$.
\end{proof}

If $K_0\le2\rho$, apply the lemma with $3\rho$ in place of $K_0$. The finitely many omitted frequencies change every sum below by
$O(1)$. This is negligible, because every such sum enters normalized by $D_{N,jj}^{1/2}\to\infty$. The constants in
Lemma~\ref{lem:lattice} depend on $K_0$ and $\rho$.

\begin{lemma}[Riemann sums and the matrix $G$]\label{lem:G}
Let $D_N=\diag(H_N)$ and $\tilde H_N=D_N^{-1/2}H_ND_N^{-1/2}$. Then $D_{N,jj}$ has the asymptotics stated in
Theorem~\ref{thm:clt}, $D_{N,jj}\to\infty$ for every $j$, $\tilde H_N\to G$, and $G$ is positive definite.
\end{lemma}
\begin{proof}
Let $s\le d$ and let $\varphi$ be an even function in $C^1(S^{d-1})$, extended to $\R^d\setminus\{0\}$ by homogeneity of degree $0$, so that
$|\varphi|\le A$ and $|\nabla\varphi(\omega)|\le A|\omega|^{-1}$. Lemma~\ref{lem:lattice}, polar coordinates and the symmetry $\omega\mapsto-\omega$ (which maps
$\Omega_N$ onto the other half of the shell and preserves $|\omega|^{-s}\varphi$) give
$\sum_{k\in\KN}|k|^{-s}\varphi(k)=\tfrac12(L/2\pi)^d\int_{S^{d-1}}\varphi\,d\sigma\int_{K_0}^Nr^{d-1-s}dr+O(e_{d-1-s}(N))$. The radial integral is $\asymp N^{d-s}$ for $s<d$ and
$\sim\log N$ for $s=d$. By (C1), $a_i(k)a_j(k)=|k|^{-\gamma_i-\gamma_j}\tilde e_i\tilde e_j(k/|k|)+O(|k|^{-\gamma_i-\gamma_j-\delta_*})$, and the error sums are of
smaller order than $\sum_{k}|k|^{-\gamma_i-\gamma_j}$ (or bounded while that sum diverges). Taking $\varphi=\tilde e_i\tilde e_j$ gives
$H_{N,ij}=\tfrac12(L/2\pi)^d\langle\tilde e_i,\tilde e_j\rangle\int_{K_0}^Nr^{d-1-\gamma_i-\gamma_j}dr+o(\cdot)$, where $o(\cdot)$ is of smaller order than
$\sum_k|k|^{-\gamma_i-\gamma_j}$. With $i=j$ and $\|\tilde e_i\|>0$ (as $e_i\not\equiv0$) this gives the asymptotics of $D_{N,ii}$, which diverge because
$2\gamma_i\le d$. If $\gamma_i,\gamma_j<d/2$ it gives
$\tilde H_{N,ij}\to\Upsilon_{ij}\sqrt{(d-2\gamma_i)(d-2\gamma_j)}/(d-\gamma_i-\gamma_j)$. If $\gamma_J=d/2$ and $i<J$, then
$|H_{N,iJ}|\le C\sum_k|k|^{-\gamma_i-d/2}\le CN^{d/2-\gamma_i}$ while $D_{N,ii}D_{N,JJ}\asymp N^{d-2\gamma_i}\log N$, so $\tilde H_{N,iJ}\to0$. Finally, with
$x_i=d/2-\gamma_i>0$, on the block $\{\gamma<d/2\}$ we have $G=\Upsilon\circ R$ with $R_{ij}=2\sqrt{x_ix_j}/(x_i+x_j)$, and
$1/(x_i+x_j)=\int_0^\infty e^{-x_is}e^{-x_js}ds$ is the Gram matrix of the linearly independent functions $e^{-x_is}$ in
$L^2(0,\infty)$, so $R$ is positive definite. $\Upsilon$ is a Gram matrix of unit vectors, hence positive semidefinite with unit diagonal, and
the Schur product theorem gives that $G$ is positive definite (the boundary coordinate, if present, contributes a block equal to $1$).
\end{proof}

\paragraph{Weights} Fix $t\in\R^{J+1}$ and put $u(k)=t^\top D_N^{1/2}H_N^{-1}a(k)$ and
$w(k)^2=\sum_i\bar a_i(k)^2/D_{N,ii}$ with $\bar a_i(k)=\max\{|a_i(k)|,|k|^{-\gamma_i}\}$, which is comparable to $|k|^{-\gamma_i}$ for $|k|\ge K_0$ by (C1). For $N$
large, $H_N$ is invertible and $\|D_N^{1/2}H_N^{-1}D_N^{1/2}\|=\|\tilde H_N^{-1}\|=O(1)$ by Lemma~\ref{lem:G}, so
\begin{equation}\label{eq:uw}
|u(k)|\le C|t|\,w(k),\qquad |u(k)-u(\ell)|\le C|t|\,|k-\ell|\,|k|^{-1}w(k)\quad(|k-\ell|\le|k|/2),
\end{equation}
the second by (C1) and the mean value theorem along the segment $[k,\ell]$, which stays in $\{|\omega|\ge|k|/2\}$.

\begin{lemma}[No concentration]\label{lem:noconc}
$\sum_{k\in\KN}w(k)^2=O(1)$, and for every bounded function $\eta(k)\ge0$ with $\eta(k)\to0$ as $|k|\to\infty$,
$\sum_{k\in\KN}\eta(k)w(k)^2\to0$. Moreover, for each fixed $r>0$, the $w^2$-mass of the boundary layer
$\mathcal S_r=\{k\in\KN:\operatorname{dist}(k,\Lambda\setminus\KN)\le r\}$ tends to $0$, and $\max_{k\in\KN}w(k)\to0$.
\end{lemma}
\begin{proof}
$\bar a_i(k)^2\asymp|k|^{-2\gamma_i}$ for $|k|\ge K_0$ and $D_{N,ii}\asymp\sum_k|k|^{-2\gamma_i}$ by Lemma~\ref{lem:G}, so $\sum_kw(k)^2=O(1)$
(in the isotropic case it equals $J+1+o(1)$). Given $\varepsilon>0$ choose $R$ with $\eta(k)\le\varepsilon$ for $|k|>R$; then
$\sum_k\eta w^2\le C\varepsilon+\sup\eta\sum_i\sum_{|k|\le R}\bar a_i(k)^2/D_{N,ii}$, and the last sum tends to $0$ because
$D_{N,ii}\to\infty$ (this is where $\gamma_i\le d/2$ is used). The layer $\mathcal S_r$ consists of points with $|k|\le K_0+r$,
of points within $r$ of the sphere $|k|=N$, and of points within $r$ of the boundary hyperplane of the half lattice. The first
part has vanishing mass as just shown; the other two have mass
$O((r+1)N^{d-1-2\gamma_i})/D_{N,ii}$, respectively $O((r+1)\sum_{k'\in\Lambda',|k'|\le N}(1+|k'|)^{-2\gamma_i})/D_{N,ii}$ with $\Lambda'$ a
$(d-1)$-dimensional lattice, and both ratios tend to $0$ ($O(r/N)$, $O(r/N)$ up to logarithms, or bounded over divergent).
Finally $w(k)^2\le\sum_iC K_0^{-2\gamma_i}/D_{N,ii}\to0$.
\end{proof}

\begin{lemma}[CLT for Gaussian quadratic forms]\label{lem:qf}
Let $\xi_N\sim\mathcal N(0,S_N)$ in $\R^{n_N}$ and $M_N$ symmetric, and let $\tau_{N,i}$ be the eigenvalues of
$S_N^{1/2}M_NS_N^{1/2}$. If $\max_i|\tau_{N,i}|\to0$ and $2\sum_i\tau_{N,i}^2\to\sigma^2>0$, then
$\xi_N^\top M_N\xi_N-\E\,\xi_N^\top M_N\xi_N\Rightarrow\mathcal N(0,\sigma^2)$.
\end{lemma}
\begin{proof}
The centered form equals $\sum_i\tau_{N,i}(\zeta_i^2-1)$ with $\zeta_i$ i.i.d.\ standard normal. Its cumulants of order $p\ge3$ are
$2^{p-1}(p-1)!\sum_i\tau_{N,i}^p$, bounded in absolute value by $2^{p-1}(p-1)!\max_i|\tau_{N,i}|^{p-2}\sum_i\tau_{N,i}^2\to0$.
\end{proof}

\subsection{Proof of Theorem~\ref{thm:clt}}

\paragraph{Step 1: bias} By (C3), $\E\hat\mu-\mu=H_N^{-1}\sum_{k\in\KN}a(k)\varrho_k$, so
$D_N^{1/2}(\E\hat\mu-\mu)=\tilde H_N^{-1}b_N$ with $b_{N,i}=D_{N,ii}^{-1/2}\sum_ka_i(k)\varrho_k$ and
\[
|b_{N,i}|\le C\,\frac{\sum_{k\in\KN}|k|^{-\gamma_i-\gamma_{J+1}}}{\big(\sum_{k\in\KN}|k|^{-2\gamma_i}\big)^{1/2}}.
\]
If $\gamma_i+\gamma_{J+1}<d$, the ratio is at most $CN^{d-\gamma_i-\gamma_{J+1}}/N^{d/2-\gamma_i}=N^{d/2-\gamma_{J+1}}\to0$. If
$\gamma_i+\gamma_{J+1}=d$, the numerator is $O(\log N)$ and $\gamma_i<d/2$, so the denominator is $\asymp N^{d/2-\gamma_i}$. If
$\gamma_i+\gamma_{J+1}>d$, the numerator is bounded and the denominator diverges. Hence $D_N^{1/2}(\E\hat\mu-\mu)\to0$.

\paragraph{Step 2: variance} $t^\top D_N^{1/2}(\hat\mu-\E\hat\mu)=\sum_ku(k)(Z_k-\E Z_k)$. By Isserlis' theorem,
$\Cov(|X_k|^2,|X_\ell|^2)=|\Sigma_{k\ell}|^2+|\Pi_{k\ell}|^2$, so with $p_{k\ell}=\Pi_{k\ell}/\sqrt{v_kv_\ell}$ and (C2),
\[
V_N:=\Var\Big(\sum_ku(k)Z_k\Big)=\mu_0^2\sum_{k,\ell\in\KN}u(k)u(\ell)(1+\epsilon_k)(1+\epsilon_\ell)\big(|r_{k\ell}|^2+|p_{k\ell}|^2\big).
\]
We show $V_N=\mu_0^2\kappa_\chi\sum_ku(k)^2+o(1)$. All error terms below are bounded by $C|t|^2\sum_k\eta(k)w(k)^2$ for some
$\eta(k)\to0$, or by the $w^2$-mass of a boundary layer, and hence vanish by Lemma~\ref{lem:noconc}.
\begin{enumerate}
\item \emph{The factors $(1+\epsilon_k)(1+\epsilon_\ell)$.} Using $|u(k)u(\ell)|\le\frac12(u(k)^2+u(\ell)^2)$, symmetry, and
$\sup_k\sum_\ell(|r_{k\ell}|^2+|p_{k\ell}|^2)\le C$ (Lemma~\ref{lem:loc}), replacing them by $1$ costs at most
$C\sum_ku(k)^2\{|\epsilon_k|+\sum_\ell(|r_{k\ell}|^2+|p_{k\ell}|^2)|\epsilon_\ell|\}$. The bracket tends to $0$ as $|k|\to\infty$,
since $\epsilon_\ell\to0$ and the weights $|r_{k\ell}|^2+|p_{k\ell}|^2$ concentrate on $|\ell\mp k|=O(1)$, hence on $|\ell|\ge|k|-O(1)$. Splitting at
$|\ell\mp k|\le|k|/2$ gives $\eta(k)=O(|k|^{-\delta_*}+|k|^{-M+d})$.
\item \emph{Symmetrization.} Since $|r_{k\ell}|=|r_{\ell k}|$,
\[
\sum_{k,\ell}u(k)u(\ell)|r_{k\ell}|^2=\sum_ku(k)^2\sum_{\ell\in\KN}|r_{k\ell}|^2-\tfrac12\sum_{k,\ell}|r_{k\ell}|^2\{u(k)-u(\ell)\}^2.
\]
For $|k-\ell|\le|k|/2$, \eqref{eq:uw} and Lemma~\ref{lem:loc} bound the second sum by $C|t|^2\sum_k|k|^{-2}w(k)^2$. For
$|k-\ell|>|k|/2$ we have $|k-\ell|\ge|\ell|/3$, and $(u(k)-u(\ell))^2\le2u(k)^2+2u(\ell)^2$ gives the bound
$C|t|^2\sum_kw(k)^2(1+|k|)^{-M}$.
\item \emph{Completing the lattice.} By Lemma~\ref{lem:locstat},
\[
\Big|\sum_{\ell\in\KN}|r_{k\ell}|^2-\kappa_\chi\Big|\le C|k|^{-1}+\sum_{m:\,k+m\notin\KN}|\rho_\chi(m)|^2.
\]
The last sum is at most
$\sum_{|m|>r}|\rho_\chi(m)|^2$ for $k\notin\mathcal S_r$ and at most $\kappa_\chi$ otherwise. Letting $N\to\infty$ and then
$r\to\infty$ shows that this step costs $o(1)$.
\item \emph{Conjugate terms.} By Lemma~\ref{lem:loc}, $|p_{k\ell}|^2\le C_M(1+|k+\ell|)^{-M}$. For $k,\ell$ in the half lattice,
the first coordinates satisfy $k_1,\ell_1\ge0$, so $|k+\ell|\ge k_1+\ell_1\ge k_1$. Hence
$\sum_{k,\ell}|u(k)u(\ell)||p_{k\ell}|^2\le C|t|^2\sum_kw(k)^2(1+k_1)^{-M+d}$. The points with $k_1\le r$ lie in the boundary layer $\mathcal S_{r+2\pi/L}$,
so this tends to $0$ by the boundary-layer part of Lemma~\ref{lem:noconc}, letting $N\to\infty$ and then $r\to\infty$.
\end{enumerate}
Finally $\sum_ku(k)^2=t^\top D_N^{1/2}H_N^{-1}\big(\sum_ka(k)a(k)^\top\big)H_N^{-1}D_N^{1/2}t=t^\top\tilde H_N^{-1}t\to t^\top G^{-1}t$.
Therefore $V_N\to\mu_0^2\kappa_\chi\,t^\top G^{-1}t>0$.

\paragraph{Step 3: asymptotic normality} Let $\xi=(\mathrm{Re}\,X_k,\mathrm{Im}\,X_k)_{k\in\KN}$, a centered real Gaussian vector
with covariance $S$, so $\sum_ku(k)Z_k=\xi^\top M\xi$ with $M=\diag\{u(k)/B_0(k)\}\otimes I_2$. Let $V=\diag(v_k)\otimes I_2$. The
nonzero eigenvalues of $S^{1/2}MS^{1/2}$ coincide with those of $(V^{1/2}MV^{1/2})(V^{-1/2}SV^{-1/2})$, so
\begin{align*}
\max_i|\tau_i|&\le\|V^{1/2}MV^{1/2}\|_{\mathrm{op}}\|V^{-1/2}SV^{-1/2}\|_{\mathrm{op}}\\
&\le C\max_k|u(k)|\frac{v_k}{B_0(k)}\le C|t|\max_kw(k)\to0.
\end{align*}
Here the entries of $V^{-1/2}SV^{-1/2}$ are bounded by $|r_{k\ell}|+|p_{k\ell}|$, so its operator norm is bounded by the Schur test
and Lemma~\ref{lem:loc}; the last step uses Lemma~\ref{lem:noconc}. Since $2\sum_i\tau_i^2=V_N$ has a positive limit by Step~2,
Lemma~\ref{lem:qf} gives $t^\top D_N^{1/2}(\hat\mu-\E\hat\mu)\Rightarrow\mathcal N(0,\mu_0^2\kappa_\chi t^\top G^{-1}t)$. Together with
Step~1 and the Cram\'er--Wold device, this proves the theorem. \hfill$\square$

\begin{remark}\label{rem:rates}
(i) The theorem concerns the localized integrals $X_k$; the grid version, with the sampled taper and the aliased density,
is Theorem~\ref{thm:grid}, proved in Section~\ref{app:grid}.
(ii) The proof gives no single rate. The error terms are of the following orders:
\begin{itemize}
\item the factors $(1+\epsilon_k)$ of Step~2: $\sum_k|k|^{-\gamma_1}w(k)^2$, which in every coordinate $i$ with $\gamma_i<d/2$ is $N^{-\min(\gamma_1,\,d-2\gamma_i)}$ (times
$\log N$ when the two are equal), and $(\log N)^{-1}$ in a boundary coordinate;
\item the bias: the entries $b_{N,i}$ of Step~1 are of order $N^{-\min(\gamma_{J+1}-d/2,\,d/2-\gamma_i)}$ for $\gamma_i<d/2$ (times $\log N$ when the two exponents
are equal), and $(\log N)^{-1/2}$ in a boundary coordinate. After multiplication by $\tilde H_N^{-1}$ every coordinate generically carries the slowest of
these; in the boundary case the other coordinates carry $(\log N)^{-1}$;
\item $\tilde H_N-G$: relative $N^{-\min(\delta_*,x_i+x_j)}$ (times $\log N$ when equal), the $K_0$-terms $(K_0/N)^{x_i+x_j}$ with $x_i=d/2-\gamma_i$,
the lattice-point discrepancy of relative order $e_{d-1-s}(N)/N^{d-s}$ with $s=\gamma_i+\gamma_j$, and $(\log N)^{-1/2}$, with a constant of order $x_{J-1}^{-1/2}$, in the boundary block;
\item the smoothness term of Lemma~\ref{lem:locstat} in Step~2: $\sum_k|k|^{-1}w(k)^2$, of order $N^{-\min(1,d-2\gamma_i)}$ (times $\log N$ when equal), and
$(\log N)^{-1}$ in a boundary coordinate;
\item Step~3: $\max_kw(k)\asymp D_{N,JJ}^{-1/2}$, i.e.\ $N^{-(d/2-\gamma_J)}$, or $(\log N)^{-1/2}$ in the boundary case;
\item the boundary layers: $o(1)$, without a rate.
\end{itemize}
The slowest of these explain the slow convergence observed in Section~\ref{sec:numerics}; see also Remark~\ref{rem:finiteN}.
\end{remark}

\subsection{Proofs of Theorems~\ref{thm:unknownbeta} and~\ref{thm:grid}}
These are given in Sections~\ref{app:unknownbeta} and~\ref{app:grid}. The grid case reduces to the lemmas above through uniform
symbol bounds for the aliased spectral density in a window around each frequency (Lemma~\ref{lem:alias}). The unknown-smoothness
case combines a pilot (Lemmas~\ref{lem:pilot} and~\ref{lem:ratiopilot}) with a one-step analysis (Proposition~\ref{prop:onestep}).
\section{Identifiability: an operator proof and the Fisher information}\label{sec:identifiability}

\begin{proof}[Proof of Theorem~\ref{thm:dichotomy}, reduction and equivalence half]
\emph{Reduction.} Let $U$ be a bounded open set. Since $f_\theta$ is integrable, $Y$ is mean-square continuous. Hence for
$\psi\in L^2(U)$ the mean-square integral $Y(\psi)=\int_U\psi(t)Y(t)\,dt$ exists, and $\E_\theta Y(\psi)Y(\psi')=\langle\mathcal C\psi,\psi'\rangle$ with
$\mathcal C\psi(t)=\int_UK_\theta(t-s)\psi(s)\,ds$. By Fubini, $\langle\mathcal C\psi,\psi\rangle=\int f_\theta|\hat\psi|^2d\omega=:Q_f(\psi)$ (with $f=f_\theta$).
Each $Y(t)$, $t\in U$, is the mean-square limit, under every $P_\theta$, of $Y(\psi_n)$ with $\psi_n$ the normalized indicator of a ball of
radius $1/n$ around $t$ contained in $U$. Hence the Gaussian space $\overline{\mathrm{span}}\{Y(t):t\in U\}\subset L^2(P_\theta)$ is the closure
of $\{Y(\psi):\psi\in L^2(U)\}$. Its covariance structure is the inner product $\langle\mathcal C\psi,\psi'\rangle$ on $L^2(U)$. Since the same $\psi_n$
approximate $Y(t)$ under $P_\theta$ and $P_{\theta'}$, the conditions below on $L^2(U)$ are equivalent to the Feldman--H\'ajek conditions for the two
inner products on $\mathrm{span}\{Y(t):t\in U\}$. Conversely, each $Y(\psi)$ is approximated jointly in both norms by elements of that span: since
$Q_f(\psi)\le(2\pi)^d\|f\|_\infty\|\psi\|^2_{L^2}$, continuous $\psi$ are dense in both norms at once, and for them (taken compactly supported in $U$) Riemann sums converge in both norms by
uniform continuity of $K_\theta$ and $K_{\theta'}$; a common subsequence converges almost surely under both laws, so $Y(\psi)$ is measurable
with respect to $\sigma\{Y(t):t\in U\}$ for both. $\mathcal C$ is injective,
because $f_\theta>0$, so the completion of $L^2(U)$ in this inner product is identified with $\overline{\mathcal C^{1/2}L^2(U)}=L^2(U)$ through
$\psi\mapsto \mathcal C^{1/2}\psi$. Let $\mathcal C'$ be defined in the same way from $K_{\theta'}$. By the Feldman--H\'ajek theorem for Gaussian processes
\citep[Ch.~III]{IbragimovRozanov1978}, see also \citet[Theorem~6.4.6]{Bogachev1998}, $P_\theta|_U$ and $P_{\theta'}|_U$ are either equivalent or mutually
singular. They are equivalent if and only if (i) $c\langle\mathcal C\psi,\psi\rangle\le\langle\mathcal C'\psi,\psi\rangle\le c^{-1}\langle\mathcal C\psi,\psi\rangle$ for some
$c>0$ and all $\psi\in L^2(U)$, and (ii) the bounded self-adjoint operator $\mathcal T$ on $L^2(U)$ with $\langle\mathcal T\mathcal C^{1/2}\psi,\mathcal C^{1/2}\psi'\rangle=\langle\mathcal C'\psi,\psi'\rangle$ (the closure of
$\mathcal C^{-1/2}\mathcal C'\mathcal C^{-1/2}$, which exists by (i)) satisfies: $\mathcal T-I$ is Hilbert--Schmidt. Equivalence passes to smaller
index sets, and singularity to larger ones. So it suffices to prove equivalence for an open ball $U\supset D$, and singularity for $U=D^\circ$.

\emph{Equivalence.} Let $M_d(\theta)=M_d(\theta')$ and let $U$ be an open ball containing $D$. By Assumption~\ref{ass:A},
$c\le f_{\theta'}/f_\theta\le c^{-1}$, which gives (i). Put $r=f_{\theta'}/f_\theta-1$. Then $|r|\le c^{-1}$ everywhere. For $|\omega|\ge1$
the jet terms cancel, $f_{\theta'}-f_\theta=R_{\theta'}-R_\theta$, so by (B1) $|r(\omega)|\le C|\omega|^{-2\beta-\gamma_{J+1}}/f_\theta(\omega)\le
C|\omega|^{-\gamma_{J+1}}$. Since $2\gamma_{J+1}>d$, $\int r^2\,d\omega<\infty$. After complexifying $L^2(U)$ as in the proof of Theorem~\ref{thm:fisher}(b) (which does not change Hilbert--Schmidt norms),
$\mathcal T-I$ is unitarily equivalent to $PM_rP$ restricted to the
range of $P$, where $M_r$ is multiplication by $r$ on $L^2(f_\theta\,d\omega)$ and $P$ is the orthogonal projection onto the closure
$\mathcal W$ of $\{\hat\psi:\psi\in L^2(U;\mathbb C)\}$. This is the computation in the proof of Theorem~\ref{thm:fisher}(b), with $s_\Delta$ replaced by
$r$. The display before items~1--2 of that proof and those items, with $D$ replaced by $U$ (and $\zeta=1$ on $U$), use only Assumption~\ref{ass:A}, and give $\|\mathcal T-I\|_{\HS}^2\le C_U\int r^2\,d\omega<\infty$. This is (ii).
This is \citet[Thm.~4]{SkorokhodYadrenko1973}, stated for homogeneous fields under the additional hypothesis $f_\theta\asymp|\varphi_0|^2$
with $\varphi_0$ the Fourier transform of a square-integrable function with bounded support; \citet[p.~120]{Stein1999} gives the version in which this
is required only as $|\omega|\to\infty$. Densities with $f_\theta\asymp(1+|\omega|)^{-2\beta}$, $2\beta>d$, satisfy it as $|\omega|\to\infty$ (which is all the cited version requires; our proof does not use it): if $\mathcal G_\beta$ is the Bessel kernel with
$\hat{\mathcal G}_\beta=(1+|\omega|^2)^{-\beta/2}$ and $\zeta\in C_c^\infty$ has $\zeta(0)=1$, then $\zeta\mathcal G_\beta\in L^2$ and $\widehat{\zeta\mathcal G_\beta}=\hat{\mathcal G}_\beta+O(|\omega|^{-\beta-1})$. The bound above uses only
Assumption~\ref{ass:A}.

\emph{Singularity.} If $M_d(\theta)\ne M_d(\theta')$, the singularity half below shows, with $U=D^\circ$, that $\mathcal T-I$ is not
Hilbert--Schmidt, so the measures are mutually singular. That argument allows direction-dependent jets and sign changes of
$f_{\theta'}-f_\theta$, and uses (B1) only. For radial $f_\theta$, where the first differing jet coefficient is a constant and the sign
condition holds automatically, this also follows from \citet[Cor.~1 and Remarks~4, 5, 8]{Krasnitskii1994}.
\end{proof}

\paragraph{Singularity half of Theorem~\ref{thm:dichotomy}}
Let $U=D^\circ$, take the taper $\chi$ of Section~\ref{sec:estimator} with support in $U$, and work in $L^2(U)$ with the operators
$\mathcal C,\mathcal C',\mathcal T$ of the proof of Theorem~\ref{thm:dichotomy}. Write $Q_f(\psi,\psi')=\langle\mathcal C\psi,\psi'\rangle$ and $Q_f(\psi)=Q_f(\psi,\psi)$.
For $k\in\Kp$ with $|k|\ge K_0$ let $\psi_k=\mathrm{Re}\{\chi(t)e^{ik\cdot t}\}$, and $\mathbf e_k=\mathcal C^{1/2}\psi_k/Q_f(\psi_k)^{1/2}$. (The family of
imaginary parts could be added but is not needed.)

\emph{Bessel bound.} Since $\psi_k=\frac12(\chi_k+\overline{\chi_k})$ with $\chi_k=\chi e^{ik\cdot t}$, $Q_f(\psi_k,\psi_\ell)$ is a linear
combination, with coefficients of modulus $\frac14$, of $\Sigma_{k\ell}$, $\Pi_{k\ell}$ and their conjugates. (Here $\Sigma_{k\ell},\Pi_{k\ell}$ are those of the original coefficients $X_k$, which are the complex conjugates of those of Section~\ref{sec:proofs};
the moduli, and hence the bounds of Lemma~\ref{lem:loc}, are the same.) By Lemma~\ref{lem:loc},
$|Q_f(\psi_k,\psi_\ell)|\le C_M\{(1+|k-\ell|)^{-M}+(1+|k+\ell|)^{-M}\}\sqrt{v_kv_\ell}$. Also $Q_f(\psi_k)=\frac12(v_k+\mathrm{Re}\,\Pi_{kk})$ with
$|\Pi_{kk}|\le C_M(1+2|k|)^{-M}v_k$, so there is $R_0$ such that $Q_f(\psi_k)\ge v_k/4$ for $|k|\ge R_0$. For the finitely many $k$ with $K_0\le|k|<R_0$,
$Q_f(\psi_k)>0$ because $\mathcal C$ is injective. Hence the Gram matrix $(\langle \mathbf e_k,\mathbf e_\ell\rangle)$ has entries bounded by
$C_M\{(1+|k-\ell|)^{-M}+(1+|k+\ell|)^{-M}\}$. By the Schur test it is bounded on $\ell^2(\Kp)$, with norm $B_*$ say, so
$\sum_k|\langle \mathbf e_k,x\rangle|^2\le B_*\|x\|^2$ for all $x\in L^2(U)$. For any operator $\mathcal A$ and orthonormal basis $(\epsilon_i)$,
\[
\sum_k|\langle \mathcal A\mathbf e_k,\mathbf e_k\rangle|^2\le\sum_k\|\mathcal A\mathbf e_k\|^2=\sum_i\sum_k|\langle \mathbf e_k,\mathcal A^*\epsilon_i\rangle|^2\le B_*\|\mathcal A^*\|_{\HS}^2=B_*\|\mathcal A\|_{\HS}^2 .
\]
Only this upper bound is needed, so no analysis of the boundary of $D$ is required.

\emph{The diagonal entries.} By the definition of $\mathcal T$, $\langle(\mathcal T-I)\mathbf e_k,\mathbf e_k\rangle=Q_{f'}(\psi_k)/Q_f(\psi_k)-1$. By the
same computation for $f'$ and Lemma~\ref{lem:loc}, this equals $\delta_k+O(|k|^{-M})$ with $\delta_k=v_{f'}(k)/v_f(k)-1=v_{f'-f}(k)/v_f(k)$.
Let $j^*=\min\{j:c_j(\theta',\cdot)\ne c_j(\theta,\cdot)\}$, $\gamma^*=\gamma_{j^*}$ and $\Delta c=c_{j^*}(\theta',\cdot)-c_{j^*}(\theta,\cdot)\not\equiv0$.
For $|\omega|\ge1$, $f'-f=\sum_{j\ge j^*}\{c_j(\theta',\omega/|\omega|)-c_j(\theta,\omega/|\omega|)\}|\omega|^{-2\beta-\gamma_j}+(R_{\theta'}-R_\theta)$.
Multiply each homogeneous term by $1-\eta_0$, with $\eta_0\in C_c^\infty$ equal to $1$ on $\{|\omega|\le\frac12\}$ and $0$ on $\{|\omega|\ge1\}$. The
results are bounded and, since the angular factors are $C^2$, satisfy the symbol bounds of Lemma~\ref{lem:smooth}, which gives their
contribution $\|\hat\chi\|^2\{c_j(\theta',k/|k|)-c_j(\theta,k/|k|)\}|k|^{-2\beta-\gamma_j}+O(|k|^{-2\beta-\gamma_j-2})$. The rest of $f'-f$ is bounded by $C|\omega|^{-2\beta-\gamma_{J+1}}$ on
$\{|\omega|\ge1\}$ by (B1), and by a constant on $\{|\omega|<1\}$. Lemma~\ref{lem:peetre}, applied to the weight $(1+|\omega|)^{-2\beta-\gamma_{J+1}}$, and the decay of $\hat\chi$ then bound its
contribution to $v_{f'-f}(k)$ by $C|k|^{-2\beta-\gamma_{J+1}}$. The same argument gives $v_f(k)=\|\hat\chi\|^2c_0(k/|k|)|k|^{-2\beta}\{1+O(|k|^{-\delta'})\}$.
Hence
\[
\delta_k=\frac{\Delta c(k/|k|)}{c_0(k/|k|)}|k|^{-\gamma^*}+O(|k|^{-\gamma^*-\delta'}),\qquad\delta'=\min\{2,\gamma_1,\gamma_{j^*+1}-\gamma_{j^*}\}>0,
\]
with an additive error (the leading term may vanish in some directions), where $\gamma_1$ is read as $\gamma_{J+1}$ if $J=0$. Only (B1) has been used.

\emph{Divergence.} $\Delta c$ is continuous and not identically zero, so there is an open cone $\mathcal V$, which we may shrink to lie in
$\{\omega_1>0\}$ or in $\{\omega_1<0\}$, on which $|\Delta c|\ge c_*>0$. The jet coefficients are unique, since $c_j(y)=\lim_{\varrho\to\infty}\varrho^{2\beta+\gamma_j}\{f(\varrho y)-\sum_{i<j}c_i(y)\varrho^{-2\beta-\gamma_i}\}$ for $y\in S^{d-1}$ (the
limit exists because $\gamma_j<\gamma_{J+1}$). So they inherit evenness from $f_\theta$ and $f_{\theta'}$, and $\Delta c(-y)=\Delta c(y)$. Hence
we may take $\mathcal V\subset\{\omega_1>0\}$, whose lattice points lie in $\Kp$. There is $R$ such that $|\delta_k|\ge c|k|^{-\gamma^*}$ for $k\in\mathcal V$ with $|k|\ge R$.
Suppose $P_\theta|_U\equiv P_{\theta'}|_U$. Then $\mathcal T-I$ is Hilbert--Schmidt, and
\[
\infty>B_*\|\mathcal T-I\|_{\HS}^2\ge\sum_k|\langle(\mathcal T-I)\mathbf e_k,\mathbf e_k\rangle|^2\ge c\sum_{k\in\Lambda\cap\mathcal V,\ |k|\ge R}|k|^{-2\gamma^*},
\]
and the last sum diverges because $2\gamma^*\le d$. Hence the laws are not equivalent, and they are mutually singular by the dichotomy. No
sign condition on $\Delta c$ is needed, in contrast with \citet{Krasnitskii1994}.

\paragraph{Proof of Theorem~\ref{thm:fisher}(a)} Let $j^*=\min\{j:\partial_\Delta c_j(\theta,\cdot)\not\equiv0\}$, which exists because
$\partial_\Delta M_d(\theta)\ne0$, so $\gamma_{j^*}\le d/2$. Apply the Bessel inequality to $\mathcal A=\mathcal C^{-1/2}(\partial_\Delta\mathcal C)\mathcal C^{-1/2}$, which is bounded
because $|s_\Delta|\le C$, with $s_\Delta=\partial_\Delta f/f$ as in Theorem~\ref{thm:fisher}. As above, and because $\partial_\Delta f$ is even, $\langle \mathcal A\mathbf e_k,\mathbf e_k\rangle=v_{\partial_\Delta f}(k)/v_f(k)+O(|k|^{-M})$; here the conjugate term is bounded by
$C\int f|\hat\chi(\omega-k)||\hat\chi(-\omega-k)|\,d\omega\le C_M(1+2|k|)^{-M}v_k$, using $|\partial_\Delta f|\le Cf$ and the proof of Lemma~\ref{lem:loc}; evenness also makes
$\partial_\Delta c_{j^*}$ even, so the cone below can be placed in $\{\omega_1>0\}$, and the expansion of $\partial_\Delta f$ assumed in
Theorem~\ref{thm:fisher} gives $\langle \mathcal A\mathbf e_k,\mathbf e_k\rangle=\{\partial_\Delta c_{j^*}(k/|k|)/c_0(k/|k|)\}|k|^{-\gamma_{j^*}}+O(|k|^{-\gamma_{j^*}-\delta'})$. Summing the
squares over a cone on which $|\partial_\Delta c_{j^*}|$ is bounded below, chosen as above, diverges because $2\gamma_{j^*}\le d$. \hfill$\square$

\paragraph{Proof of Theorem~\ref{thm:fisher}(b)} We work with the complexifications of $L^2(D)$ and of the covariance operators.
This does not change Hilbert--Schmidt norms, and it makes $\mathcal W$ below a complex subspace. Let $\mathcal W$ be the closure of
$\{\hat\psi:\psi\in L^2(D)\}$ in $L^2(f\,d\omega)$
(the space $\mathcal W_{\mathcal D}(F_1)$ of \citealp{SkorokhodYadrenko1973}). The map $\mathcal C^{1/2}\psi\mapsto\hat\psi$ extends to an isometry of
$\overline{\mathcal C^{1/2}L^2(D)}$ onto $\mathcal W$, and for $\mathcal A=\mathcal C^{-1/2}(\partial_\Delta\mathcal C)\mathcal C^{-1/2}$,
$\langle \mathcal A\mathcal C^{1/2}\psi,\mathcal C^{1/2}\psi'\rangle=\langle(\partial_\Delta\mathcal C)\psi,\psi'\rangle=\int s_\Delta\,f\,\hat\psi\,\overline{\hat\psi'}\,d\omega$ with
$s_\Delta=\partial_\Delta f/f$. Thus $\mathcal A$ is unitarily equivalent to $PM_{s_\Delta}P$ restricted to $\mathcal W$, where $M_{s_\Delta}$ is multiplication by $s_\Delta$ on $L^2(f\,d\omega)$ and $P$ is the
orthogonal projection onto $\mathcal W$. For an orthonormal basis $(g_k)$ of $\mathcal W$,
\begin{align*}
\|\mathcal A\|_{\HS}^2=\|PM_{s_\Delta}P\|_{\HS}^2\le\|M_{s_\Delta}P\|_{\HS}^2&=\sum_k\int s_\Delta^2f|g_k|^2\,d\omega\\
&=\int s_\Delta(\omega)^2f(\omega)\sum_k|g_k(\omega)|^2\,d\omega .
\end{align*}
\begin{enumerate}
\item \emph{A pointwise bound on $\mathcal W$.} Fix $\zeta\in C_c^\infty(\R^d)$ with $\zeta=1$ on $D$. For $\psi\in L^2(D;\mathbb C)$ we have $\psi=\zeta\psi$,
so $\hat\psi=(2\pi)^{-d}\hat\psi*\hat\zeta$. By Cauchy--Schwarz and Lemma~\ref{lem:peetre}, which gives $1/f(\xi)\le C(1+|\omega-\xi|)^{2\beta}/f(\omega)$,
\[
|\hat\psi(\omega)|^2\le(2\pi)^{-2d}\int f|\hat\psi|^2\,d\xi\int\frac{|\hat\zeta(\omega-\xi)|^2}{f(\xi)}\,d\xi\le\frac{C_D}{f(\omega)}\,\|\hat\psi\|^2_{L^2(f)},
\]
since $\hat\zeta$ is a Schwartz function. The bound passes to the closure $\mathcal W$: if $\hat\psi_n\to g$ in $L^2(f)$, it shows that $\hat\psi_n$
converges locally uniformly, and the limit is a continuous representative of $g$ that obeys the same bound.
\item Consequently point evaluation is a bounded functional on $\mathcal W$, with norm at most $(C_D/f(\omega))^{1/2}$. For any
orthonormal basis, $\sum_k|g_k(\omega)|^2=\sup\{|g(\omega)|^2:g\in\mathcal W,\ \|g\|=1\}\le C_D/f(\omega)$. (This is the bound of
\citealp[Lemma, \S2]{SkorokhodYadrenko1973} in the present setting; the argument above uses only Assumption~\ref{ass:A}.)
\item Therefore $\|\mathcal A\|_{\HS}^2\le C_D\int s_\Delta^2\,d\omega$. If $\partial_\Delta M_d(\theta)=0$, then $s_\Delta$ is bounded by hypothesis and,
by the expansion of $\partial_\Delta f$, in which all coefficients vanish, $s_\Delta(\omega)=O(|\omega|^{-\gamma_{J+1}})$ at infinity. Since $2\gamma_{J+1}>d$, $\int s_\Delta^2<\infty$. \hfill$\square$
\end{enumerate}
Combining with part~(a): under the hypotheses of Theorem~\ref{thm:fisher}, along any direction,
$c\sum_{k}\langle \mathcal A\mathbf e_k,\mathbf e_k\rangle^2\le\mathcal I_\infty(\theta)[\Delta]\le C\int(\partial_\Delta\log f)^2\,d\omega$. Both sides are infinite exactly when
$\partial_\Delta M_d(\theta)\ne0$: the left side by (a), and the right side because then $|s_\Delta|\ge c|\omega|^{-\gamma_{j^*}}$ on a cone. Without the
expansion hypothesis this equivalence fails: along the path $f+t\varepsilon(2\pi)^{-d}\hat\Xi$ of Proposition~\ref{prop:oscill}, $\int s_\Delta^2=\infty$
while $\partial_\Delta\mathcal C=0$ on $D$. The same upper bound with $s_\Delta$ replaced by $r=f'/f-1$ is a quantitative form of
\citet[Theorem~4]{SkorokhodYadrenko1973}.

\paragraph{Why the jet structure is needed} The next example shows that the condition $\gamma_{J+1}>d/2$ on the remainder, with
homogeneous coefficients at all orders up to $d/2$, cannot be replaced by a size condition on $f'-f$. Without such structure,
$\int(f'/f-1)^2<\infty$ is sufficient but not necessary for equivalence. Throughout, $K(x)=\int e^{i\omega\cdot x}f(\omega)\,d\omega$ and $\hat\Xi(\omega)=\int\Xi(x)e^{-i\omega\cdot x}\,dx$.

\begin{proposition}\label{prop:oscill}
Let $f$ satisfy Assumption~\ref{ass:A}, let $D$ be bounded, let $0<\gamma\le d/2$, and let $R_2>R_1>\operatorname{diam}D$. There is a continuous, radial,
real function $\Xi$ supported in $\{R_1\le|x|\le R_2\}$ such that, for all sufficiently small $\varepsilon>0$:
\begin{enumerate}
\item $K'=K+\varepsilon\Xi$ is a covariance function, with spectral density $f'=f+\varepsilon(2\pi)^{-d}\hat\Xi$ satisfying
Assumption~\ref{ass:A}, and $|f'-f|\le C|\omega|^{-2\beta-\gamma}$ for $|\omega|\ge1$;
\item $\int(f'/f-1)^2\,d\omega=\infty$;
\item the laws of $Y$ on $D$ under $K$ and under $K'$ coincide.
\end{enumerate}
\end{proposition}

\begin{proof}[Proof of Proposition~\ref{prop:oscill}]
Let $s=2\beta+\gamma-(d+1)/2$, so $s>(d-1)/2+\gamma>0$ because $\beta>d/2$. Choose $\zeta\in C^\infty(\R)$ with $\zeta=1$ on $(-\infty,R_1+\varepsilon_0]$
and $\zeta=0$ on $[R_2,\infty)$, where $0<\varepsilon_0<R_2-R_1$, and set $\Xi(x)=\xi(|x|)$ with $\xi(r)=(r-R_1)_+^s\zeta(r)$. Then $\Xi$ is
continuous, real, radial and supported in $\{R_1\le|x|\le R_2\}$.

\emph{Fourier asymptotics.} Write $\varrho=|\omega|$ and $\nu_B=d/2-1$. For $d\ge2$, \citet[Ch.~IV, Thm.~3.3, p.~155]{SteinWeiss1971},
rewritten for the convention $e^{-i\omega\cdot x}$ (their transform evaluated at $\omega/2\pi$), gives
$\hat\Xi(\omega)=(2\pi)^{d/2}\varrho^{-\nu_B}\int_0^\infty\xi(r)J_{\nu_B}(\varrho r)r^{d/2}\,dr$. For $d=1$ the same formula holds with
$J_{-1/2}(z)=(2/\pi z)^{1/2}\cos z$, since then $\hat\Xi(\omega)=2\int_0^\infty\xi(r)\cos(\varrho r)\,dr$. Hankel's expansion \citep[(10.17.5)]{DLMF} gives, for $z\ge1$,
$J_{\nu_B}(z)=(2/\pi z)^{1/2}\,\mathrm{Re}\{e^{i(z-\nu_B\pi/2-\pi/4)}(1+a(z))\}$ with $|a^{(n)}(z)|\le C_nz^{-1-n}$. (Here $1+a(z)=(\pi z/2)^{1/2}e^{-i(z-\nu_B\pi/2-\pi/4)}H^{(1)}_{\nu_B}(z)$; the expansion of $H^{(1)}_{\nu_B}$ holds
uniformly in a sector $|\mathrm{ph}\,z|\le\pi-\delta$, so the derivative bounds follow from Cauchy's estimates on discs of radius $z/2$.) Substitute $r=R_1+t$ and put
$\varphi(t)=\zeta(R_1+t)(R_1+t)^{(d-1)/2}$, which is smooth, has compact support in $[0,R_2-R_1)$ and satisfies $\varphi(0)=R_1^{(d-1)/2}>0$. Then
\begin{multline*}
\int_0^\infty\xi(r)J_{\nu_B}(\varrho r)r^{d/2}\,dr\\
=\Big(\frac2{\pi\varrho}\Big)^{1/2}\mathrm{Re}\Big\{e^{i(\varrho R_1-\nu_B\pi/2-\pi/4)}\int_0^\infty t^s\varphi(t)\{1+a(\varrho(R_1+t))\}e^{i\varrho t}\,dt\Big\}.
\end{multline*}
By Erd\'elyi's lemma \citep[\S2.8]{Erdelyi1956}, $\int_0^\infty t^s\varphi(t)e^{i\varrho t}dt=\Gamma(s+1)e^{i\pi(s+1)/2}\varphi(0)\varrho^{-s-1}+O(\varrho^{-s-2})$.
The lemma is linear in the amplitude, and its remainder is bounded by finitely many sup-norms of derivatives of the amplitude
on its support. It therefore applies, uniformly in $\varrho$, to the amplitude $\varphi(t)a(\varrho(R_1+t))$: for $\varrho\ge1/R_1$ its $t$-derivatives
of order $n$ are $\varrho^na^{(n)}(\varrho(R_1+t))\varphi(t)+\dots=O(\varrho^{-1})$, uniformly in $t$. That term is therefore $O(\varrho^{-s-2})$. Collecting the powers, $-\nu_B-\tfrac12-s-1=-(2\beta+\gamma)$, so
\[
\hat\Xi(\omega)=c_\Xi\,\varrho^{-2\beta-\gamma}\cos(R_1\varrho+\vartheta_0)+O(\varrho^{-2\beta-\gamma-1}),\qquad\varrho\to\infty,
\]
with $c_\Xi=(2\pi)^{d/2}(2/\pi)^{1/2}\Gamma(s+1)R_1^{(d-1)/2}>0$ and $\vartheta_0=\pi s/2-\nu_B\pi/2+\pi/4$. Since $\Xi\in L^1$, $\hat\Xi$ is also bounded,
so $|\hat\Xi(\omega)|\le C(1+|\omega|)^{-2\beta-\gamma}$ for all $\omega$.

\emph{(1).} Since $\Xi$ is radial and real, $\hat\Xi$ is real and even. By Assumption~\ref{ass:A},
$|\varepsilon(2\pi)^{-d}\hat\Xi|\le C\varepsilon f$, so for $\varepsilon\le1/(2C)$ the function $f'$ satisfies $\tfrac12f\le f'\le\tfrac32f$. It is therefore
nonnegative, even, integrable and elliptic, and by Bochner's theorem $x\mapsto\int e^{i\omega\cdot x}f'(\omega)\,d\omega$ is a covariance
function. Since $\Xi$ is continuous and integrable and $\hat\Xi$ is integrable (because $2\beta>d$), Fourier inversion holds pointwise, and this
covariance function equals $K+\varepsilon\Xi$ everywhere.

\emph{(2).} Here $r=f'/f-1=\varepsilon(2\pi)^{-d}\hat\Xi/f$. On the set $\mathcal E=\{\varrho\ge\varrho_0:|\cos(R_1\varrho+\vartheta_0)|\ge\tfrac12\}$, with
$\varrho_0$ large, the main term dominates the error, and $f\le C\varrho^{-2\beta}$ gives $|r|\ge c\varepsilon\varrho^{-\gamma}$. The radial
section of $\mathcal E$ contains a fixed proportion of every interval of length $2\pi/R_1$, so
$\int r^2\ge c\varepsilon^2\int_{\mathcal E}\varrho^{-2\gamma}d\omega\ge c'\varepsilon^2\int_{\varrho_0}^\infty\varrho^{d-1-2\gamma}d\varrho=\infty$, since $d-1-2\gamma\ge-1$.

\emph{(3).} Both laws are centered and Gaussian, and their covariances on $D\times D$ are $K(t-u)$ and $K(t-u)+\varepsilon\Xi(t-u)$. Since
$|t-u|\le\operatorname{diam}D<R_1$, $\Xi(t-u)=0$.
\end{proof}

Suppose in addition that $f$ satisfies Assumption~\ref{ass:B} and that $D$ has nonempty interior. In this example $f'-f$ has size $|\omega|^{-2\beta-\gamma}$ with $\gamma\le d/2$ but is not a jet term, so $f'$ does not satisfy
Assumption~\ref{ass:B} with the jet of $f$: the perturbation would have to sit in the remainder, and it violates the size bound (B1). Nor can $f'$ satisfy Assumption~\ref{ass:B} with the exponents of $f$ and any other jet: with equal jets, (B1) for both densities would give $\int r^2<\infty$, contradicting item~(2), and different jets would make the laws singular by Theorem~\ref{thm:dichotomy}, contradicting item~(3). The
proof of Theorem~\ref{thm:dichotomy} therefore does not apply: here $\int r^2=\infty$ although the laws coincide, so the size criterion is not
necessary without jet structure. Item~(3) says more than equality of
the localized variances: since $\Xi$ vanishes on $D-D$, $Q_{f'}(\psi)=Q_f(\psi)$ for every
$\psi\in L^2(D^\circ)$, so $\mathcal C'=\mathcal C$ and $\mathcal T=I$. Compactly supported families such as the generalized Wendland class have oscillating
spectral terms of this kind, produced by the boundary of the support of the covariance. We expect the theory to apply to them with
Assumption~\ref{ass:B} imposed on $\zeta K$, where $\zeta$ is a cutoff near the origin, but we do not prove this here.

\section{Unknown smoothness: proof of Theorem~\ref{thm:unknownbeta}}\label{app:unknownbeta}

Assumption~\ref{ass:D} is stated in Section~\ref{sec:unknownbeta}.
For the Mat\'ern basis $b=(\alpha_b^2+|\omega|^2)^{-\beta}$ with $\alpha_b>0$ we have $\partial^r_\beta b=\{-\log(\alpha_b^2+|\omega|^2)\}^r\,b$, which is
bounded because $\alpha_b>0$. With $\varkappa(\omega)=\log(1+\alpha_b^2|\omega|^{-2})$ we have $\log(\alpha_b^2+|\omega|^2)=2\log|\omega|+\varkappa$, so
$\partial_\beta b=-2\log|\omega|\,b+e_{0,1}$ with $e_{0,1}=-\varkappa\,b$. For $|\omega|\ge1$, $\varkappa$ is a symbol of order $-2$, $|\partial^a\varkappa|\le C|\omega|^{-2-|a|}$,
and $b$ is a symbol of order $-2\beta$, so $|\partial^ae_{0,1}|\le C|\omega|^{-2\beta-2-|a|}$; the bounds on $\partial^a_\omega\partial^r_\beta b$ follow from
$\partial^r_\beta b=\{-\log(\alpha_b^2+|\omega|^2)\}^rb$ and Leibniz' rule, uniformly for $\beta$ and $\alpha_b$ in compact sets. The same computation applies
to $b_j=(\alpha_b^2+|\omega|^2)^{-\beta-j}$, with $\gamma_j=2j$. So Assumption~\ref{ass:D} holds with $\ell_j=0$. For geometric anisotropy with known shape and the basis
$b_j=(\alpha_b^2+\omega^\top\Omega\omega)^{-\beta-j}$ of Corollary~\ref{cor:families}(3), write $\log(\alpha_b^2+\omega^\top\Omega\omega)=2\log|\omega|+
\log(y^\top\Omega y)+\log\{1+\alpha_b^2/(\omega^\top\Omega\omega)\}$ with $y=\omega/|\omega|$; the same computation gives Assumption~\ref{ass:D} with
$\ell_j(y)=-\log(y^\top\Omega y)$, which is even and smooth on the sphere.

\begin{lemma}[Pilot estimator]\label{lem:pilot}
Let $\mathcal R_N=\{k\in\Kp:N/2<|k|\le N\}$ and let $\tilde\beta=-\tfrac12\hat s$, where $\hat s$ is the ordinary least-squares slope of
$\log|X_k|^2$ on $\log|k|$ over $\mathcal R_N$. Under Assumptions~\ref{ass:A}--\ref{ass:B} in the isotropic case,
\[
\tilde\beta-\beta=O_P(N^{-d/2})+O(N^{-\min(\gamma_1,2)}),
\]
where $\gamma_1$ is to be read as $\gamma_{J+1}$ if $J=0$.
\end{lemma}
\begin{proof}
Write $\log|X_k|^2=\log v_k+\log E_k$ with $E_k=|X_k|^2/v_k$.

\emph{Mean.} The real and imaginary parts $(U_k,V_k)$ of $X_k$ form a Gaussian vector with covariance $\frac{v_k}2(I+\mathcal E_k)$, where
$\|\mathcal E_k\|\le C|\Pi_{kk}|/v_k=O(|k|^{-M})$ by Lemma~\ref{lem:loc}. Write $\xi=S^{1/2}z$ with $z$ standard Gaussian in $\R^2$. Then $\E\log|\xi|^2=\E\log(z^\top Sz)$, and its derivative in $S$ is
$\E\{zz^\top/z^\top Sz\}$, which is bounded for $S$ near $\frac12I$; so $S\mapsto\E\log|\xi|^2$ is Lipschitz there. At $S=\frac12 I$, $|\xi|^2$ is
standard exponential and $\E\log|\xi|^2=-\gamma_{\mathrm E}$, Euler's constant. Hence $\E\log E_k=-\gamma_{\mathrm E}+O(|k|^{-M})$.

\emph{Deterministic part.} Apply Lemma~\ref{lem:smooth} to the cut-off jet terms of $f$ and bound the remainder by (B1), as in
Section~\ref{sec:identifiability}. This gives
$\log v_k=\mathrm{const}-2\beta\log|k|+\log\{1+\sum_{j\ge1}(c_j/c_0)|k|^{-\gamma_j}+O(|k|^{-\gamma_{J+1}})\}+O(|k|^{-2})$. The last term is the smoothing
error of Lemma~\ref{lem:smooth}, and it is present even when $f$ is an exact power law. So the deviation of $\log v_k$ from
$\mathrm{const}-2\beta\log|k|$ is $\epsilon_k=O(|k|^{-\min(\gamma_1,2)})$. The least-squares slope is $\sum_kw_ky_k$ with
$w_k=(\log|k|-\overline{\log|k|})/\sum_{\mathcal R_N}(\log|k|-\overline{\log|k|})^2$, so $\sum_kw_k=0$, $\sum_kw_k\log|k|=1$, and $\sum_k|w_k|=O(1)$ because the
centered regressor is of order $1$ on $\mathcal R_N$. Hence $\epsilon_k$ changes the slope by $O(N^{-\min(\gamma_1,2)})$, and the constant
$-\gamma_{\mathrm E}$ does not change it at all. This bound is generically sharp for this pilot.

\emph{Stochastic part.} The slope error is $\sum_{k\in \mathcal R_N}w_k(\log E_k-\E\log E_k)$, and $\sum_kw_k^2\asymp N^{-d}$. Whiten each pair exactly:
$\xi_k=\{\frac{v_k}2(I+\mathcal E_k)\}^{-1/2}(U_k,V_k)^\top$ is standard Gaussian in $\R^2$, and $\log E_k=G_k(\xi_k)$ with
$G_k(x)=\log\{x^\top(I+\mathcal E_k)x/2\}$. Each $G_k$ is even, so its Hermite coefficients of order $1$ vanish, its Hermite rank is at least $2$, and
$\sup_k\E G_k(\xi_k)^2<\infty$. The cross-covariance matrix of $\xi_k$ and $\xi_\ell$ is $(I+\mathcal E_k)^{-1/2}S_{k\ell}(I+\mathcal E_\ell)^{-1/2}$, where
$S_{k\ell}$ is the cross-correlation matrix of the standardized pairs. The entries of $S_{k\ell}$ are, up to sign, the real and imaginary
parts of $r_{k\ell}\pm p_{k\ell}$ ($E[U_kU_\ell]=\frac12\mathrm{Re}(\Sigma_{k\ell}+\Pi_{k\ell})$, $E[U_kV_\ell]=\frac12\mathrm{Im}(\Pi_{k\ell}-\Sigma_{k\ell})$, and so on). So
Arcones' quantity $\psi_{k\ell}$, the maximum absolute row or column sum of the cross-covariance matrix, satisfies
$\psi_{k\ell}\le(\sqrt2+C_M|k|^{-M})(|r_{k\ell}|+|p_{k\ell}|)$. Arcones' inequality \citep[Lemma~1, (2.6)]{Arcones1994} concerns two Gaussian
vectors with identity within-vector covariances, a function of Hermite rank $\tau$, and $\psi\le1$. It is stated for one function $f$
applied to both vectors, with bound $\psi^\tau\E f^2$, but its proof bounds the products of Hermite coefficients by
$|c^f_{\mathbf l}c^g_{\mathbf m}|\le\frac12\{(c^f_{\mathbf l})^2+(c^g_{\mathbf m})^2\}$ and so gives $\frac12\psi^\tau(\E f^2+\E g^2)$ for two centered functions $f,g$ of
rank at least $\tau$. Applied to $f/\|f\|$ and $g/\|g\|$ this yields $\psi^\tau\|f\|\,\|g\|$, with $\|\cdot\|$ the $L^2$ norm. With $\tau=2$ it gives
$|\Cov(G_k(\xi_k),G_\ell(\xi_\ell))|\le\psi_{k\ell}^2(\E G_k^2\,\E G_\ell^2)^{1/2}\le C\psi_{k\ell}^2$ when $\psi_{k\ell}\le1$. When $\psi_{k\ell}>1$, Cauchy--Schwarz gives
$|\Cov|\le C\le C\psi_{k\ell}^2$. In both cases
$|\Cov(\log E_k,\log E_\ell)|\le C(|r_{k\ell}|+|p_{k\ell}|)^2$. Hence, by Lemma~\ref{lem:loc} and the Schur test,
$\Var(\sum_kw_k\log E_k)\le C\sum_kw_k^2=O(N^{-d})$.
\end{proof}

\begin{lemma}[Ratio pilot]\label{lem:ratiopilot}
Let $\mathcal R'_N=\{k\in\Kp:N/4<|k|\le N/2\}$ and $\tilde\beta=-(2\log2)^{-1}(\#\mathcal R'_N)^{-1}\sum_{k\in\mathcal R'_N}\log(|X_{2k}|^2/|X_k|^2)$. Under
Assumptions~\ref{ass:A}--\ref{ass:B}, isotropic or not,
\[
\tilde\beta-\beta=O_P(N^{-d/2})+O(N^{-\min(\gamma_1,2)}),
\]
where $\gamma_1$ is to be read as $\gamma_{J+1}$ if $J=0$.
\end{lemma}
\begin{proof}
For $k\in\mathcal R'_N$, $2k\in\Lambda$ is lexicographically positive and $K_0\le|k|<|2k|\le N$. As in the proof of Lemma~\ref{lem:pilot},
$\E\log|X_k|^2=\log v_k-\gamma_{\mathrm E}+O(|k|^{-M})$, and Lemma~\ref{lem:smooth} applied to the cut-off jet terms, whose coefficients
$c_j(\theta,y)$ are $C^2$ on the sphere, gives $v_k=\|\hat\chi\|^2c_0(\theta,k/|k|)|k|^{-2\beta}\{1+O(|k|^{-\min(\gamma_1,2)})\}$. The frequencies $k$ and $2k$
have the same direction, so the factor $c_0(\theta,k/|k|)$ cancels in $v_{2k}/v_k$, and
$\E\log(|X_{2k}|^2/|X_k|^2)=-2\beta\log2+O(|k|^{-\min(\gamma_1,2)})$. Averaging gives the deterministic part. For the stochastic part, write
$\log|X_{2k}|^2-\log|X_k|^2-\E(\cdot)=\{G_{2k}(\xi_{2k})-\E G_{2k}\}-\{G_k(\xi_k)-\E G_k\}$ with $G_k$ and $\xi_k$ as in the proof of
Lemma~\ref{lem:pilot}. The covariance bound $|\Cov(\log E_k,\log E_\ell)|\le C(|r_{k\ell}|+|p_{k\ell}|)^2$ established there, together with
Lemma~\ref{lem:loc} and the Schur test (the sets $\{k\}$ and $\{2k\}$ are disjoint, so each frequency appears in exactly one term), gives variance $O(\#\mathcal R'_N)$ for the sum, hence
$O(N^{-d})$ for the average.
\end{proof}

\paragraph{The estimator} Let $\tilde\mu$ be the estimator of Section~\ref{sec:estimator} computed at $\tilde\beta$, set
$\tilde\theta=(\tilde\mu,\tilde\beta)$, and let $\hat\theta=\tilde\theta+\mathcal H(\tilde\theta)^{-1}\sum_k\nabla m_k(\tilde\theta)\{Z_k-m_k(\tilde\theta)\}$, with
$m_k(\theta)=\sum_j\mu_jB_j(k;\beta)/B_0(k;\tilde\beta)$, $Z_k=|X_k|^2/B_0(k;\tilde\beta)$ and $\mathcal H=\sum_k\nabla m_k\nabla m_k^\top$.

\begin{proposition}\label{prop:onestep}
Under Assumptions~\ref{ass:A}--\ref{ass:D}, with a basis compatible with $\theta$ and $K_0>0$ fixed, if $\tilde\beta-\beta=o_P(N^{-d/4}(\log N)^{-3/2})$,
then the conclusion of Theorem~\ref{thm:unknownbeta} holds. By Lemmas~\ref{lem:pilot} and~\ref{lem:ratiopilot}, this rate holds for the
log-periodogram pilot (isotropic case) and for the ratio pilot whenever $\min(\gamma_1,2)>d/4$; for the Mat\'ern family ($\gamma_1=2$) this means $d<8$.
\end{proposition}

\begin{proof}
\emph{(a) Exact expansion.} Write $M_j(k;\beta')=B_j(k;\beta')/B_0(k;\tilde\beta)$, so that $m_k(\theta')=\sum_j\mu'_jM_j(k;\beta')$, and let
$\delta\beta=\tilde\beta-\beta$ and $\delta\mu=\tilde\mu-\mu$. Let $\bar Z_k=v_k/B_0(k;\tilde\beta)$ be the centering of $Z_k$ with $\tilde\beta$ held
fixed. Then $\bar Z_k=m_k(\theta)+\varrho_k$ with $\varrho_k=v_{\tilde R}(k)/B_0(k;\tilde\beta)$. Apply Taylor's formula with integral remainder to
$t\mapsto m_k(\tilde\theta+t(\theta-\tilde\theta))$. Since $m_k$ is linear in $\mu$, only the mixed and the $\beta\beta$ second derivatives
appear, and
\begin{gather*}
m_k(\theta)=m_k(\tilde\theta)+\nabla m_k(\tilde\theta)^\top(\theta-\tilde\theta)+q_k,\\
q_k=\int_0^1(1-t)\Big\{2\delta\beta\sum_j\delta\mu_j\,\partial_\beta M_j(k;\beta_t)+\delta\beta^2\sum_j\mu_{t,j}\,\partial^2_\beta M_j(k;\beta_t)\Big\}dt,
\end{gather*}
with $\beta_t=\tilde\beta-t\,\delta\beta$ and $\mu_t=\tilde\mu-t\,\delta\mu$. Substitute $Z_k-m_k(\tilde\theta)=(Z_k-\bar Z_k)+\varrho_k+\nabla m_k(\tilde\theta)^\top(\theta-\tilde\theta)+q_k$
into the definition of $\hat\theta$, and use $\mathcal H(\tilde\theta)=\sum_k\nabla m_k(\tilde\theta)\nabla m_k(\tilde\theta)^\top$. The
linear term cancels $\tilde\theta-\theta$ exactly, so
\begin{equation}\label{eq:onestep}
\hat\theta-\theta=\mathcal H(\tilde\theta)^{-1}\sum_{k\in\KN}\nabla m_k(\tilde\theta)\big\{(Z_k-\bar Z_k)+\varrho_k+q_k\big\}.
\end{equation}
Since $\delta\beta\log N\to0$ in probability, $|k|^{\pm2|\beta'-\tilde\beta|}\le N^{2|\delta\beta|}\to1$ uniformly over $|k|\le N$ and
$\beta'$ between $\beta$ and $\tilde\beta$. With probability tending to one, therefore,
$|\partial_{\mu_j}m_k(\tilde\theta)|=|M_j(k;\tilde\beta)|\le C|k|^{-\gamma_j}$ and
$|\partial_\beta m_k(\tilde\theta)|\le C(1+\log|k|)+C\sum_{j\ge1}|\delta\mu_j||k|^{-\gamma_j}(1+\log|k|)$, the latter by Assumption~\ref{ass:D}. The pilot errors
$\delta\mu_j$, $j\ge1$, need not be small (by (b) they can be as large as $\delta\beta N^{\gamma_j}\log N$), but after normalization the extra term is at most
$C\delta\beta\log^{5/2}N\cdot w(k)$ (the extra half log comes from a boundary coordinate, with the crude bound of (b)), because it is dominated by the $a_j$ part of the weight; all its contributions below are therefore $o_P(1)$
(the largest, in (c), is $O_P(\delta\beta^3N^{d/2}\log^4N)$).

\emph{Centered coordinates.} The raw $\beta$-regressor $\partial_\beta m_k\approx-2\mu_0\log|k|$ is nearly collinear with $a_0$, so the
normalized raw Gram matrix degenerates (the correlation of $1$ and $\log|k|$ tends to $1$), and its inverse is not bounded. We therefore pass to centered coordinates before estimating anything. Let
$\mathsf Q=I+2\tilde\mu_0\log N\,e_\beta e_0^\top$, and define the centered gradient $\nabla^{\mathrm c}m_k=\mathsf Q\nabla m_k$. Its $\beta$-entry is
$\partial_\beta m_k+2\tilde\mu_0\log N\,\partial_{\mu_0}m_k$, and its other entries are unchanged. Put
$\mathcal H^{\mathrm c}=\sum_k\nabla^{\mathrm c}m_k\nabla^{\mathrm c}m_k^\top=\mathsf Q\mathcal H\mathsf Q^\top$. Then \eqref{eq:onestep} becomes
\[
\hat\theta-\theta=\mathsf Q^\top\varphi,\qquad\varphi=\mathcal H^{\mathrm c}(\tilde\theta)^{-1}\sum_{k\in\KN}\nabla^{\mathrm c}m_k(\tilde\theta)\big\{(Z_k-\bar Z_k)+\varrho_k+q_k\big\}.
\]
Since $\mathsf Q^\top=I+2\tilde\mu_0\log N\,e_0e_\beta^\top$, this gives $\hat\beta-\beta=\varphi_\beta$, $\hat\mu_j-\mu_j=\varphi_j$ for $j\ge1$, and
$\hat\mu_0-\mu_0=\varphi_0+2\tilde\mu_0\log N\,\varphi_\beta$. Hence $\varphi_0=\hat\mu^{\mathrm c}_0-\mu_0+2(\hat\mu_0-\tilde\mu_0)(\hat\beta-\beta)\log N$. By (b) and
the rate of $\hat\beta$ proved below, the last term is $O_P((\delta\beta\log N+N^{-d/2}\log N)N^{-d/2}\log N)=o_P(N^{-d/2})$. So it suffices to prove
$D^{\mathrm e\,1/2}_N\varphi\Rightarrow\mathcal N(0,\mu_0^2\kappa_\chi G_{\mathrm e}^{-1})$. With probability tending to one, the centered
$\beta$-regressor satisfies $|\nabla^{\mathrm c}_\beta m_k(\tilde\theta)|\le C\bar\lambda_N(k)$ with $\bar\lambda_N(k)=\mu_0\{2+\|\ell_0\|_\infty\}\{1+|\log(|k|/N)|\}$, up to
$C|\tilde\mu_0-\mu_0|\log N$ and the $j\ge1$ terms $\sum_{j\ge1}|\tilde\mu_j-\mu_j||k|^{-\gamma_j}\log|k|$ treated above. All bounds below are for $\varphi$, normalized by $D^{\mathrm e}_N$, and use these regressor bounds. In (d) we
show that $D^{\mathrm e\,1/2}_N\mathcal H^{\mathrm c}(\tilde\theta)^{-1}D^{\mathrm e\,1/2}_N\to G_{\mathrm e}^{-1}$ in probability.

\emph{(b) Size of the pilot error in $\mu$.} With $\beta$ misspecified by $\delta\beta$, the least-squares fit absorbs the regressor
$\mu_0\delta\beta\{2\log|k|-\ell_0(k/|k|)\}$ (since $B_0(k;\beta)/B_0(k;\tilde\beta)=|k|^{2\delta\beta}e^{-\delta\beta\,\ell_0(k/|k|)}\{1+o(1)\}$); its projection gives $\delta\mu_0=O_P(\delta\beta\log N+N^{-d/2})$ and
$\delta\mu_j=O_P(\delta\beta N^{\gamma_j}\log N+N^{-(d/2-\gamma_j)})$, by the Gram-matrix asymptotics of Lemma~\ref{lem:G} extended by $\log|k|$ (computed in (e)). Here $B_0(k;\beta)/B_0(k;\tilde\beta)=|k|^{2\delta\beta}e^{-\delta\beta\,\ell_0(k/|k|;\bar\beta)}\{1+O(\delta\beta|k|^{-2}\log|k|)\}$, with $\bar\beta$ between $\beta$ and $\tilde\beta$, by Assumption~\ref{ass:D} and the commutator estimate. The terms $\mu_ja_j(k)$, $j\ge1$, carry the same factor up to $O(\delta\beta)$, and the
second-order misfit of the $\mu_0$ term is $O(\delta\beta^2\log^2|k|)$; both are of no larger order than the terms displayed (the latter contributes
$O(\delta\beta^2N^{d/2}\log^2N)=o(1)$ in normalized units). (Throughout, $\log|k|$ in such bounds may be read as $1+\log|k|$, which only matters for the finitely many $|k|<e$.) Since $\tilde\mu$ uses the random $\tilde\beta$,
which is computed from the same data, the stochastic part of these bounds needs uniformity in $\beta'$. This is provided by the expansion of
$S(\beta')$ in (d), applied to the least-squares fluctuation at $\tilde\beta$ (the first two items of (d) do not use (b), so the argument is not circular); to second order it gives $O_P(1)+O_P(\delta\beta\log N)+O_P(\delta\beta^2N^{d/2}\log^2N)$ in
normalized units. (These bounds are crude but sufficient; at a boundary coordinate the
sharp order is $\delta\beta N^{d/2}/\log N$.)

\emph{(c) Quadratic remainders.} By Assumption~\ref{ass:D} and Lemma~\ref{lem:smooth},
$|\partial_{\beta'}M_j(k;\beta')|\le C|k|^{-\gamma_j}(1+\log|k|)$ and $|\partial^2_{\beta'}M_j(k;\beta')|\le C|k|^{-\gamma_j}(1+\log|k|)^2$ uniformly for
$\beta'$ near $\beta$ (the denominator $B_0(k;\tilde\beta)$ is held fixed). In $q_k$ the coefficient $\mu_{t,j}=\tilde\mu_j-t\delta\mu_j$ is bounded by $C+|\delta\mu_j|$. The normalized contribution of the quadratic terms to coordinate $i$ is therefore at most
\begin{align*}
&\frac{C}{\sqrt{D^{\mathrm e}_{N,ii}}}\sum_{k\in\KN}|k|^{-\gamma_i}\Big(|\delta\beta|\sum_j|\delta\mu_j||k|^{-\gamma_j}\log|k|+\delta\beta^2\log^2|k|\\
&\qquad\qquad+\delta\beta^2\sum_j|\delta\mu_j||k|^{-\gamma_j}\log^2|k|\Big)\\
&\qquad=O_P\big(\delta\beta^2N^{d/2}\log^{3}N\big)+O_P\big(\delta\beta^3N^{d/2}\log^4N\big)+o_P(1),
\end{align*}
using (b) and $\sum_{|k|\le N}|k|^{-\gamma_i}\log^r|k|\asymp N^{d-\gamma_i}\log^rN$. The same bound holds for the $\beta$-coordinate of $\varphi$, whose
centered regressor is $O(\bar\lambda_N(k))$ and whose normalization is $N^{d/2}$; there the sum is in fact $O(\delta\beta^2N^{d/2}\log^2N)$. Under the rate assumption this is $o_P(1)$.

\emph{(d) Random regressors.} The regressors $\nabla m_k(\tilde\theta)$ and the weights depend on the data through $\tilde\theta$, and
so does $Z_k=|X_k|^2/B_0(k;\tilde\beta)$. Write $Z_k=Z_k^0\,\psi_k(\tilde\beta)$ with $Z_k^0=|X_k|^2/B_0(k;\beta)$ and the deterministic
factor $\psi_k(\beta')=B_0(k;\beta)/B_0(k;\beta')$. Every fluctuation term then has the form
$S(\beta')=\sum_k\Phi_k(\beta')(Z^0_k-\E Z^0_k)$, with deterministic, $C^2$ coefficients $\Phi_k(\cdot)$ (normalized regressors times
$\psi_k$), evaluated at $\beta'=\tilde\beta$. For the $\beta$-coordinate the regressor already contains $\partial_\beta B_j$, so $\Phi''_k$ involves
$\partial^3_\beta B_j$; this is why Assumption~\ref{ass:D} asks for three $\beta$-derivatives. Fix a deterministic sequence $\varepsilon_N\to0$ with
$P(|\delta\beta|\le\varepsilon_N)\to1$ and $\varepsilon_N=o(N^{-d/4}(\log N)^{-3/2})$; suprema over $\beta'$ below are over $|\beta'-\beta|\le\varepsilon_N$. By Taylor's formula, $S(\tilde\beta)=S(\beta)+\delta\beta\,S'(\beta)+\frac12\delta\beta^2S''(\bar\beta)$.
\begin{itemize}
\item $S'(\beta)$ is a fixed linear statistic, so Step~2 of Section~\ref{sec:proofs} gives $\Var S'(\beta)\le C\sum_k\Phi'_k(\beta)^2=O(\log^2N)$ (for the $\beta$-coordinate this uses the centered regressor $\bar\lambda_N=O(1+|\log(|k|/N)|)$),
and $\delta\beta\,S'(\beta)=o_P(1)$.
\item For the last term use the crude bound $\sup_{|\beta'-\beta|\le\varepsilon_N}|S''(\beta')|\le\sum_k\sup_{\beta'}|\Phi''_k(\beta')|\,|Z^0_k-\E Z^0_k|$,
whose expectation is $O(\sum_k|k|^{-\gamma_i}\log^3|k|/\sqrt{D^{\mathrm e}_{N,ii}})=O(N^{d/2}\log^3N)$ for every coordinate. Hence
$\delta\beta^2S''(\bar\beta)=O_P(\delta\beta^2N^{d/2}\log^3N)=o_P(1)$ under the rate assumption.
\end{itemize}
The $\beta$-regressor $\sum_j\tilde\mu_j\partial_\beta B_j/B_0$ also depends on $\tilde\mu$. Write the corresponding fluctuation as
$\sum_j\tilde\mu_jS_j(\tilde\beta)=\sum_j\mu_jS_j(\tilde\beta)+\sum_j(\tilde\mu_j-\mu_j)S_j(\tilde\beta)$, with each $S_j$ of the form above. The first sum
is handled by the two items above; it remains to bound the second. The centering term $2\tilde\mu_0\log N\,a_0$ is treated as part of $S_0$; its
dependence on $\tilde\mu_0$ contributes $2\delta\mu_0\log N\cdot O_P(1)=O_P(\delta\beta\log^2N)=o_P(1)$. The normalized $S_j(\beta)$ have variance of order $N^{-d}\sum_k|k|^{-2\gamma_j}\log^2|k|$, so they are $O_P(N^{-\gamma_j}\log N)$ for
$\gamma_j<d/2$, and $O_P(N^{-d/2}\log^{3/2}N)$ at a boundary coordinate. The expansion above transfers these orders to $S_j(\tilde\beta)$, since its remainder $\delta\beta^2N^{d/2-\gamma_j}\log^3N$ is $o(N^{-\gamma_j})$ under the rate
assumption. Hence
$(\tilde\mu_j-\mu_j)S_j(\tilde\beta)=O_P(|\delta\mu_j|N^{-\gamma_j}\log^{3/2}N)$, and by (b) this is $O_P(\delta\beta\log^{5/2}N)=o_P(1)$.
The replacement of $\mathcal H^{\mathrm c}(\tilde\theta)$ by $\mathcal H^{\mathrm c}(\theta)$ (with $\mu_0$ in place of $\tilde\mu_0$ in $\mathsf Q$) is deterministic given $\tilde\theta$ and costs, in normalized operator
norm, $O(|\delta\beta|\log N+\sum_j|\delta\mu_j|N^{-\gamma_j}\log N)=O_P(\delta\beta\log^{5/2}N)=o_P(1)$ (the extra half log from a boundary coordinate). The normalized centered Gram matrix $D^{\mathrm e\,-1/2}_N\mathcal H^{\mathrm c}(\theta)D^{\mathrm e\,-1/2}_N$ converges to
$G_{\mathrm e}$ by (e) below, so $D^{\mathrm e\,1/2}_N\mathcal H^{\mathrm c}(\tilde\theta)^{-1}D^{\mathrm e\,1/2}_N\to G_{\mathrm e}^{-1}$ in probability. Finally,
the remainder term $\varrho_k$ in \eqref{eq:onestep} has deterministic size $O(|k|^{-\gamma_{J+1}})$, and its regressors are bounded as in (a).
Its normalized contribution is therefore bounded by the expression of Step~1 of Section~\ref{sec:proofs}, which tends to $0$, together with
the $\beta$-coordinate term treated in (e).

\emph{(e) Limit.} By (a)--(d), $D^{\mathrm e\,1/2}_N\varphi=D^{\mathrm e\,1/2}_N\mathcal H^{\mathrm c}(\theta)^{-1}\sum_k\nabla^{\mathrm c}m_k(\theta)\{(Z^0_k-\E Z^0_k)\psi_k(\beta)+\varrho_k\}+o_P(1)$,
with $\psi_k(\beta)=1$ and $\nabla^{\mathrm c}m_k(\theta)$ evaluated at $\tilde\beta=\beta$ and $\tilde\mu_0=\mu_0$. Then $a_0\equiv1$, and
$\nabla^{\mathrm c}m_k(\theta)=(a_0(k),\dots,a_J(k),\lambda(k)+2\mu_0\log N)$ with $\lambda(k)=\sum_j\mu_j\partial_\beta B_j(k;\beta)/B_0(k;\beta)$. By
Assumption~\ref{ass:D} and the logarithmic version of Lemma~\ref{lem:smooth}, including its commutator estimate applied to
$\partial_\beta b_j=\{-2\log|\omega|+\ell_j\}\,b_j+e_{j,1}$, we have $v_{\partial_\beta b_j}(k)=-2\log|k|\,B_j(k)+v_{\ell_jb_j}(k)+O(|k|^{-2\beta-\gamma_j-2}(1+\log|k|))$
and the corresponding gradient bound $O(|k|^{-2\beta-\gamma_j-1})$. By Lemma~\ref{lem:smooth}, $v_{\ell_0b_0}(k)/B_0(k)=\ell_0(k/|k|)+O(|k|^{-2})$, and
$v_{\ell_jb_j}(k)/B_0(k)=O(|k|^{-\gamma_j})$ for $j\ge1$. Hence $\lambda(k)=-2\log|k|\sum_j\mu_ja_j(k)+\sum_j\mu_jv_{\ell_jb_j}(k)/B_0(k)+O(|k|^{-2}\log|k|)
=-\mu_0\{2\log|k|-\ell_0(k/|k|)\}+O(|k|^{-\delta_*}\log|k|)$ and $|\nabla\lambda(k)|\le C|k|^{-1}$, because
$\nabla(\log|k|\,a_j)=O(|k|^{-1})$ for $j=0$ ($a_0\equiv1$), $O(|k|^{-\gamma_j-1}\log|k|)$ for $j\ge1$, and $\nabla\ell_0(k/|k|)=O(|k|^{-1})$. Hence the last entry is $\lambda_N(k)+O(|k|^{-\delta_*}\log|k|)$, and the regressors are
$(a_0,\dots,a_J,\lambda_N)$ up to the perturbation $O(|k|^{-\delta_*}\log|k|)$ in the last entry, which is handled like the $O(|k|^{-\delta_*})$ part of
(C1). The three steps of Section~\ref{sec:proofs} then go through with the extended weights
$w_{\mathrm e}(k)^2=w(k)^2+\bar\lambda_N(k)^2/D^{\mathrm e}_{N,\beta\beta}$, where $\bar\lambda_N(k)=\mu_0\{2+\|\ell_0\|_\infty\}\{1+|\log(|k|/N)|\}$.
\begin{itemize}
\item \emph{Weights.} $|\lambda_N|\le\bar\lambda_N$ and $|\nabla\lambda_N(k)|\le C|k|^{-1}\le C'|k|^{-1}\bar\lambda_N(k)$, so \eqref{eq:uw} holds with $w_{\mathrm e}$ in place of $w$.
\item \emph{Gram matrix.} Write $\langle\cdot,\cdot\rangle$ for the inner product of $L^2(S^{d-1}\times(0,1),d\sigma(y)\varrho^{d-1}d\varrho)$,
$\phi_i(y,\varrho)=\tilde e_i(y)\varrho^{-\gamma_i}$ and $\phi_\beta(y,\varrho)=-\{2\log\varrho-\ell_0(y)\}$. By the proof of Lemma~\ref{lem:G} (polar
coordinates, Lemma~\ref{lem:lattice} with logarithmic factors) and the substitution $|k|=N\varrho$,
$\sum_ka_i(k)\lambda_N(k)=\mu_0\tfrac12(L/2\pi)^dN^{d-\gamma_i}\{\langle\phi_i,\phi_\beta\rangle+o(1)\}$ for $\gamma_i<d/2$, and
$\sum_k\lambda_N(k)^2=\mu_0^2\tfrac12(L/2\pi)^dN^d\{\|\phi_\beta\|^2+o(1)\}$; also $D_{N,ii}=\frac12(L/2\pi)^dN^{d-2\gamma_i}\{\|\phi_i\|^2+o(1)\}$. Normalizing gives
$G_{\mathrm e}$. In the isotropic case with $\ell_0=0$, $\int_0^1\varrho^{d-1-\gamma}\log\varrho\,d\varrho=-(d-\gamma)^{-2}$ and $\int_0^1\varrho^{d-1}\log^2\varrho\,d\varrho=2/d^3$
give the explicit entries. $G_{\mathrm e}$ is positive definite: if $\sum_ic_i\phi_i+c_\beta\phi_\beta=0$, then for almost every $y$ the function
$\varrho\mapsto\sum_ic_i\tilde e_i(y)\varrho^{-\gamma_i}-c_\beta\{2\log\varrho-\ell_0(y)\}$ vanishes on $(0,1)$; since $\log\varrho$ and the powers
$\varrho^{-\gamma_i}$ (with $\gamma_0=0$) are linearly independent, $c_\beta=0$, and then $c_i=0$ by Lemma~\ref{lem:G}. For a boundary
coordinate, $\sum_k|k|^{-d/2}|\lambda_N(k)|=O(N^{d/2})=o((N^d\log N)^{1/2})$, so $(G_{\mathrm e})_{J\beta}=0$.
\item \emph{No concentration.} We have $\sum_k\bar\lambda_N^2/D^{\mathrm e}_{N,\beta\beta}=O(1)$. The mass of $\{|k|\le R\}$ is $O(R^d\log^2N/N^d)\to0$. The
boundary layers have mass $O(r\log^2N/N)\to0$. Finally $\max_k\bar\lambda_N(k)^2/D^{\mathrm e}_{N,\beta\beta}=O(\log^2N/N^d)\to0$. So
Lemma~\ref{lem:noconc} holds for $w_{\mathrm e}$.
\item \emph{Bias.} The $\beta$-coordinate contributes at most
\[
N^{-d/2}\sum_k\bar\lambda_N(k)|k|^{-\gamma_{J+1}}=O(N^{d/2-\gamma_{J+1}}\log N+N^{-d/2}\log^2N)\to0,
\]
and the other coordinates are as in Step~1.
\end{itemize}
Steps~2 and~3 use only \eqref{eq:uw}, Lemmas~\ref{lem:loc}, \ref{lem:locstat} and~\ref{lem:noconc}, and the limit of the normalized Gram
matrix. They give
$D^{\mathrm e\,1/2}_N(\hat\mu_0^{\mathrm c}-\mu_0,\hat\mu_1-\mu_1,\dots,\hat\beta-\beta)\Rightarrow\mathcal N(0,\mu_0^2\kappa_\chi G_{\mathrm e}^{-1})$.
This proves the theorem. \hfill$\square$
\end{proof}

\begin{remark}
When $\min(\gamma_1,2)\le d/4$, the log-periodogram and ratio pilots are too biased. A pilot that accounts for the jet, for example the profile
Whittle estimator over a fixed grid in $\beta$ as used in Section~\ref{sec:numerics}, is natural, but we do not prove its rate here.
\end{remark}

\section{Grid data: proof of Theorem~\ref{thm:grid}}\label{app:grid}

Throughout, $c\in(0,1)$ is fixed, $N=N_h=c\pi/h$ (the uniform bounds below hold for any $N_h\le c\pi/h$), $h\le(2-c')\pi$, $c'=(1+c)/2$, and $U_h=\{\omega:|\omega|\le c'\pi/h\}$. Constants depend
on $c$ but not on $h$, $k$ or $\ell$.

\paragraph{Representation} Since $\chi$ is a Schwartz function, Poisson summation gives
\[
h^d\sum_{t\in h\Z^d}\chi(t)e^{-i\xi\cdot t}=\hat\chi_h(\xi):=\sum_{p\in\Z^d}\hat\chi(\xi+2\pi p/h),
\]
so $X_k^h=\int\hat\chi_h(k-\omega)\,W(d\omega)$. Because $\hat\chi_h$ is $2\pi/h$-periodic in each coordinate, for any period
cell $Q$,
\[
\Sigma^h_{k\ell}=\int_Qf_h(\omega)\hat\chi_h(k-\omega)\overline{\hat\chi_h(\ell-\omega)}\,d\omega,\qquad
f_h(\omega)=\sum_{p\in\Z^d}f(\omega+2\pi p/h),
\]
Since $Y$ is real, $\overline{W(d\omega)}=W(-d\omega)$, and the same periodization gives
\begin{gather*}
\Pi^h_{k\ell}=\int_Qf_h(\omega)\hat\chi_h(k-\omega)\hat\chi_h(\ell+\omega)\,d\omega,\qquad v^h_k=\Sigma^h_{kk},\\
B^h_j(k)=\int_Qb_{j,h}(\omega)|\hat\chi_h(k-\omega)|^2\,d\omega,
\end{gather*}
with $b_{j,h}=\sum_pb_j(\cdot+2\pi p/h)$. The reflection $k-\omega$ versus $\omega-k$ relative to Section~\ref{sec:proofs} is immaterial.

\begin{lemma}[Discrete taper]\label{lem:disctaper}
For $|\xi|_\infty\le\pi/h$ and every $M$, $|\hat\chi_h(\xi)-\hat\chi(\xi)|\le C_Mh^M$. For all $\xi$,
$|\hat\chi_h(\xi)|\le C_M\{1+\mathrm{dist}_h(\xi,0)\}^{-M}$, where $\mathrm{dist}_h$ is the distance modulo $(2\pi/h)\Z^d$.
\end{lemma}
\begin{proof}
For $p\ne0$ and $|\xi|_\infty\le\pi/h$, $|\xi+2\pi p/h|\ge|\xi+2\pi p/h|_\infty\ge(2|p|_\infty-1)\pi/h\ge|p|_\infty\pi/h$. Hence
$\sum_{p\ne0}|\hat\chi(\xi+2\pi p/h)|\le C_M\sum_{p\ne0}(|p|_\infty\pi/h)^{-M-d-1}\le C'_Mh^{M+d+1}$. For the second claim, let $\xi'$ be the
representative of $\xi$ in the cell $[-\pi/h,\pi/h]^d$. Then $\mathrm{dist}_h(\xi,0)=|\xi'|$, because the Voronoi cell of $(2\pi/h)\Z^d$ is that cube. The
first claim gives $|\hat\chi_h(\xi)|\le C_M(1+|\xi'|)^{-M}+C_Mh^M$, and $h^M\le C(1+|\xi'|)^{-M}$ because $|\xi'|\le\sqrt d\pi/h$.
\end{proof}

\begin{lemma}[Aliased symbols]\label{lem:alias}
Let $g$ satisfy $|g(\omega)|\le C(1+|\omega|)^{-s}$ with $s>d$, and $|\partial^ag(\omega)|\le C|\omega|^{-s-|a|}$ for $|\omega|\ge1$,
$|a|\le2$. Then $g_h=\sum_pg(\cdot+2\pi p/h)$ satisfies, uniformly in $h$, $g_h=g+\tilde g_h$ on $U_h$ with
\[
|\tilde g_h(\omega)|\le Ch^{s},\qquad|\partial^a\tilde g_h(\omega)|\le Ch^{s+|a|}\quad(\omega\in U_h,\ |a|\le2).
\]
In particular, for $1\le|\omega|$ and $\omega\in U_h$, $|\partial^ag_h(\omega)|\le C|\omega|^{-s-|a|}$, and if $g\asymp(1+|\omega|)^{-s}$ (so $g\ge0$ and $\tilde g_h\ge0$) then
$g_h\asymp(1+|\omega|)^{-s}$ on $U_h$.
\end{lemma}
\begin{proof}
For $\omega\in U_h$, $p\ne0$ and $h\le(2-c')\pi$, $|\omega+2\pi p/h|\ge2\pi|p|/h-c'\pi/h\ge(2-c')\pi|p|/h\ge1$. Summing the bounds on $g$ and its
derivatives over $p\ne0$ gives $Ch^{s+|a|}\sum_{p\ne0}|p|^{-s-|a|}$, which is finite since $s>d$. Finally
$h^{s+|a|}\le\pi^{s+|a|}|\omega|^{-s-|a|}$ on $U_h$, and $h^s\le C(1+|\omega|)^{-s}$ on $U_h$.
\end{proof}

Lemma~\ref{lem:alias} applies to $f$ with $s=2\beta$, to each $b_j$ with $s=2\beta+\gamma_j$ (signed version, valid since $|b_j|\le C(1+|\omega|)^{-2\beta-\gamma_j}$
by Assumption~\ref{ass:C}; for the cut-off homogeneous terms $p_i(\omega)=e_i(\omega/|\omega|)|\omega|^{-2\beta-\gamma_i}$ the aliased part on $U_h$ is exactly
$h^{2\beta+\gamma_i}\Psi_{i}(h\omega)$, by homogeneity of degree $-2\beta-\gamma_i$), to the remainder $\tilde R_\theta$ with $s=2\beta+\gamma_{J+1}$,
and to the differences $b_j-\sum_iT_{ji}p_i$ (after a smooth cutoff at the origin). Since the $e_i$ are even and in $C^2(S^{d-1})$, each
$\Psi_i$ is even and $C^2$ on $\{|u|\le c'\pi\}$.

\paragraph{Uniform versions of Lemmas~\ref{lem:loc}--\ref{lem:locstat}.} Fix $k$ with $K_0\le|k|\le c\pi/h$, take the period cell
$Q_k=k+[-\pi/h,\pi/h]^d$, and let $Q_k'=\{\omega:|\omega-k|\le(1-c)\pi/(2h)\}\subset U_h$.
\begin{enumerate}
\item On $Q_k$, $\hat\chi_h(k-\omega)=\hat\chi(k-\omega)+O(h^M)$ by Lemma~\ref{lem:disctaper}.
\item On $Q_k\setminus Q_k'$, $|\hat\chi(k-\omega)|\le C_Mh^M$. Also $f_h\le C$ uniformly in $h$, by summing the bound $f(\omega+2\pi p/h)\le C(1+|\omega+2\pi p/h|)^{-2\beta}$
over $p$. And $v_k^h\ge c|k|^{-2\beta}\ge c\,h^{2\beta}$: by $f_h\ge f$, item~1 and Lemma~\ref{lem:peetre},
$v_k^h\ge cf(k)\int_{|\eta|\le1}(1+|\eta|)^{-2\beta}|\hat\chi(\eta)|^2d\eta-O(h^M)$, and the integral is positive because $\hat\chi\not\equiv0$ on any open set. Hence the
contribution of $Q_k\setminus Q_k'$ to every quantity normalized by $v_k^h$ (or by $\sqrt{v_k^hv_\ell^h}$) is $O(h^{M})$. This is $O(|k|^{-M})$ because $|k|\le c\pi/h$,
and also $O((1+|k\pm\ell|)^{-M})$ because $|k\pm\ell|\le2c\pi/h$.
\item On $Q_k'$, $f_h$ has the two-sided bound and the symbol bounds of Lemma~\ref{lem:alias}. These, together with item~2, are the only properties of $f$ used in
the proofs of Lemmas~\ref{lem:loc}, \ref{lem:smooth} and~\ref{lem:locstat}, provided those proofs split at radius
$r_h=\min\{|k|/2,(1-c)\pi/(2h)\}$ instead of $|k|/2$. The Taylor and mean-value steps are applied on $\{|\eta|\le r_h\}$, where the segment
$[k,k+\eta]$ lies in $Q_k'\subset U_h$ and $f_h$ has the symbol bounds. The region $\{|\eta|>r_h\}$ is treated as a tail: since
$r_h\ge c_*|k|$ with $c_*=\min\{\frac12,\frac{1-c}{2c}\}$ for $|k|\le c\pi/h$, its contribution is $O(|k|^{-M})$ by the decay of $\hat\chi$ and item~2. (Without this change, the
segment would leave $U_h$ when $c>1/2$ and $|k|$ is close to $c\pi/h$, because $f_h$ is periodic and is not a symbol near $2\pi q/h$, $q\ne0$.)
The tail bound uses the decay $|\hat\chi_h(\xi)|\le C_M(1+\mathrm{dist}_h(\xi,0))^{-M}$ of Lemma~\ref{lem:disctaper}. Peetre's inequality
(Lemma~\ref{lem:peetre}) holds for $f_h$ between any two points of $U_h$, since $f_h$ has two-sided bounds on all of $U_h\supset Q_k'$. In
the proof of Lemma~\ref{lem:loc}(b) the factors $(1+|\omega\mp\ell|)^{\beta}$ from Peetre are controlled by the decay of $\hat\chi_h(\ell\mp\omega)$,
which is in $\mathrm{dist}_h$. For $\omega\in Q_k'$ and $|\ell|\le c\pi/h$ we have $|\ell\mp\omega|\le(2c+\frac{1-c}2)\pi/h<2\pi/h$, so
$\mathrm{dist}_h(\ell\mp\omega,0)\ge c'''|\ell\mp\omega|$ with $c'''=\min\{1,(3-3c)/(1+3c)\}$, and the convolution bound of Lemma~\ref{lem:loc} applies. In
Lemma~\ref{lem:locstat}, $\int_Q\hat\chi_h(\eta)\overline{\hat\chi_h(\eta-m)}\,d\eta=\|\hat\chi\|^2\rho_\chi(m)+O(h^{M})$ for $|m|\le|k|/4$ by items~1--2 (the case used
there; larger $m$ are covered by Lemma~\ref{lem:loc}).
\item (Lemma~\ref{lem:disctaper} holds termwise for $\nabla\hat\chi_h$ as well.) For $\ell$ with $|\ell|\le c\pi/h$, $|k-\ell|\le2c\pi/h$, so
$\mathrm{dist}_h(k-\ell,0)\ge\min\{|k-\ell|,2\pi/h-|k-\ell|\}\ge c''|k-\ell|$ with $c''=\min\{1,(1-c)/c\}$. Hence the localization
bounds of Lemma~\ref{lem:loc} hold with $|k-\ell|$ and $|k+\ell|$ replaced by $c''|k-\ell|$ and $c''|k+\ell|$.
\end{enumerate}
For the finitely many $k$ with $K_0\le|k|<4$, $B^h_j$ is bounded and $B^h_0\ge c$ uniformly in $h$, since $\hat\chi_h\to\hat\chi$ uniformly on compact sets
and the $b_{j,h}$ are uniformly bounded. Therefore Lemmas~\ref{lem:loc}, \ref{lem:smooth} and~\ref{lem:locstat} hold for the gridded coefficients uniformly over
$K_0\le|k|,|\ell|\le c\pi/h$, with $f_h$, $b_{j,h}$ and $\tilde R_{\theta,h}$ in place of $f$, $b_j$ and $\tilde R_\theta$.

\paragraph{Regressors and remainder} By Lemma~\ref{lem:alias} and the smoothing lemma, uniformly in $K_0\le|k|\le c\pi/h$,
\begin{multline*}
B_j^h(k)=\|\hat\chi\|^2\sum_{i\ge j}T_{ji}\big\{e_i(k/|k|)|k|^{-2\beta-\gamma_i}+h^{2\beta+\gamma_i}\Psi_{i}(hk)\big\}\\
+O(|k|^{-2\beta-\gamma_j-2})+O(|k|^{-2\beta-\gamma_{J+1}}),
\end{multline*}
with $\Psi_i$ as in Section~\ref{sec:grid}. Writing $u=hk$,
$e_i(k/|k|)|k|^{-2\beta-\gamma_i}+h^{2\beta+\gamma_i}\Psi_i(u)=|k|^{-2\beta-\gamma_i}\{e_i(u/|u|)+|u|^{2\beta+\gamma_i}\Psi_i(u)\}$. The brackets
are bounded on $0<|u|\le c\pi$, and for $i=0$ bounded below, since $e_0>0$ and $\Psi_0>0$. The terms with $i>j$ are of relative order
$|k|^{-(\gamma_i-\gamma_j)}$. Hence
\[
a^h_j(k)=|k|^{-\gamma_j}g_j(hk)+O(|k|^{-\gamma_j-\delta_*}),\qquad|\nabla_ka_j^h(k)|\le C|k|^{-\gamma_j-1}\qquad(|k|\ge4),
\]
and $a^h_j(k)=O(1)$ for $K_0\le|k|<4$, which suffices because $D_N\to\infty$.
For the gradient bound, apply the gradient part of Lemma~\ref{lem:smooth} to $b_{j,h}$, with the split at $r_h$: on $\{|\eta|\le r_h\}$ the symbol
bounds of Lemma~\ref{lem:alias} hold, and the boundary terms at $|\eta|=r_h$ and the tail are $O(|k|^{-M})$. This gives
$|\nabla B^h_j(\omega)|\le C|\omega|^{-2\beta-\gamma_j-1}$ at every point of the ball $\{K_0/2\le|\omega|\le c\pi/h\}$, not only at lattice points, and the quotient rule with
$B^h_0\asymp|\omega|^{-2\beta}$ gives the bound for $a^h_j$. (The model term $|k|^{-\gamma_j}g_j(hk)$ has the same gradient bound, because
$h|\nabla g_j(hk)|\,|k|^{-\gamma_j}\le C|k|^{-\gamma_j-1}$, since $|\nabla g_j(u)|\le C|u|^{-1}$.) Here $\delta_*$ is as in (C1). The remainder satisfies
$\varrho^h_k=v^h_{\tilde R}(k)/B^h_0(k)=O(|k|^{-\gamma_{J+1}})$, by Lemma~\ref{lem:alias} with $s=2\beta+\gamma_{J+1}$, together with Lemma~\ref{lem:peetre} on $Q_k'$
and item~2 off $Q_k'$ ($\tilde R_{\theta,h}$ is bounded). This is (C3). Finally, (C2)
holds because $f_h=\sum_j\mu_jb_{j,h}+\tilde R_{\theta,h}$ exactly: $v^h_k/B^h_0(k)=\mu_0+\sum_{j\ge1}\mu_ja^h_j(k)+\varrho^h_k=\mu_0\{1+O(|k|^{-\min(\gamma_1,\gamma_{J+1})})\}$ (read $\gamma_{J+1}$ if $J=0$),
since $a^h_0\equiv1$, $a^h_j=O(|k|^{-\gamma_j})$ and $\mu_0=c_0>0$.

\paragraph{Riemann sums} Fix $i,j$ with $s=\gamma_i+\gamma_j<d$ and put $F_h(\omega)=|\omega|^{-s}g_i(h\omega)g_j(h\omega)$. The functions $g_j$
are bounded and $C^1$ on $\{0<|u|\le c'\pi\}$ with $|\nabla g_j(u)|\le C|u|^{-1}$ (the direction functions are homogeneous of degree $0$
and $C^2$ on the sphere, and the alias terms are $C^2$), so $\varphi_h=g_i(h\cdot)g_j(h\cdot)$ satisfies $|\varphi_h|\le A$ and
$|\nabla\varphi_h(\omega)|\le Ah(h|\omega|)^{-1}=A|\omega|^{-1}$ on $\{0<|\omega|\le c'\pi/h\}$, uniformly in $h$. This set contains every cell met in
Lemma~\ref{lem:lattice} when $N=c\pi/h$ and $h$ is small. Hence
\begin{align*}
\sum_{k\in\KN}F_h(k)&=\Big(\frac L{2\pi}\Big)^d\int_{\Omega_N}F_h\,d\omega+O(e_{d-1-s}(1/h))\\
&=\Big(\frac L{2\pi h}\Big)^dh^{s}\Big\{\tfrac12\int_{|u|\le c\pi}|u|^{-s}g_ig_j\,du+o(1)\Big\}.
\end{align*}
Here we substituted $u=h\omega$; the excluded ball $|u|<hK_0$ contributes $O(h^{d-s})$; the integrand is even, since the $e_i$ are even and $\Psi_i(-u)=\Psi_i(u)$,
so the half ball gives half the integral over the full ball; and $e_{d-1-s}(1/h)=o(h^{s-d})$. The error $O(|k|^{-\gamma_j-\delta_*})$ in $a^h_j$
changes the sum by $O(\sum_{k\in\KN}|k|^{-s-\delta_*})$, which is of smaller order. After normalization this gives $\tilde H_N\to G_c$ on the block
$\{\gamma<d/2\}$, together with $D_{N,jj}\asymp h^{2\gamma_j-d}$.

For the boundary coordinate, $g_J(u)-\tilde e_J(u/|u|)=O(|u|^{2\beta})$, by the formula for $g_j$ in Section~\ref{sec:grid} and $e_0\ge c>0$.
Hence $\sum_{k\in\KN}|k|^{-d}|g_J(hk)^2-\tilde e_J(k/|k|)^2|\le Ch^{2\beta}\sum_{|k|\le N}|k|^{2\beta-d}=O(1)$. The proof of Lemma~\ref{lem:G}
with $s=d$ and $\varphi=\tilde e_J^2$ gives $\sum_{k\in\KN}|k|^{-d}\tilde e_J(k/|k|)^2=\tfrac12(L/2\pi)^d\|\tilde e_J\|^2\log(N/K_0)+O(1)$. Together,
$D_{N,JJ}=\tfrac12\|\tilde e_J\|^2(L/2\pi)^d\log(1/h)\{1+o(1)\}$. The cross terms with $\gamma_i<d/2$ are
$O(\sum_{|k|\le N}|k|^{-\gamma_i-d/2})=O(h^{\gamma_i-d/2})$, which is $o\big((h^{2\gamma_i-d}\log(1/h))^{1/2}\big)$.

Finally, $G_c$ is the correlation (normalized Gram) matrix of the functions $\Phi_j(u)=|u|^{-\gamma_j}g_j(u)$, $\gamma_j<d/2$, in $L^2(\{|u|\le c\pi\})$; each has
positive norm, since $g_j(ty)\to\tilde e_j(y)\not\equiv0$ as $t\downarrow0$, which also gives $D_{N,jj}\asymp h^{2\gamma_j-d}$. These
functions are linearly independent. Indeed, suppose $\sum_jc_j\Phi_j=0$ in $L^2$; the $\Phi_j$ are continuous on $\{0<|u|\le c\pi\}$, so the relation holds pointwise there and let $j^*$ be the largest index with $c_{j^*}\ne0$. Multiply by
$|u|^{\gamma_{j^*}}$ and let $u\to0$ along a direction $y$ with $\tilde e_{j^*}(y)\ne0$, which exists since $e_{j^*}\not\equiv0$. The terms with
$j<j^*$ carry the factor $|u|^{\gamma_{j^*}-\gamma_j}\to0$ and $g_j$ is bounded, while $g_{j^*}(u)\to\tilde e_{j^*}(y)\ne0$, so $c_{j^*}=0$, a contradiction. Hence $G_c$ is positive definite.

\paragraph{Conclusion} The proof of Theorem~\ref{thm:clt} uses the following inputs, and nothing else about $f$, the $b_j$ or the sampling:
\begin{itemize}
\item the localization bounds of Lemma~\ref{lem:loc} and the local stationarity of Lemma~\ref{lem:locstat};
\item the regressor and remainder properties (C1)--(C3);
\item the Gram limit of Lemma~\ref{lem:G}.
\end{itemize}
Lemma~\ref{lem:noconc} and the weight bounds \eqref{eq:uw} follow from (C1) and Lemma~\ref{lem:G}, and Lemma~\ref{lem:qf} is distribution-theoretic.
For grid data $|a_i^h(k)|\le C|k|^{-\gamma_i}$ uniformly in $h$, so $\bar a_i(k)\asymp|k|^{-\gamma_i}$ as in Lemma~\ref{lem:noconc}, which gives
$\sum_kw(k)^2=O(1)$.
Only the two-sided comparability $w(k)^2\asymp\sum_i|k|^{-2\gamma_i}/D_{N,ii}$ is used in Steps~1--3.
For the gridded coefficients these inputs were established above, uniformly over $K_0\le|k|,|\ell|\le c\pi/h$. The only changes are that
$\tilde e_j(k/|k|)|k|^{-\gamma_j}$ in (C1) becomes $|k|^{-\gamma_j}g_j(hk)$, which is bounded by a multiple of $|k|^{-\gamma_j}$ and obeys the
same gradient bound, and that $G$ becomes $G_c$. Steps~1--3 therefore hold with $D_{N,jj}\asymp h^{2\gamma_j-d}$, or
$D_{N,JJ}\sim\frac12\|\tilde e_J\|^2(L/2\pi)^d\log(1/h)$ at a boundary coordinate. \hfill$\square$

\begin{remark}
A prewhitening filter with symbol $\varpi(h\omega)$, where $\varpi$ is a $2\pi$-periodic trigonometric polynomial vanishing only at
$0\in[-\pi,\pi]^d$ and satisfying $|\varpi(u)|\asymp|u|^{m}$ and $|\partial^a\log|\varpi(u)||\le C|u|^{-|a|}$ for $0<|u|<\pi$ (so, by compactness, $|\varpi|$ is bounded below on $[-\pi,\pi]^d$ away from $0$) (for example
$\varpi(u)=\{\sum_i(2-2\cos u_i)\}^q$, with $m=2q$), multiplies $f_h$ and every $b_{j,h}$ by $p_h(\omega)=|\varpi(h\omega)|^2\asymp(h|\omega|)^{2m}$ on $U_h$.
(For a general $\varpi$ vanishing only at $0$, these bounds can fail; an example is $\varpi(u)=(2-2\cos u_1)+(2-2\cos u_2)^2$.) On
$\{|\omega-k|\le r_h\}$ the factor $p_h$ is smooth and satisfies $|\partial^a\log p_h(\omega)|\le C|\omega|^{-|a|}$, and the Taylor and Peetre steps are
applied only there. The filtered density $F=p_hf_h$ vanishes at $0$, so Lemma~\ref{lem:peetre} does not apply to it as stated; but on $\{|\omega|\ge K_0/2\}\cap U_h$,
$F\asymp h^{2m}|\omega|^{2m-2\beta}$, which gives $F(\omega)\le C(1+|\omega-\ell|)^{|2m-2\beta|}F(\ell)$ for $|\omega|,|\ell|\ge K_0/2$, and this replaces Peetre in
Lemmas~\ref{lem:loc}(b) and~\ref{lem:locstat}. For the rest of $Q_k'$, which may contain $\omega=0$ where $p_h$ vanishes, use the Peetre-type bound
$p_h(\omega)\le Cp_h(k)(1+|\omega-k|)^{2m}$ for $\omega\in U_h$ and $|k|\ge K_0$. It follows from $p_h(\omega)\asymp(h|\omega|)^{2m}$ and $|\omega|\le|k|+|\omega-k|\le|k|(1+|\omega-k|/K_0)$. Together with the decay of $\hat\chi$, it shows that this part
contributes $O(|k|^{-M})$ relative to $v_k$, and item~2 holds with $v^h_k\ge c|k|^{-2\beta}p_h(k)$. So the argument above is unchanged after dividing all variances by $h^{2m}$ (then $B^h_0\ge c$ on the finitely many small $k$ again). Lemma~\ref{lem:smooth}
is used in additive form for symbols $p_hg$: $v_{p_hg}(k)=\|\hat\chi\|^2p_h(k)g(k)+O(p_h(k)|k|^{-s-2})$, by Leibniz' rule and
$|\partial^a\log p_h|\le C|\omega|^{-|a|}$, whose proof does not use the sign of the order; its tail estimate uses $p_h(\omega)\le C\min\{1,(h|\omega|)^{2m}\}$, so after division by $p_h(k)\asymp(h|k|)^{2m}$ the integrand grows at most polynomially in $|\omega-k|$, which the decay of $\hat\chi$ absorbs. The factor $p_h(k)$ cancels in $a_j^h$ up to an additive error $O(|k|^{-\gamma_j-2})$, so $g_j$ is unchanged.
The filter stencil lies in $D$ for small $h$, since $\operatorname{supp}\chi\subset D^\circ$.
\end{remark}

\subsection{Unknown smoothness on the grid: proof of Theorem~\ref{thm:grid}(b)}\label{app:gridbeta}
Throughout, $u=hk$ and the notation is that of the proof of part (a) above and of Section~\ref{app:unknownbeta}.

\begin{lemma}[Gridded smoothness regressor]\label{lem:gridlambda}
Under the assumptions of Theorem~\ref{thm:grid}(b), uniformly over $K_0\le|k|\le c\pi/h$,
\begin{gather*}
\lambda^h(k):=\sum_j\mu_j\frac{\partial_\beta B^h_j(k;\beta)}{B^h_0(k;\beta)}=-\mu_0\{2\log|k|-L_c(hk)\}+r^h_k,\\
|r^h_k|\le C|k|^{-\delta_*}\{1+\log(1/h)\},
\end{gather*}
and $|\nabla_k\lambda^h(k)|\le C|k|^{-1}$. Moreover, for $r\le3$ and uniformly for $\beta'$
near $\beta$, $|\partial^r_\beta B^h_j(k;\beta')|/B^h_0(k;\tilde\beta)\le C|k|^{-\gamma_j}\{1+\log(1/h)\}^r$.
\end{lemma}
\begin{proof}
By Assumption~\ref{ass:D} and periodization, $(\partial_\beta b_j)_h=\sum_p\partial_\beta b_j(\cdot+2\pi p/h)$. For $p=0$ the contribution to
$\partial_\beta B^h_j(k)$ is $-2\log|k|\,B_j(k)+v_{\ell_jb_j}(k)+O(|k|^{-2\beta-\gamma_j-2}\log|k|)$, exactly as in step (e) of the proof of
Proposition~\ref{prop:onestep}, with the window $Q_k'$ and the split at $r_h$ of Section~\ref{app:grid}. For $p\ne0$ and $\omega\in U_h$,
$|\omega+2\pi p/h|\ge(2-c')\pi|p|/h$, and the leading homogeneous term of $\partial_\beta b_0$ at $\omega+2\pi p/h$ is
$\{\ell_0(y_p)-2\log(|u+2\pi p|/h)\}e_0(y_p)h^{2\beta}|u+2\pi p|^{-2\beta}$ with $u=h\omega$ and $y_p$ as in Section~\ref{sec:grid}; the other
terms are smaller by a factor $h^{\gamma_1}\{1+\log(1/h)\}$ or $h^2\{1+\log(1/h)\}$, uniformly over $p$, and the sums converge because $2\beta>d$.
Write $-2\log(|u+2\pi p|/h)=-2\log|k|-2\log(|u+2\pi p|/|u|)$, using $|u|=h|k|$ at $\omega=k$; the smoothing of the window changes these
aliased terms only at relative order $|k|^{-2}$. Collecting the $p=0$ and $p\ne0$ parts of the $j=0$ term and dividing by
$B^h_0(k)=\|\hat\chi\|^2|k|^{-2\beta}\{e_0(u/|u|)+|u|^{2\beta}\Psi_0(u)\}+O(|k|^{-2\beta-\delta_*})$ gives $\mu_0\{-2\log|k|+L_c(u)\}$ up to
$O(|k|^{-\delta_*}\{1+\log(1/h)\})$; the $-2\log|k|$ terms combine because $e_0+|u|^{2\beta}\Psi_0$ appears in both numerator and denominator.
The terms $j\ge1$ are $O(|k|^{-\gamma_j}\{1+\log(1/h)\})$, which is of the form of $r^h_k$. The gradient bounds follow as for $a_j^h$ in
Section~\ref{app:grid}: $h|\nabla L_c(hk)|\le C|k|^{-1}$ because $L_c$ is a direction function plus terms with bounded gradient on
$\{|u|\le c'\pi\}$. The bound on $\partial^r_\beta B^h_j$ follows in the same way from the bounds of Assumption~\ref{ass:D}, each aliased copy
carrying at most $r$ factors $\log(|u+2\pi p|/h)\le C\{1+\log(1/h)\}$, and from $B^h_0(k;\beta')/B^h_0(k;\tilde\beta)\to1$ uniformly, as in
step (a) of the proof of Proposition~\ref{prop:onestep}.
\end{proof}

\begin{lemma}[Gridded ratio pilot]\label{lem:gridpilot}
Let $M=\lfloor h^{-(1-\eta)}\rfloor$ with $\eta\in(0,1)$, $\mathcal R''_M=\{k\in\Kp:M/4<|k|\le M/2\}$ and
$\tilde\beta=-(2\log2)^{-1}(\#\mathcal R''_M)^{-1}\sum_{k\in\mathcal R''_M}\log(|X^h_{2k}|^2/|X^h_k|^2)$. Then
\[
\tilde\beta-\beta=O_P(M^{-d/2})+O(M^{-\min(\gamma_1,2)})+O((hM)^{2\beta}).
\]
In particular $\tilde\beta-\beta=o_P(h^{d/4}\{\log(1/h)\}^{-3/2})$ whenever $d/(8\beta)<\eta<\min\{\frac12,1-d/(4\min(\gamma_1,2))\}$; here and
above, $\gamma_1$ is read as $\gamma_{J+1}$ when $J=0$.
\end{lemma}
\begin{proof}
The proof of Lemma~\ref{lem:ratiopilot} applies with the gridded coefficients, by the uniform versions of Lemmas~\ref{lem:loc}
and~\ref{lem:smooth} in Section~\ref{app:grid}, except for the mean. By Lemma~\ref{lem:alias} applied to the jet terms of $f$,
$v^h_k=\|\hat\chi\|^2|k|^{-2\beta}\{c_0(\theta,k/|k|)+|u|^{2\beta}\Psi^{c}_0(u)\}\{1+O(|k|^{-\min(\gamma_1,2)})\}$, where $\Psi^c_0$ is $\Psi_0$ with $e_0$
replaced by $c_0(\theta,\cdot)$ and is bounded on $\{|u|\le c'\pi\}$. Since $c_0(\theta,\cdot)\ge c>0$,
$\log(v^h_{2k}/v^h_k)=-2\beta\log2+O(|u|^{2\beta})+O(|k|^{-\min(\gamma_1,2)})$, with $|u|=h|k|\le hM$ on $\mathcal R''_M$. The variance is
$O(M^{-d})$ as before. For the last claim, with $M\asymp h^{-(1-\eta)}$ the three terms are $O_P(h^{(1-\eta)d/2})$, $O(h^{(1-\eta)\min(\gamma_1,2)})$
and $O(h^{2\beta\eta})$, and each is $o(h^{d/4}\{\log(1/h)\}^{-3/2})$ under the stated condition on $\eta$. For Mat\'ern, $\min(\gamma_1,2)=2$ and
$\beta=\nu+d/2$, and the interval is nonempty for every $\nu>0$ when $d\le6$.
\end{proof}

\paragraph{Proof of Theorem~\ref{thm:grid}(b)} Follow the proof of Proposition~\ref{prop:onestep} with the gridded coefficients $X^h_k$, the
gridded bases $B^h_j(\cdot;\beta)$, the regressors $a^h_j$ of part (a), and $\lambda^h$ of Lemma~\ref{lem:gridlambda}, centered as
$\lambda^h_N(k)=\lambda^h(k)+2\mu_0\log N=-\mu_0\{2\log(|k|/N)-L_c(hk)\}+r^h_k$. The inputs change as follows.
\begin{itemize}
\item Lemmas~\ref{lem:loc}, \ref{lem:smooth} and~\ref{lem:locstat} hold uniformly in $h$ (Section~\ref{app:grid}), and $f_h=\sum_j\mu_jb_{j,h}+\tilde R_{\theta,h}$
exactly, so (C2) and (C3) hold as in part (a).
\item In steps (a), (c) and (d), every factor $1+\log|k|$ in the bounds on $\beta$-derivatives becomes $1+\log(1/h)$ by
Lemma~\ref{lem:gridlambda}. Since $\log(1/h)=\log N+O(1)$ and $\sum_{|k|\le N}|k|^{-\gamma}\log^r|k|\asymp N^{d-\gamma}\log^rN$ for $\gamma<d$, all orders in
those steps are unchanged.
\item In step (b), $B^h_0(k;\beta)/B^h_0(k;\tilde\beta)=|k|^{2\delta\beta}e^{-\delta\beta L_c(hk;\bar\beta)}\{1+O(\delta\beta|k|^{-\delta_*}\log(1/h))\}$, and the misfit
$\mu_0\delta\beta\{2\log|k|-L_c(hk)\}$ is projected as before; $L_c$ is bounded, so the orders of $\delta\mu_j$ are unchanged.
\item In step (e), the weights use $\bar\lambda_N(k)=C\{1+|\log(|k|/N)|\}$, which dominates $|\lambda^h_N|$ (since $|r^h_k|\le C\{1+\log(1/h)\}$
is comparable to $\bar\lambda_N(k)$ for $|k|\le\sqrt N$ and is $o(1)$ for larger $|k|$) and satisfies $|\nabla\lambda^h_N(k)|\le C|k|^{-1}\bar\lambda_N(k)$. No
concentration holds as before.
\item Gram limit. With $u=hk$, $\log(|k|/N)=\log(|u|/c\pi)$, so the Riemann-sum argument of part (a), with the logarithmic factor (the
integrand is integrable at $u=0$ and has gradient $O(|\omega|^{-1})$ in $\omega=u/h$), gives
$\sum_ka^h_i\lambda^h_N=\mu_0\frac12(L/2\pi h)^dh^{\gamma_i}\{\langle\Phi_i,\Phi_\beta\rangle+o(1)\}$ and
$\sum_k(\lambda^h_N)^2=\mu_0^2\frac12(L/2\pi h)^d\{\|\Phi_\beta\|^2+o(1)\}$, with $\Phi_i(u)=|u|^{-\gamma_i}g_i(u)$, $\Phi_\beta(u)=-\{2\log(|u|/c\pi)-L_c(u)\}$
and the inner product of $L^2(\{|u|\le c\pi\})$. The remainder $r^h_k$ contributes $O(\sum_{|k|\le N}|k|^{-\gamma_i-\delta_*}\log N)=o(N^{d-\gamma_i})$ and
$O(\sum_{|k|\le N}|k|^{-2\delta_*}\log^2N)=o(N^d)$, which vanish after normalization. A boundary coordinate decouples as in
Section~\ref{app:unknownbeta}, since $\sum_k|k|^{-d/2}|\lambda^h_N(k)|=O(N^{d/2})$.
\item $G_{\mathrm e,c}$ is positive definite. If $\sum_ic_i\Phi_i+c_\beta\Phi_\beta=0$, the relation holds pointwise on $\{0<|u|\le c\pi\}$, by
continuity. Let $u=ty$ with $t\downarrow0$. If some $c_i\ne0$ with $\gamma_i>0$, take the largest such $i$; multiplying by $t^{\gamma_i}$ and
letting $t\to0$ along a direction with $\tilde e_i(y)\ne0$ gives $c_i=0$, because $t^{\gamma_i}\log t\to0$ and the lower-order terms vanish. Then
$c_0+c_\beta\{-2\log(t/c\pi)+L_c(ty)\}=0$ for all small $t$, and $L_c$ is bounded, so $c_\beta=0$ and $c_0=0$.
\end{itemize}
The rest of the proof of Proposition~\ref{prop:onestep} is unchanged, with $N=c\pi/h$, and gives the claim. The statements about
Corollaries~\ref{cor:matern} and~\ref{cor:materbeta} (the latter with the gridded ratio pilot of Lemma~\ref{lem:gridpilot}), and about the anisotropic version of Corollary~\ref{cor:matern} in Corollary~\ref{cor:families}(3), whose proof reduces to that of Corollary~\ref{cor:matern}, follow as in their proofs, since a boundary coordinate has a unit block in $G_c$ and
$G_{\mathrm e,c}$ and $D_{N,JJ}$ has the same constant with $\log(1/h)$ in place of $\log N$. \hfill$\square$

\section{Details for Section~\ref{sec:results}}\label{app:details}
This section gives the full versions of the remarks and of Corollary~\ref{cor:families} that are summarized in the main text.

\subsection{Finite-$N$ variance}

\begin{remark}[Finite-$N$ variance, full version]\label{rem:finiteNfull}
The limit is approached slowly. With $\tilde H_N=D_N^{-1/2}H_ND_N^{-1/2}$, the proof replaces $\Var Z_k\approx(v_k/B_0(k))^2$ by $\mu_0^2$, an error of relative order
$|k|^{-\gamma_1}$. It replaces $\tilde H_N$ by $G$; the off-diagonal entries of the boundary block decay only like $(\log N)^{-1/2}$, and
those between two orders close to $d/2$ even more slowly. And it ignores the bias, of standardized order $N^{-\min(\gamma_{J+1}-d/2,\,d/2-\gamma_J)}$ (times $\log N$ when the two exponents
are equal) if $\gamma_J<d/2$, and $(\log N)^{-1/2}$ in the boundary coordinate and $(\log N)^{-1}$ in the other coordinates if $\gamma_J=d/2$. For inference at a given $N$ we therefore recommend the sandwich approximation
\[
\Var(\hat\mu_N)\approx\kappa_\chi\,H_N^{-1}\Big(\sum_{k\in\KN}\hat w_k^2\,a(k)a(k)^\top\Big)H_N^{-1},\qquad\hat w_k=\sum_j\hat\mu_jB_j(k)/B_0(k),
\]
which in our exact computations and simulations (Section~\ref{sec:numerics}) matches the variance far better than $\mu_0^2\kappa_\chi H_N^{-1}$. In the boundary case, $\mu_0^2\kappa_\chi H_N^{-1}$
can be off by a large factor when the basis nuisance is far from the truth. For strongly anisotropic bases, whose direction functions have a
large dynamic range, the local-stationarity approximation behind the sandwich is less accurate at moderate $N$, and the sandwich can then be
conservative by a noticeable amount.
\end{remark}

\subsection{Why $d=4$ is the threshold for Mat\'ern}

\begin{remark}[Why $d=4$ is the threshold, full version]\label{rem:whyd4full}
The range enters the Mat\'ern spectral density only at relative order $|\omega|^{-2}$:
$f_\theta(\omega)=C_\nu\phi|\omega|^{-2\beta}\{1-\beta\alpha^2|\omega|^{-2}+O(|\omega|^{-4})\}$. Two values of $\alpha$ with the same
$\phi$ therefore give relative spectral differences $r(\omega)\asymp|\omega|^{-2}$ at high frequencies. On a bounded domain the
frequencies are resolved on a lattice of fixed spacing, so the number of nearly uncorrelated coefficients $X_k$ with
$|k|\approx\rho$ grows like $\rho^{d-1}$. Each of them carries information of order $r(k)^2\asymp\rho^{-4}$ about the
difference. Up to frequency $N$ the total information is
\[
\int_1^N\rho^{d-1}\rho^{-4}\,d\rho\ \asymp\ \begin{cases}1,& d\le3,\\ \log N,& d=4,\\ N^{d-4},& d\ge5,\end{cases}
\]
which is the order of $D_{N,11}=\sum_ka_1(k)^2$ in Theorem~\ref{thm:clt} when $d\ge4$.
\begin{itemize}
\item In $d\le3$ there are too few high frequencies to accumulate a signal of order $|\omega|^{-2}$. The information stays bounded
(Theorem~\ref{thm:fisher}(b)) and the laws are equivalent (Theorem~\ref{thm:dichotomy}).
\item In $d\ge5$ the information grows polynomially.
\item $d=4$ is the borderline case, in which every dyadic shell $N/2<|k|\le N$ contributes the same amount. This produces the
logarithmic rate of Corollary~\ref{cor:matern} and the slow decoupling of Remark~\ref{rem:slowdecoupling}.
\end{itemize}
Replacing $|\omega|^{-2}$ by $|\omega|^{-\gamma_j}$ in the same count gives the general rule $2\gamma_j\le d$ of
Theorem~\ref{thm:dichotomy}. In the spatial domain, $\alpha^2$ first appears among the non-smooth terms of the covariance in the second
one, of order $|x|^{2\nu+2}$ (with a logarithmic factor when $\nu$ is an integer). This term is two orders smoother than
the one carrying $\phi$, so it can be detected only when $d$ is large enough for the number of near pairs of points to compensate.
The mechanism is not new: the integral $\int|\omega|^{-4}d\omega$ underlies the equivalence argument of \citet{Zhang2004} for $d\le3$,
\citet{Anderes2010} isolates the $|x|^{2\nu+2}$ term with quadratic variations for $d>4$, and \citet{Pillai2026} attributes the
$d=4$ boundary to the logarithmic growth of the information. The count above makes the three regimes, and the rates of
Theorem~\ref{thm:clt}, explicit.
\end{remark}

\subsection{Efficiency relative to the Whittle information}

\begin{remark}[Efficiency, full version]\label{rem:efficiencyfull}
Let $\mathrm{eff}(\chi)=(\int\chi^2)^2/(|D|\int\chi^4)$. By Cauchy--Schwarz $\mathrm{eff}(\chi)\le1$, and $\sup_\chi \mathrm{eff}(\chi)=1$ over $\chi\in C_c^\infty(D^\circ)$ when
$\partial D$ has Lebesgue measure zero: for $\chi_\varepsilon\in C_c^\infty(D^\circ)$ with $0\le\chi_\varepsilon\le1$ and $\chi_\varepsilon=1$ on
$\{x\in D:\operatorname{dist}(x,\partial D)\ge\varepsilon\}$, both $\int\chi_\varepsilon^2$ and $\int\chi_\varepsilon^4$ tend to $|D|$. In the setting of Theorem~\ref{thm:clt}, the limiting covariance of
$\hat\mu_N$ is $\mathrm{eff}(\chi)^{-1}$ times the inverse of the Whittle information at frequencies $K_0\le|\omega|\le N$, defined by the display
\[
\mathcal I^{\mathrm W}_N=\tfrac12\tfrac{|D|}{(2\pi)^d}\int_{K_0\le|\omega|\le N}\nabla_\mu\log f\,\nabla_\mu\log f^\top d\omega,
\]
to first order. Indeed $(\nabla_\mu\log f)_j=b_j/f=\mu_0^{-1}\tilde e_j(\omega/|\omega|)|\omega|^{-\gamma_j}+O(|\omega|^{-\gamma_j-\delta_*})$ with $\delta_*=\min\{2,\min_{0\le i\le J}(\gamma_{i+1}-\gamma_i)\}>0$, so, by polar coordinates and the computation in the proof of Lemma~\ref{lem:G},
$\mathcal I^{\mathrm W}_N=\mu_0^{-2}|D|L^{-d}H_N\{1+o(1)\}$ entrywise after normalization by $D_N$ (the half lattice carries half the ball, and its points have density
$(L/2\pi)^d$), while $\Var\hat\mu_N\approx\mu_0^2\kappa_\chi H_N^{-1}$ and $\kappa_\chi=L^d/(|D|\mathrm{eff}(\chi))$. For Mat\'ern in $d=4$ this gives the limiting variance
$16\pi^2/(|D|\beta^2\log N)$ for $\hat\alpha^2$ as $\mathrm{eff}(\chi)\to1$, that is $64\pi^2/(|D|\beta^2\log n)$ with $n$ grid points ($\log N\approx\frac14\log n$).
So the asymptotic covariance of the estimator is the inverse Whittle information on these frequencies, inflated by the factor $1/\mathrm{eff}(\chi)$, which can be taken arbitrarily
close to $1$. Whether the Whittle information is the information of the exact Gaussian model on $D$ is not proved. In the critical cases $\gamma^*=d/2$ in
$d=1,2$ (Mat\'ern mixtures), the Whittle constant is close to the growth rate of the exact Kullback--Leibler divergence on grids
(Section~\ref{sec:numerics}), and we conjecture that the estimator has asymptotic efficiency $\mathrm{eff}(\chi)$ relative to the exact model. The simulations of Section~\ref{sec:numerics} use $\mathrm{eff}(\chi)=0.13$ in $d=4$ and
$0.36$ in $d=2$; we have not studied flatter tapers numerically. Tapers close to
$\mathbf 1_D$ have heavier side lobes, so in finite samples the gain in $\mathrm{eff}(\chi)$ trades off against leakage; prewhitening helps.
\end{remark}

\subsection{Other families: full statement}

\begin{corollary}[Other families, full statement]\label{cor:familiesfull}
Assumption~\ref{ass:B} holds in the following cases (Section~\ref{app:families}):
\begin{enumerate}
\item \emph{Generalized Cauchy} $\sigma^2(1+(|x|/a)^\delta)^{-\beta_c/\delta}$ with $\beta_c>d$ and $\delta\in(0,2)$ known, and $\theta=(\sigma^2,a)$
(Proposition~\ref{prop:gc}). Here $2\beta=d+\delta$. The jet
coefficients are proportional to $\sigma^2a^{-j\delta}$ with relative orders $(j-1)\delta$, for $j\delta\notin2\mathbb N$. Hence $\sigma^2$ and $a$
are separately microergodic iff some $j\ge2$ has $(j-1)\delta\le d/2$ and $j\delta\notin2\mathbb N$. They are then consistent and asymptotically
normal with the basis $b_j=\langle\omega\rangle^{-2\beta-\gamma_j}$, where $\langle\omega\rangle$ is smooth, positive, and equal to $|\omega|$ for
$|\omega|\ge1$; this basis satisfies Assumption~\ref{ass:C} with $T=I$.
For $\delta>d/2$ only $j=1$ is admissible and only
$\sigma^2a^{-\delta}$ is microergodic, in agreement with \citet[Theorem~4]{BevilacquaFaouzi2019}, who treat exactly this range, $\delta\in(d/2,2)$ with $d\le3$.
\item \emph{Mat\'ern mixtures} $\sum_l w_l\sigma_l^2M(\nu_l,\alpha_l)$, with $M$ the unit-variance Mat\'ern covariance, with $w_l>0$, known smoothness parameters $\nu_l$, and $\nu_1=\min_l\nu_l$ (Assumption~\ref{ass:B} requires
$\theta$-free orders; the estimation statements use the basis $\langle\omega\rangle^{-2\beta-\gamma_j}$ of item~1), where the weights and variances enter only through the products $w_l\sigma_l^2$: the jet has relative orders $\{2(\nu_l-\nu_1)+2j\}$, with coinciding orders
merged. Each jet coefficient of order $\gamma<d/2$ (respectively $=d/2$) is estimable at rate $N^{-(d/2-\gamma)}$ (respectively
$(\log N)^{-1/2}$). If no orders coincide, the coefficient of order $2(\nu_l-\nu_1)$ is $C_{\nu_l}w_l\sigma_l^2\alpha_l^{2\nu_l}$ (so $w_l$ and $\sigma_l^2$ are not separately identifiable). Under this hypothesis, $w_l\sigma_l^2$ is recovered from the jet when $\alpha_l$ is known, or is identified by a higher-order coefficient whose order is distinct from the others and at most
$d/2$. With unit gaps, in the setting of \citet{MixtureIdent2023}, the order $2$ is shared by the second component and the $\alpha_1^2$-term of the first, and
$d=4$ is the boundary case for this merged coefficient,
$C_{\nu_2}w_2\sigma_2^2\alpha_2^{2\nu_2}-(\nu_1+d/2)C_{\nu_1}w_1\sigma_1^2\alpha_1^{2\nu_1+2}$: in $d=4$ it is microergodic and estimable at rate $(\log N)^{-1/2}$ by
Theorem~\ref{thm:clt}.
\item \emph{Geometric anisotropy} $f(\omega)=C_\nu\phi\,(\alpha^2+|A\omega|^2)^{-\beta}$ with $A$ invertible (any factor $|\det A|$ arising from a different
normalization is absorbed into $\phi$). Assumption~\ref{ass:B} holds with direction-dependent
coefficients $c_j(\theta,y)\propto\alpha^{2j}|Ay|^{-2\beta-2j}$, $y\in S^{d-1}$, so Theorem~\ref{thm:dichotomy} applies with $A$ unknown: the
microergodic parameters are the functions of these coefficients. Since $c_0(y)\propto\phi\,(y^\top A^\top Ay)^{-\beta}$, the leading
coefficient identifies the matrix $\phi^{-1/\beta}A^\top A$ in every dimension, and when $d\ge4$ the ratio $c_1/c_0=-\beta\alpha^2|Ay|^{-2}$ identifies
$\alpha^{-2}A^\top A$ in addition. (The parametrization is redundant: $(A,\alpha)\mapsto(tA,t\alpha)$, with $\phi$ rescaled, leaves $f$ unchanged.)
\emph{Known shape.} Let $s=|\det A|^{2/d}$ and $\Omega=A^\top A/s$, so $\det\Omega=1$, and suppose $\Omega$ is known. Then
$f(\omega)=C_\nu\phi s^{-\beta}(\alpha^2/s+\omega^\top\Omega\omega)^{-\beta}$, and the basis $b_j=(\alpha_b^2+\omega^\top\Omega\omega)^{-\beta-j}$ satisfies
Assumption~\ref{ass:C} with $e_i(y)=(y^\top\Omega y)^{-\beta-i}$ and the same matrix $T$ as for Mat\'ern, and is compatible with $\theta$
(Section~\ref{app:families}). Theorem~\ref{thm:clt} applies with $\mu_0=C_\nu\phi s^{-\beta}$ and $\mu_1=-\mu_0\beta(\alpha^2/s-\alpha_b^2)$; in
particular, in $d=4$ the estimator $\hat\alpha_\Omega^2=\alpha_b^2-\hat\mu_1/(\beta\hat\mu_0)$ of $\alpha^2/s$ has exactly the limit of
Corollary~\ref{cor:matern}, because $\int_{S^{d-1}}(y^\top\Omega y)^{-d/2}d\sigma(y)=|S^{d-1}|(\det\Omega)^{-1/2}=|S^{d-1}|$. Together with
$\Omega$, the amplitudes determine $\phi^{-1/\beta}A^\top A$ and $\alpha^{-2}A^\top A$. \emph{Unknown shape.} Estimation with $\Omega$
unknown requires estimating a nonlinear shape parameter jointly with the amplitudes, as for the smoothness in Section~\ref{sec:unknownbeta};
we leave it open. For $d>4$, \citet{Anderes2010} gives strongly consistent quadratic-variation estimators of the normalized $A$, of
$\sigma^2\alpha^{2\nu}$ and of $\alpha$, without a limiting distribution.
\end{enumerate}
\end{corollary}

\subsection{Unknown smoothness: slow decoupling and the loss of precision}

\begin{remark}[Slow decoupling, full version]\label{rem:slowdecouplingfull}
The decoupling of the boundary coordinate in Corollary~\ref{cor:materbeta} is only logarithmic. For $d=4$, after removing the
constant, the correlation between the regressors $|k|^{-2}$ and $\log|k|$ over a band $\{K_0\le|k|\le N\}$ depends only on
$N/K_0$ (radial weight $r^{d-1}$): it is about $-0.92$ for $N/K_0=4$, $-0.82$ for $8$, $-0.71$ for $16$, $-0.56$ for $64$, and still
$-0.28$ for $N/K_0=10^6$, so the variance of $\hat\mu_1$ is inflated by $6.5$, $3.1$, $2.0$, $1.5$ and $1.08$ respectively. A coupling of the
same logarithmic type is present with $\nu$ known, between the regressors $1$ and $|k|^{-2}$. So at practical $N$ the explicit constant of
Corollary~\ref{cor:matern} is not accurate, and the finite-$N$ variance of Remark~\ref{rem:finiteN} should be used. For the
lattice bands of the simulations of Section~\ref{sec:numerics} ($2\le|j|\le0.4m$) the correlation is $-0.944$ at $m=16$ and $-0.892$ at $m=24$, variance
inflations of $9.2$ and $4.9$ in this two-regressor calculation (which treats $a_1$ as exactly $|k|^{-2}$ and the $\beta$-regressor as exactly
$\log|k|$, and ignores aliasing). At realistic resolutions, not knowing $\nu$ therefore inflates the standard deviation of $\hat\alpha^2$ by a large
factor that decreases only slowly with $m$ (Table~\ref{tab:d4nu}). The first-order limit is unchanged, but for inference the sandwich of
Remark~\ref{rem:finiteN}, with $\lambda_N$ added as a regressor, should be used.
\end{remark}

Not knowing the smoothness affects mainly the non-boundary coordinates. Since $r^{-\gamma}=1-\gamma\log r+O(\gamma^2)$, the
functions $1$, $r^{-\gamma_1}$ and $\log r$ are nearly collinear when $\gamma_1$ is small, and the asymptotic variance of
$\hat\mu_1$ inflates as $\gamma_1\to0$: estimating a jet coefficient of low order jointly with the smoothness is intrinsically
hard. Naive plug-in of a smoothness estimate is not a remedy either. Heuristically, for a pilot with $\tilde\beta-\beta\asymp N^{-d/2}$, following step~(b) of the proof of Proposition~\ref{prop:onestep} but projecting $\log|k|=\log N+\log(|k|/N)$ so that the $\log N$ part is absorbed by $a_0$,
the plug-in error in $\hat\mu_j$ is the projection of $2\mu_0\delta\beta\log|k|$ onto $a_j$, which for $j\ge1$ with $\gamma_j<d/2$ is of the same order
as the sampling error (and $\log N$ times larger for $\hat\mu_0$); only for the boundary coordinate is it asymptotically negligible. We do not state this as a theorem.

\section{Verification of Assumption~\ref{ass:B}}\label{app:families}

\begin{lemma}[Homogeneous symbol estimate]\label{lem:homog}
Let $g$ be supported in $\{|x|\le1/2\}$, smooth on $\{x\ne0\}$, with $|\partial^ag(x)|\le C|x|^{s-|a|}$ for $|a|\le d+\lceil s\rceil+4$,
where $s>-d$. Then for $|\omega|\ge1$ and $|b|\le2$, $|\partial^b\hat g(\omega)|\le C'|\omega|^{-d-s-|b|}$.
\end{lemma}
\begin{proof}
Since $\partial^b\hat g$ is the Fourier transform of $(-ix)^bg$, which satisfies the derivative bounds with $s+|b|$ up to order
$d+\lceil s\rceil+4\ge d+s+|b|+1$ for $|b|\le2$, and the argument below only needs $L_*>d+s+|b|$ derivatives, it suffices to take $b=0$.
Let $\psi$ be smooth, supported in $\{1/2\le|x|\le2\}$, with $\sum_{q\in\Z}\psi(2^qx)=1$ for $x\ne0$. For $0<|x|\le1/2$ the terms with $q<0$
vanish, so $g=\sum_{q\ge0}g_q$ with $g_q(x)=g(x)\psi(2^qx)$. The derivative bound with $s+|b|>-d$ is what the argument uses.
Rescaling, $g_q(x)=2^{-qs}G_q(2^qx)$, where the $G_q$ are supported in the annulus and have uniformly bounded derivatives up to order
$L_*=d+\lceil s\rceil+4$. Hence $|\hat g_q(\omega)|\le C2^{-q(s+d)}\min\{1,(2^{-q}|\omega|)^{-L_*}\}$. Summing over $q$, the terms
with $2^q\ge|\omega|$ give $C|\omega|^{-s-d}$ (geometric series, since $s+d>0$), and those with $2^q<|\omega|$ give
$C|\omega|^{-L_*}\sum_{2^q<|\omega|}2^{q(L_*-s-d)}\le C|\omega|^{-s-d}$.
\end{proof}

\begin{lemma}[Power terms]\label{lem:power}
Let $\zeta\in C_c^\infty$ be radial with $\zeta=1$ near $0$, and let $s>-d$, $s\notin\{0,2,4,\dots\}$. Then $(2\pi)^{-d}\widehat{\zeta|\cdot|^s}(\omega)=c_{d,s}|\omega|^{-d-s}+O(|\omega|^{-M})$
for $|\omega|\ge1$, with matching bounds for two derivatives and
\[
c_{d,s}=\frac{2^{s}\Gamma(\frac{d+s}{2})}{\pi^{d/2}\Gamma(-\frac s2)}.
\]
If $s\in\{0,2,4,\dots\}$, then $\zeta|\cdot|^s$ is smooth and its transform is $O(|\omega|^{-M})$.
\end{lemma}
\begin{proof}
For $-d<s$, $s\notin\{0,2,4,\dots\}$, $|x|^s$ is locally integrable and tempered, and its distributional Fourier transform is
$(2\pi)^dc_{d,s}|\omega|^{-d-s}$ on $\{\omega\ne0\}$ \citep[Ch.~II, \S3]{GelfandShilov1964}, written in our convention $K(x)=\int e^{i\omega\cdot x}f$. The function
$(1-\zeta)|x|^s$ is smooth with $|\partial^a\{(1-\zeta)|x|^s\}|\le C(1+|x|)^{s-|a|}$. For multi-indices $a,b$, the distribution
$\omega^b\partial^a_\omega\widehat{(1-\zeta)|\cdot|^s}$ is, up to constants, the transform of $D^b\{x^a(1-\zeta)|x|^s\}$, which is bounded by
$C(1+|x|)^{s+|a|-|b|}$ and hence integrable once $|b|>s+|a|+d$. So on $\{|\omega|\ge1\}$ the transform of $(1-\zeta)|\cdot|^s$ and its derivatives of
order at most $2$ decay faster than any power. Writing $\zeta|x|^s=|x|^s-(1-\zeta)|x|^s$ gives the claim.
\end{proof}

\begin{proposition}[Generalized Cauchy]\label{prop:gc}
Let $K(x)=\sigma^2(1+(|x|/a)^\delta)^{-\beta_c/\delta}$ with $0<\delta<2$ and $\beta_c>d$ known, and $\theta=(\sigma^2,a)$. Then Assumptions~\ref{ass:A}--\ref{ass:B} hold with
$2\beta=d+\delta$. The jet terms are indexed by $j\ge1$ with $j\delta\notin2\mathbb N$, have relative order $\gamma=(j-1)\delta$,
and have coefficients
\[
c^{(j)}=\sigma^2a^{-j\delta}\binom{-\beta_c/\delta}{j}c_{d,j\delta}.
\]
In particular $\sigma^2$ and $a$ are separately microergodic iff there is $j\ge2$ with $(j-1)\delta\le d/2$ and $j\delta\notin2\mathbb N$.
\end{proposition}
\begin{proof}
\emph{(A).} For $0<\delta<2$, $(1+t^\delta)^{-\lambda}=\int_0^\infty e^{-ut^\delta}\,\Gamma(\lambda)^{-1}u^{\lambda-1}e^{-u}\,du$ is a
mixture of the positive definite functions $e^{-u|x|^\delta}$, whose spectral densities (symmetric stable densities) are continuous
and strictly positive. Hence $f>0$ everywhere. Since $\beta_c>d$, $K\in L^1$ and $f$ is bounded and continuous. The upper and lower bounds at infinity follow from (B)
with $c^{(1)}>0$: here $\binom{-\beta_c/\delta}{1}=-\beta_c/\delta<0$, and $c_{d,\delta}<0$ for $0<\delta<2$.

\emph{(B).} Let $\zeta$ be as in Lemma~\ref{lem:power}, supported in $\{|x|<a/2\}$; Lemma~\ref{lem:homog} is applied after the rescaling
$x\mapsto x/a$. Since $\hat g(\omega)=a^d\hat g_a(a\omega)$, the lemma gives the bounds for $|a\omega|\ge1$. If $a\ge1$ this covers $\{|\omega|\ge1\}$. If $a<1$,
the shell $1\le|\omega|<1/a$ is covered by the trivial bound, since the transform of a compactly supported integrable function and its
derivatives are bounded there, while $|\omega|^{-d-s-|b|}$ is bounded below. For $|x|<a$,
$K(x)=\sigma^2\sum_{j\ge0}\binom{-\beta_c/\delta}{j}(|x|/a)^{j\delta}$, convergent with all derivatives on compact subsets. Choose
$Q$ with $Q\delta>d/2$, and write
\[
\zeta K=\zeta\sum_{j\le Q}\sigma^2\binom{-\beta_c/\delta}{j}a^{-j\delta}|x|^{j\delta}+\zeta\rho,\qquad|\partial^\tau\rho(x)|\le C|x|^{(Q+1)\delta-|\tau|}.
\]
By Lemma~\ref{lem:power}, the finite sum produces the stated jet terms plus $O(|\omega|^{-M})$. By Lemma~\ref{lem:homog}, $\zeta\rho$ produces a symbol
of order $-d-(Q+1)\delta$, that is of relative order $Q\delta>d/2$. The term $(1-\zeta)K$ is smooth, and
$|\partial^\tau\{(1-\zeta)K\}|\le C(1+|x|)^{-\beta_c-|\tau|}$ is integrable for every $\tau$, since $\beta_c>d$. Its transform is therefore bounded. As in the proof of Lemma~\ref{lem:power},
$\omega^b\partial^\varsigma_\omega\widehat{(1-\zeta)K}$ is the transform of a combination of derivatives $D^{b'}\{x^{\varsigma'}(1-\zeta)K\}$, which are integrable
once $|b'|$ is large compared with $|\varsigma'|$; hence the transform decays faster than any power for $|\omega|\ge1$, together with its derivatives of order
$|\varsigma|\le2$. Collecting terms gives (B): the jet consists of the terms of relative order at most $d/2$, and $\gamma_{J+1}$ may be
any number in $(d/2,\min\{\gamma',Q\delta\}]$, where $\gamma'$ is the smallest relative order above $d/2$ that is present; terms of order in
$(d/2,Q\delta]$ are moved into the remainder. Assumption~\ref{ass:B} does not require $\gamma_{J+1}$ to be an actual order.

\emph{Microergodicity.} The jet coefficients are $c^{(j)}\propto\sigma^2a^{-j\delta}$ with nonzero constants, because
$\binom{-\lambda}{j}\neq0$ for $\lambda>0$ and $c_{d,j\delta}\ne0$ for $j\delta\notin2\mathbb N$. Since $\delta$ and $\beta_c$ are known, the ratio
$c^{(j)}/c^{(1)}$ is a known nonzero multiple of $a^{-(j-1)\delta}$. So two jet coefficients $c^{(1)},c^{(j)}$ determine $a$ and then $\sigma^2$.
Conversely, if no admissible $j\ge2$ has $(j-1)\delta\le d/2$, the $d$-jet consists of $c^{(1)}\propto\sigma^2a^{-\delta}$ alone, and by
Theorem~\ref{thm:dichotomy} only this combination is microergodic.
\end{proof}

\paragraph{Mat\'ern mixtures} Let $f=\sum_lw_lC_{\nu_l}\sigma_l^2\alpha_l^{2\nu_l}(\alpha_l^2+|\omega|^2)^{-\nu_l-d/2}$ with $w_l>0$, known
$\nu_l$ with $\nu_1=\min_l\nu_l$, and $C_\nu$ as in Corollary~\ref{cor:materall}, and set $\beta=\nu_1+d/2$. Assumption~\ref{ass:A} holds because the first
component is elliptic of order $2\beta$ and the others are positive and of the same or faster decay at infinity. For $|\omega|\ge2\max_l\alpha_l$, each component
has the convergent expansion $|\omega|^{-2\nu_l-d}\sum_{j\ge0}\binom{-\nu_l-d/2}{j}\alpha_l^{2j}|\omega|^{-2j}$, whose relative orders with respect to
$|\omega|^{-2\beta}$ are $2(\nu_l-\nu_1)+2j$. Let $\gamma'$ be the smallest of these orders above $d/2$, and set $\gamma_{J+1}=\gamma'$.
Keep in the jet only the terms of order at most $d/2$, and move all other terms into the remainder. The leading coefficient $c_0$ is the sum of the
positive coefficients of the components with $\nu_l=\nu_1$, so $c_0>0$. As in the proof of Corollary~\ref{cor:materall}, the truncation errors and their derivatives of order at most
$2$ are $O(|\omega|^{-2\beta-\gamma_{J+1}-|a|})$ on $\{|\omega|\ge2\max_l\alpha_l\}$; on the compact shell $1\le|\omega|\le2\max_l\alpha_l$ everything is
smooth and bounded. Collecting terms of equal order (which merges coinciding orders) gives Assumption~\ref{ass:B}. This proves
Corollary~\ref{cor:families}(2).

\paragraph{Geometric anisotropy} Let $f(\omega)=\tilde f(|A\omega|)$, with $\tilde f$ of Mat\'ern form and $A$ invertible. Expanding $\tilde f$ in powers
of $|A\omega|=|\omega|\,|Ay|$ with $y=\omega/|\omega|$, valid for $|\omega|\ge2\alpha/\sigma_{\min}(A)$ with the compact shell below handled as in the proof of
Corollary~\ref{cor:materall}, gives Assumption~\ref{ass:B} with coefficients $c_j(\theta,y)\propto\alpha^{2j}|Ay|^{-2\beta-2j}$, which are
smooth on the sphere. So Theorem~\ref{thm:dichotomy} applies with $A$ unknown, and gives the microergodic parameters stated in
Corollary~\ref{cor:families}(3).

For the known-shape case, write $q(\omega)=\omega^\top\Omega\omega$; then $\lambda_{\min}(\Omega)|\omega|^2\le q(\omega)$ and
$q(\omega)\le\lambda_{\max}(\Omega)|\omega|^2$.
For $q(\omega)>\alpha_b^2$ the basis has the convergent expansion
$b_j=\sum_{l\ge0}\binom{-\beta-j}{l}\alpha_b^{2l}q(\omega)^{-\beta-j-l}$, and $q(\omega)^{-\beta-i}=e_i(\omega/|\omega|)|\omega|^{-2\beta-2i}$ with
$e_i(y)=q(y)^{-\beta-i}$, which is even, smooth and positive on the sphere. Truncating after the terms of order at most $d/2$ and arguing as in the proof of
Corollary~\ref{cor:materall} (tail of the convergent series, derivatives of order at most $2$, compact shell) gives Assumption~\ref{ass:C} with
$\gamma_i=2i$ and $T_{ji}=\binom{-\beta-j}{i-j}\alpha_b^{2(i-j)}$, and the same expansion of
$f=C_\nu\phi s^{-\beta}(\alpha^2/s+q)^{-\beta}$ gives Assumption~\ref{ass:B} with $c_i(\theta,y)=C_\nu\phi s^{-\beta}\binom{-\beta}{i}(\alpha^2/s)^ie_i(y)$. So the
basis is compatible with $\theta$, with amplitudes $c_i(\theta)=C_\nu\phi s^{-\beta}\binom{-\beta}{i}(\alpha^2/s)^i$, which are those of an isotropic Mat\'ern
density with $\phi$ and $\alpha^2$ replaced by $\phi s^{-\beta}$ and $\alpha^2/s$; hence $\mu_0$ and $\mu_1$ are as stated. In $d=4$, $\tilde e_1=1/q$ on
the sphere, so $D_{N,11}\sim\tfrac12(L/2\pi)^4\int_{S^3}q^{-2}d\sigma\,\log N=\tfrac12(L/2\pi)^4|S^3|\log N$, by the identity
$\int_{S^{d-1}}q^{-d/2}d\sigma=|S^{d-1}|(\det\Omega)^{-1/2}$, which follows from computing
$\int_{\R^d}e^{-q(x)/2}dx=(2\pi)^{d/2}(\det\Omega)^{-1/2}$ in polar coordinates. This is the value of the isotropic case, and the proof of Corollary~\ref{cor:matern} applies verbatim.
\section{Complete numerical results for Section~\ref{sec:numerics}}\label{app:numerics}
This section gives the full design and numerical results behind Figures~\ref{fig:d4} and~\ref{fig:compare} of the main paper.

\subsection{\texorpdfstring{Mat\'ern range in $d=4$}{Matern range in d=4}}
We take $\nu=1/2$ ($\beta=2.5$), $\phi=1$, and two truths $\alpha^2\in\{16,64\}$ with the same $\phi$, so the laws differ only through
the second jet coefficient. The basis uses $\alpha_b^2=36$, which is a wrong nuisance value for both truths. Fields are simulated on
an $m^4$ grid of $[0,1)^4$ by circulant embedding \citep{WoodChan1994,DietrichNewsam1997} on the $(3m)^4$ torus. For $\alpha^2=64$ the embedding is nonnegative; for $\alpha^2=16$ it has small
negative eigenvalues (at most $2\times10^{-4}$ of the largest), which are set to zero, so these runs are approximate. One step of Laplacian prewhitening is applied, followed by a fixed
$C^\infty$ plateau taper supported in $[\frac18,\frac78]^4$, and we use the frequencies $k=2\pi j$ of a half lattice with $2\le|j|\le0.4m$, that is
the ball $|k|\le c\pi/h$ of Theorem~\ref{thm:grid} with $c=0.8$. The variances $B_j$ are computed exactly on the grid. Table~\ref{tab:d4}
reports $\hat\alpha^2$ evaluated at the exact mean of $\hat\mu$ (computed from the exact true variances, without Monte Carlo), the Monte Carlo
mean and standard deviation, and three predicted standard deviations: $\mu_0^2\kappa_\chi H_N^{-1}$, the sandwich of Remark~\ref{rem:finiteN}
(refined, with the exact $v_k$), and the first-order limit of Corollary~\ref{cor:matern} with $\log(N/K_0)$ in place of $\log N$ (a heuristic finite-$N$ choice), all through the
delta method.

\begin{table}[ht!]
\centering\footnotesize\setlength{\tabcolsep}{3pt}
\begin{tabular}{rrrrrrrrrrr}
\toprule
$m$ & $\alpha^2$ & \#freq. & $\kappa_\chi$ & $\hat\alpha^2$ at $\E\hat\mu$ & MC mean (se) & MC sd & \multicolumn{3}{c}{predicted sd} & SW $p$\\
\cmidrule(lr){8-10}
 & & & & & & & $\mu_0^2\kappa_\chi H_N^{-1}$ & refined & limit & \\
\midrule
16 & 16 & 3,944 & 7.61 & 12.13 & 8.72 (1.58) & 31.53 & 28.88 & 33.21 & 12.86 & 0.00\\
16 & 64 & 3,944 & 7.61 & 59.12 & 57.95 (0.91) & 18.13 & 25.47 & 21.62 & 12.86 & 0.01\\
24 & 16 & 21,124 & 7.89 & 13.32 & 13.94 (1.15) & 19.86 & 19.38 & 21.78 & 11.28 & 0.02\\
24 & 64 & 21,124 & 7.89 & 60.33 & 59.19 (0.81) & 13.99 & 18.27 & 15.96 & 11.28 & 0.01\\
32 & 16 & 65,988 & 7.94 & 13.86 & 10.74 (1.42) & 17.34 & 16.05 & 17.79 & 10.40 & 0.72\\
32 & 64 & 65,988 & 7.94 & 60.95 & 60.89 (1.04) & 12.73 & 15.51 & 13.79 & 10.40 & 0.25\\
40 & 16 & 161,828 & 7.95 & 14.17 & 13.95 (1.56) & 15.57 & 14.25 & 15.63 & 9.83 & 0.98\\
40 & 64 & 161,828 & 7.95 & 61.34 & 60.46 (1.17) & 11.69 & 13.94 & 12.55 & 9.83 & 0.26\\
\bottomrule
\end{tabular}
\caption{Mat\'ern, $d=4$, $\nu=1/2$: estimator of $\alpha^2$ (Corollary~\ref{cor:matern}); frequency ball $|k|\le0.8\pi/h$.}\label{tab:d4}
\end{table}

\begin{figure}[ht!]
\centering\includegraphics[width=\textwidth]{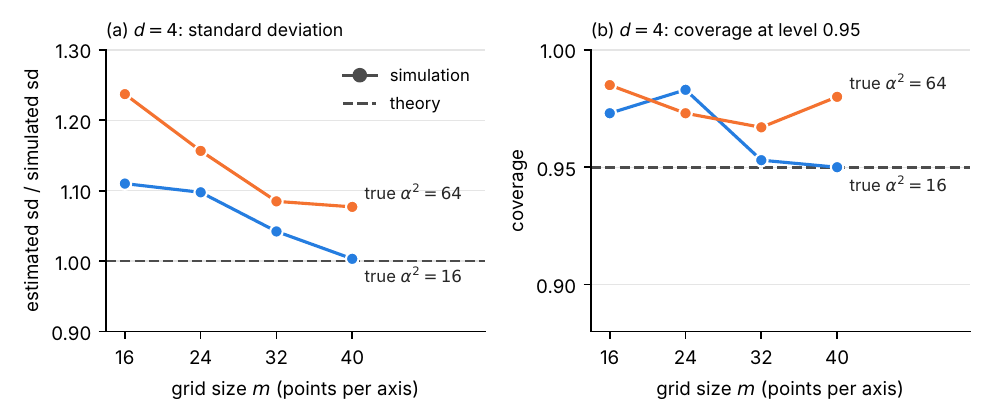}
\caption{Mat\'ern range in $d=4$, $\nu=1/2$ known: confidence intervals $\hat\alpha^2\pm z\,\widehat{\mathrm{sd}}$ with the plug-in
sandwich of Remark~\ref{rem:finiteN}, on the replicates of Table~\ref{tab:d4}. (a) Mean plug-in standard deviation divided by the simulated
standard deviation of $\hat\alpha^2$ (solid, with circles), and its limit $1$ (dashed). (b) Coverage at nominal level $0.95$ (solid, with circles),
and the nominal level (dashed); Monte Carlo standard errors are about $0.01$--$0.02$.}\label{fig:coverage}
\end{figure}

The Monte Carlo means agree with $\hat\alpha^2$ at $\E\hat\mu$ to within $2.2$ standard errors; the two largest deviations occur for
$\alpha^2=16$, where the clipping contributes: on the $(4m)^4$ torus (largest clipped eigenvalue $2\times10^{-5}$ of the largest) the deviation at $m=16$ drops from $2.2$ to $0.9$ standard errors. The latter lies below the truth by $1.8$--$3.9$
for $\alpha^2=16$ and by $2.7$--$4.9$ for $\alpha^2=64$, a finite-$N$ bias from the lowest frequencies that decreases slowly with $m$. The refined
(sandwich) standard deviation exceeds the Monte Carlo value by at most $19\%$, so it errs on the conservative side, while $\mu_0^2\kappa_\chi H_N^{-1}$ is off by
up to $40\%$, in a direction that depends on the sign of $\mu_1$. The first-order limit is only $40$--$85\%$ of the observed standard deviation at these
resolutions: the boundary regressor decorrelates from the constant only like $(\log N)^{-1/2}$ (Remark~\ref{rem:slowdecoupling}). The
Shapiro--Wilk test rejects normality at $m=16$ and $24$ ($p\le0.02$, skewness $-0.3$ to $-0.6$) but not at $m=32$ and $40$ ($p\ge0.25$), so the normal
approximation becomes adequate only at the two largest resolutions. The interval procedure recommended in Remark~\ref{rem:finiteN}, the sandwich with the
plug-in weights $\hat w_k$ and the delta method, is conservative: on the replicates of Table~\ref{tab:d4}, its mean standard deviation exceeds the Monte
Carlo value by $0$--$24\%$, an excess that decreases steadily with $m$ (Figure~\ref{fig:coverage}(a)), and the Wald confidence intervals $\hat\alpha^2\pm z\,\widehat{\mathrm{sd}}$ have coverage $0.90$--$0.97$ at nominal level $0.90$ and $0.95$--$0.99$ at
nominal level $0.95$, closest to nominal at $m=32$ and $40$ (Figure~\ref{fig:coverage}(b)); at these numbers of replicates, the
coverage is within Monte Carlo error of the value implied by the standard deviation and the bias.

Two implementation choices mattered in preliminary runs (not reported). Without prewhitening, low-frequency power
leaking through the taper side lobes inflated the standard deviation threefold for $\alpha^2=16$. With circulant embedding on
the $(2m)^4$ torus, clipping slightly negative eigenvalues (for $\alpha^2=16$) distorted the high-frequency spectrum enough to bias the estimator; the reported runs use the $(3m)^4$ torus.

\subsection{\texorpdfstring{Mat\'ern range in $d=4$ with unknown smoothness}{Matern range in d=4 with unknown smoothness}}
On an independent set of replicates (so the $\nu$-known columns differ slightly from Table~\ref{tab:d4}),
Table~\ref{tab:d4nu} compares the estimator with $\nu$ known and the estimator with $\nu$ unknown of Section~\ref{sec:num:d4nu}: $\nu$ is first
estimated by maximizing the Whittle likelihood jointly with the jet (a search over a grid $\nu\in[0.25,0.75]$ as starting value, then a
continuous maximization), and the jet and $\nu$ are then updated by one Gauss--Newton step of the least-squares estimator, with basis
variances interpolated in $\nu$. Theorem~\ref{thm:grid}(b) covers this one-step procedure when the preliminary estimate has the rate
required there, which is proved for the ratio pilot of Theorem~\ref{thm:grid}(b) but not for the Whittle
estimate. At $m=16$, with $3{,}944$ frequencies, joint estimation breaks down: $\mathrm{sd}(\hat\nu)$ is $0.10$--$0.15$, $\hat\nu$ is at the
end of the grid in $4$--$15\%$ of the replicates, and the standard deviation of $\hat\alpha^2$ is $3.5$ times that with $\nu$ known for
$\alpha^2=64$ and, because of a few such replicates, very large for $\alpha^2=16$. At $m=24$ ($21{,}124$ frequencies), $m=32$ ($65{,}988$) and $m=40$ ($161{,}828$),
$\mathrm{sd}(\hat\nu)$ is $0.04$--$0.05$, $0.024$--$0.026$ and $0.015$--$0.016$, no estimate is at the end of the grid, and not knowing $\nu$ inflates the
standard deviation of $\hat\alpha^2$ by a factor of $1.7$--$2.3$, $1.6$--$1.8$ and $1.4$--$1.8$. The finite-$N$ variance $\mu_0^2\kappa_\chi(H^{\mathrm e}_N)^{-1}$
suggested by Theorem~\ref{thm:grid}(b) is accurate for $\alpha^2=16$ ($42.9$ observed against $44.5$ predicted at $m=24$, $30.2$ against
$30.9$ at $m=32$, $26.3$ against $24.7$ at $m=40$) and conservative for $\alpha^2=64$ ($24.1$ against $33.0$, $19.5$ against $25.5$, and $16.6$ against $21.5$), with the gap narrowing as $m$ grows. The distributions are skewed
(skewness $-0.2$ to $-1.0$), and for $\alpha^2=16$ the joint estimates can be biased downwards (means $4.9$ at $m=24$ and $5.2$ at $m=40$, about $4$ standard errors below
the truth; $13.0$ at $m=32$). For $\alpha^2=64$ the means are within $3$ standard errors from $m=32$ on. A variant with several Gauss--Newton steps instead of one gave nearly
identical results at $m=24$ and $32$. This is the slow decoupling of Remark~\ref{rem:slowdecoupling}: the first-order limit is unchanged, but
at these resolutions the loss of precision from not knowing the smoothness is large and shrinks only slowly with $m$.

\begin{table}[ht!]
\centering\small
\begin{tabular}{rrrrrrrrrrr}
\toprule
 & & \multicolumn{3}{c}{$\nu$ known} & \multicolumn{4}{c}{$\nu$ unknown} & & \\
$m$ & $\alpha^2$ & mean & sd & pred.\ sd & mean & sd & pred.\ sd & skew & sd$(\hat\nu)$ & edge\\
\midrule
16 & 16 & 9.08 & 29.73 & 28.88 & 499.15 & 6689.74 & 95.44 & +13.88 & 0.145 & 0.15\\
16 & 64 & 58.70 & 19.41 & 25.47 & 43.63 & 67.80 & 56.01 & -1.80 & 0.104 & 0.04\\
24 & 16 & 12.98 & 18.52 & 19.38 & 4.91 & 42.92 & 44.46 & -0.94 & 0.052 & 0.00\\
24 & 64 & 60.36 & 14.47 & 18.27 & 56.92 & 24.11 & 33.03 & -0.48 & 0.042 & 0.00\\
32 & 16 & 14.46 & 16.69 & 16.05 & 12.99 & 30.15 & 30.94 & -1.04 & 0.026 & 0.00\\
32 & 64 & 63.59 & 12.49 & 15.51 & 58.99 & 19.51 & 25.50 & -0.55 & 0.024 & 0.00\\
40 & 16 & 12.21 & 14.41 & 14.25 & 5.16 & 26.27 & 24.65 & -0.48 & 0.016 & 0.00\\
40 & 64 & 60.44 & 11.72 & 13.94 & 62.42 & 16.61 & 21.53 & -0.15 & 0.015 & 0.00\\
\bottomrule
\end{tabular}
\caption{Mat\'ern, $d=4$, $\nu=1/2$: $\hat\alpha^2$ with $\nu$ known and unknown, on the same replicates; predicted standard
deviations from $\mu_0^2\kappa_\chi H_N^{-1}$ ($\nu$ known) and $\mu_0^2\kappa_\chi(H^{\mathrm e}_N)^{-1}$ ($\nu$ unknown) with the exact grid regressors; ``edge'' is the fraction of replicates with $\hat\nu$ at the
end of the grid $[0.25,0.75]$.}\label{tab:d4nu}
\end{table}

In $d=1$ the smoothness rate $N^{-1/2}$ is too slow for the linearization behind Theorems~\ref{thm:unknownbeta} and~\ref{thm:grid}(b) at moderate sizes. For a
Mat\'ern mixture with jet orders $(0,0.4)$ and $n=2048$, after discarding the frequencies $j<4$, joint estimation fails: $\hat\nu$ is biased
(mean $0.41$ against $0.5$, with $8\%$ of the estimates at the end of the grid) and $\mathrm{sd}(\hat\nu)=0.145$ against a predicted $0.093$, and the
standard deviation of $\hat\mu_1$ is $47$ against a predicted $3.3$ (and $1.2$ with $\nu$ known), with mean $6.7$ against the true $0.45$ and a heavy right tail. We therefore recommend
joint smoothness estimation in $d\ge2$, or in $d=1$ only with large $n$.

\subsection{\texorpdfstring{Maximum likelihood in $d=2$ and quadratic variations in $d=5$}{Maximum likelihood in d=2 and quadratic variations in d=5}}\label{app:compare}
Table~\ref{tab:compare}(a) compares, in $d=2$ (Mat\'ern, $\nu=1/2$, $\alpha=4$), our estimator of the leading coefficient with the
consistent estimator of \citet{Zhang2004}: the maximum likelihood estimator of $\sigma^2$ with the range fixed at the same wrong value
$\alpha_b=6$, giving $\hat\phi=\hat\sigma^2\alpha_b^{2\nu}$. Both use the same 500 replicates, and our estimator uses the frequency ball
$|k|\le0.8\pi/h$ of Theorem~\ref{thm:grid}. The finite-$N$ formula matches our Monte Carlo standard deviation to within about $2\%$. The likelihood
estimator is more efficient by a factor of $2.3$--$2.4$ in standard deviation. This is the factor $\{4\kappa_\chi/(\pi c^2)\}^{1/2}=2.36$ predicted by
comparing our variance with the Whittle information over the full Nyquist cube: the taper contributes $\kappa_\chi^{1/2}$ ($\kappa_\chi=2.8$), and the
restriction to the ball of radius $c\pi/h$ uses the fraction $\pi c^2/4$ of the frequencies. The two have comparable bias, and ours costs $O(n\log n)$ rather
than $O(n^3)$.

Table~\ref{tab:compare}(b) compares, in $d=5$, our estimator of $\alpha^2$ with a quadratic-variation estimator in the spirit of
\citet{Anderes2010}. It uses the means of $(\mathcal L^qY)^2$ over interior points for two increment orders $q=2,3$ of the discrete Laplacian
$\mathcal L$ at one scale, with exact expectations in the same jet coordinates, and solves the resulting $2\times2$ system. That system is
badly conditioned (condition number about $2\times10^4$ at $m=8$ after scaling the second column to the $\mu_1/\mu_0$ coordinate), because two increment orders at a single scale separate the second jet
coefficient only through constants. At $m=8$ the ball contains only $886$ frequencies and both estimators are unusable, ours with a standard
deviation of $50$--$230$ and the quadratic variation with $4\times10^3$--$2\times10^4$. At $m=12$ ($7{,}167$ frequencies) ours has standard deviation $16$--$41$,
and the quadratic variation $185$--$199$, larger by a factor of $5$--$11$. Using the whole frequency ball, as our estimator does, gives a much smaller variance for the
second-order coefficient in moderate samples, although at $m=12$ both estimators remain noisy, and for $\alpha^2=16$ ours is biased (mean $0.6$, about
$4$ standard errors below the truth). The simulation torus is $(2m)^5$ for memory reasons, and the circulant embedding has negative eigenvalues,
which are set to zero: about $4\times10^{-3}$ of the largest for $\alpha^2=16$ and $10^{-4}$ for $\alpha^2=64$ at $m=12$; this may contribute to the bias. In
$d=5$ the taper is supported in $[w,1-w]^5$ with $w=\max(1/8,2h)$ (one prewhitening step), so at $m=8$ its support is $[\frac14,\frac34]^5$.

\begin{table}[ht!]
\centering\small
\begin{tabular}{llrrrr}
\toprule
\multicolumn{6}{l}{\emph{(a) $d=2$: microergodic $\phi$ (truth $1$); fixed-range MLE uses the same wrong $\alpha_b$; 500 replicates}}\\
$m$ & $n$ & ours: mean & ours: sd (finite-$N$) & MLE: mean & MLE: sd (asympt.)\\
\midrule
16 & 256 & 1.047 & 0.218 (0.214) & 1.058 & 0.093 (0.088)\\
32 & 1024 & 1.022 & 0.104 (0.106) & 1.021 & 0.045 (0.044)\\
48 & 2304 & 1.008 & 0.071 (0.070) & 1.008 & 0.030 (0.030)\\
\midrule
\multicolumn{6}{l}{\emph{(b) $d=5$: range $\alpha^2$; two-order quadratic variation (QV); 100 replicates}}\\
$m$ & $\alpha^2$ & ours: mean & ours: sd & QV: mean & QV: sd\\
\midrule
8 & 16 & 9.5 & 233.7 & $-57$ & 18360\\
8 & 64 & 49.6 & 49.6 & 494 & 3865\\
12 & 16 & 0.6 & 40.9 & 16.3 & 199\\
12 & 64 & 58.9 & 16.3 & 50.9 & 185\\
\bottomrule
\end{tabular}
\caption{Comparison with existing estimators (Mat\'ern, $\nu=1/2$, basis nuisance $\alpha_b=6$).}\label{tab:compare}
\end{table}

\paragraph{Iterating the basis} The finite-$N$ bias of $\hat\alpha^2$ in $d=4$ comes from the remainder $\tilde R_\theta$, which vanishes when the
basis nuisance equals the truth: with $\alpha_b=\alpha$ the model is exact on the grid, and $\hat\alpha^2$ at $\E\hat\mu$ equals $\alpha^2$, compared with
biases of $-2.1$ to $-4.9$ at $\alpha_b^2=36$ (Table~\ref{tab:d4}). With noise, however, iterating $\alpha_b\leftarrow\hat\alpha$ (five steps, $m=16$, with $\alpha_b$ kept in $[2,11]$ and $\hat\alpha^2$ floored at $4$, on a
separate run of 300 replicates) overshoots: the mean moves from $12.4$ to $19.7$ for $\alpha^2=16$ and from $59.4$ to $68.4$ for $\alpha^2=64$, and the
standard deviation for $\alpha^2=64$ grows from $17.9$ to $26.5$. So the iteration trades a deterministic bias for a noise-induced one of similar
size and is not uniformly preferable.

\subsection{\texorpdfstring{Mat\'ern mixture in $d=1$}{Matern mixture in d=1}}
Table~\ref{tab:d1} uses a Mat\'ern mixture in $d=1$,
$K=\sigma^2\{(1-w)M(\tfrac12,\alpha)+wM(\nu_2,\alpha)\}$ with $w=0.3$ and $\alpha=2$, where the mixture weight enters at relative order
$\gamma=2(\nu_2-\tfrac12)$, and a basis with the wrong range $\alpha_b=1$. The band is $j\le n/4$, that is $c=1/2$ in Theorem~\ref{thm:grid}. Exact
bias and sandwich standard deviations are computed from the true covariance, and there are 2000 replicates. The table reports three
approximations to the standard deviation: $\mu_0^2\kappa_\chi H_N^{-1}$, the sandwich of Remark~\ref{rem:finiteN} (refined), and the first-order
limit of Theorem~\ref{thm:clt} at the same $D_N$ (with $G$ in place of the grid matrix $G_c$ of Theorem~\ref{thm:grid}, as an approximation; the two coincide in the boundary coordinate). For $\gamma=0.2$ the standard deviation decreases like $n_f^{-0.27}$ in the number $n_f$ of
frequencies, against the predicted $n_f^{-0.3}$. The refined approximation is within $2$--$6\%$ of the exact value, while $\mu_0^2\kappa_\chi H_N^{-1}$ is $4$--$11\%$ too small,
and this gap grows with $n_f$ over the range shown: the heteroscedasticity factor $(1+\epsilon_k)^2$, with $\epsilon_k$ the relative deviation of
$v_k/B_0(k)$ from $\mu_0$, decays only like $|k|^{-0.2}$ (Remark~\ref{rem:rates}), so the asymptotic regime is not reached here. At the
boundary $\gamma=d/2$ the standard deviation decreases only like $(\log n_f)^{-1/2}$, the first-order limit is $10$--$12\%$ too small, the refined approximation is $7$--$10\%$ too large and $\mu_0^2\kappa_\chi H_N^{-1}$ is $10$--$18\%$ too large, and the
standardized bias ($-0.56$ at $n_f=2048$) decays slowly, as in Remark~\ref{rem:rates}. In both cases the Shapiro--Wilk test rejects
normality at these sample sizes (standardized skewness $0.2$--$1.0$), so the normal approximation is only rough at these resolutions.

\begin{table}[ht!]
\centering\small
\begin{tabular}{rrrrrrrrrr}
\toprule
$\gamma$ & $n$ & $n_f$ & MC sd & exact sd & $\mu_0^2\kappa_\chi H_N^{-1}$ & refined & limit & bias/sd & SW $p$\\
\midrule
0.2 & 512 & 128 & 2.34 & 2.32 & 2.24 & 2.45 & 2.36 & -0.39 & 0.000\\
0.2 & 2048 & 512 & 1.60 & 1.62 & 1.48 & 1.67 & 1.56 & -0.28 & 0.000\\
0.2 & 8192 & 2048 & 1.11 & 1.09 & 0.98 & 1.11 & 1.03 & -0.20 & 0.000\\
0.5 & 512 & 128 & 1.89 & 1.87 & 2.20 & 2.05 & 1.64 & -0.69 & 0.000\\
0.5 & 2048 & 512 & 1.66 & 1.71 & 1.93 & 1.85 & 1.52 & -0.62 & 0.000\\
0.5 & 8192 & 2048 & 1.62 & 1.59 & 1.75 & 1.70 & 1.43 & -0.56 & 0.000\\
\bottomrule
\end{tabular}
\caption{$d=1$ Mat\'ern mixture: estimator of the basis coordinate $\mu_1$ (equal to the jet coefficient $c_1$ here, since $T=I$); $n_f$ frequencies, $n$ grid points.}\label{tab:d1}
\end{table}

\subsection{Identifiability checks}\label{app:kl}
Exact Kullback--Leibler divergences on grids of $[0,1]^d$ grow as suggested by the jet order (Remark~\ref{rem:whyd4}) in all eleven cases examined
(generalized Cauchy and Mat\'ern mixtures, $d=1,2$): like a power of $n$ when $\gamma^*<d/2$, logarithmically at $\gamma^*=d/2$,
and boundedly otherwise. This includes the degenerate generalized Cauchy case $\delta=1$, $d=2$, in which the $|x|^2$ term is smooth.
In the two critical Mat\'ern-mixture cases the slope is close to the Whittle constant (0.0343 against a prediction of 0.0348 for $d=1$, and 0.061
against 0.0585 for $d=2$, where the local slopes are still drifting, from 0.066 to 0.061). The critical generalized Cauchy case ($d=1$,
$\delta=\frac12$) also grows logarithmically, with nearly constant increments of $0.052$--$0.054$ per doubling of $n$.

\end{document}